\documentclass[11pt]{article}

\usepackage[margin=1in]{geometry}
\usepackage{lineno}

\usepackage[T1]{fontenc}
\usepackage[utf8]{inputenc}
\usepackage{lmodern}

\usepackage{amsmath,amssymb,bm}

\usepackage{graphicx}
\usepackage{booktabs}
\usepackage{array}
\usepackage{multirow}
\usepackage{caption}
\usepackage{subcaption}
\usepackage{xcolor}
\usepackage{float}
\usepackage{adjustbox}
\usepackage{setspace}
\usepackage{placeins}
\usepackage{tabularx,makecell}

\usepackage[numbers,round,sort&compress]{natbib}
\usepackage[numbers,sort&compress]{natbib}
\usepackage[colorlinks=true,linkcolor=blue,citecolor=blue,urlcolor=blue]{hyperref}
\hypersetup{pdftitle={Generative emulation of past and near-future climate variability},pdfauthor={Violette Launeau, Mathieu Vrac, Francesco Immorlano, L\'eo Lemordant, Stephan Mandt, Pierre Gentine}}
\usepackage[nameinlink,noabbrev]{cleveref}

\usepackage{dblfloatfix}   
\usepackage{authblk}

\usepackage{xspace}
\newcommand{\genevra}{\textsf{\itshape Genevra}\xspace}
\newcommand{\genevrapre}{\textsf{{\itshape Genevra}\upshape -pretrained}\xspace}
\newcommand{\genevrampi}{\textsf{{\itshape Genevra}\upshape -MPI}\xspace}

\title{Generative emulation of past and near-future climate variability}

\begin{document}

\author[1,2,3,*]{Violette Launeau}
\author[1,3]{Mathieu Vrac}
\author[4,5,6]{Francesco Immorlano}
\author[2]{Léo Lemordant}
\author[4]{Stephan Mandt}
\author[2,6]{Pierre Gentine}

\affil[1]{Laboratoire des Sciences du Climat et de l'Environnement (LSCE), CEA, CNRS, UVSQ, Université Paris-Saclay, Gif-sur-Yvette, France}
\affil[2]{Celest.Science, Paris, France}
\affil[3]{Institut Pierre-Simon Laplace (IPSL), Université de Versailles Saint-Quentin-en-Yvelines, Guyancourt, France}
\affil[4]{University of California -- Irvine, Irvine, CA, USA}
\affil[5]{CMCC Foundation -- Euro-Mediterranean Center on Climate Change, Italy}
\affil[6]{Department of Earth and Environmental Engineering, LEAP National Science Foundation Science and Technology Center, Columbia University, New York, NY, USA}
\affil[*]{Corresponding author. Email: \texttt{violette@celest.science}}

\date{}

\maketitle

\begin{center}
\begin{minipage}{0.85\linewidth}
\centering\small
\textbf{Teaser:} \textit{A generative model trained on climate simulations and fine-tuned on reanalysis samples extremes never observed before.}
\end{minipage}
\end{center}

\begin{abstract}

Recent climate extremes have exceeded many historical observational records. Yet, estimating changes in those extremes with Earth System Models is limited by their biases and the cost of those simulations, inherently limiting the sampling of the rarest extreme events. To address this gap, we train \genevra, a flow-matching generative model on an Earth System Model large ensemble to learn the joint distribution of monthly temperature and precipitation anomalies as a function of $\mathrm{CO_2}$ concentration, aerosols, and month, and fine-tune on reanalysis correcting both mean and rare-event statistics. On mean state, extreme-value statistics and temperature-precipitation dependence, the fine-tuned model performs on par with established statistical bias correction methods. Whereas these methods are limited to the number of realizations the Earth System Model provides, \genevra is able to achieve unprecedented sampling of past and future climate variability at the global scale, including the simulation of rare extreme events.

\end{abstract}

\section*{Keywords}

stochastic generator; climate emulation; deep learning; internal variability; extremes; flow matching

\section*{Introduction}

\begin{figure}[H]
    \centering
    \includegraphics[width=1.0\linewidth]{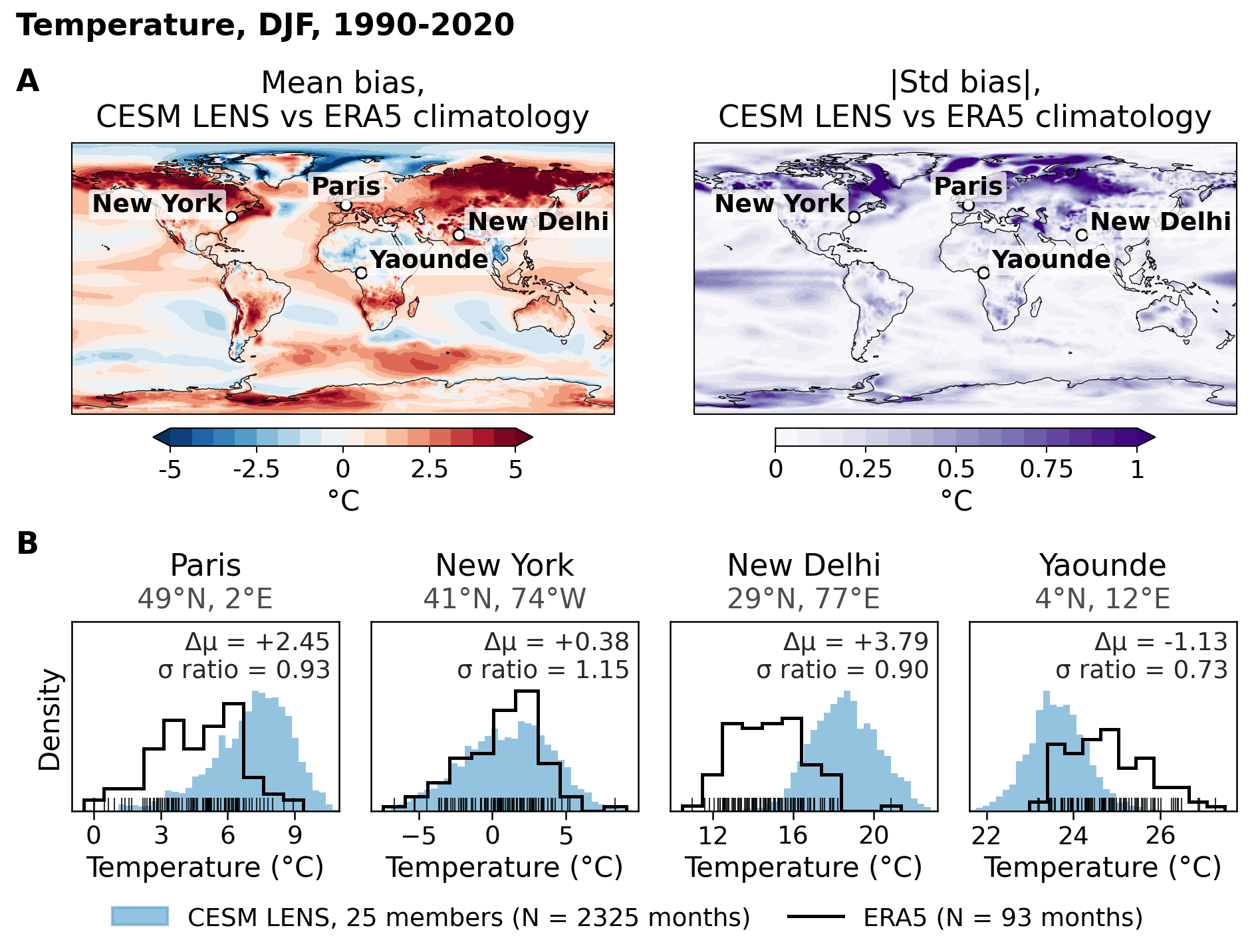}
    \caption{\textbf{Differences between CESM2-LENS and ERA5 temperature distributions.}
    (A) Difference in climatological mean near-surface air temperature (CESM2-LENS minus ERA5; left) and absolute difference in standard deviation (right) for December-February (DJF), 1990-2020. (B) Distributions of monthly mean temperature at the grid cells containing New York, Paris, New Delhi, and Yaoundé, whose locations are marked in (A). Blue histograms represent 25 CESM2-LENS members, pooled across the three calendar months and 31 years (2,325 member-month values per location); black outlines represent the corresponding ERA5 values (93 monthly values). Rug marks indicate individual ERA5 values. Insets report the mean difference, $\Delta\mu$, and the ratio of CESM2-LENS to ERA5 standard deviations, $\sigma$ ratio. Temperatures and differences are expressed in degrees Celsius. Seasonal extensions for temperature and precipitation are shown in figs. S1 and S2.}
    \label{fig:bias_intro}
\end{figure}

Extreme events, whose frequency and intensity are changing under global warming, drive many of the most severe impacts of climate change \cite{seneviratne2021ar6ch11}.
Understanding how climate change modifies these extreme events specifically requires robust estimates of the tails of climate variables' distributions. These tails govern the probability of damaging heatwaves, heavy-precipitation events, droughts, yet they are precisely the part of the distribution that is the hardest to model \cite{sillmann2017extremes}. Earth System Models (ESMs) contributing to the Coupled Model Intercomparison Project (CMIP) enable physically consistent projections of future climate hazards and remain the only physically based tools for exploring climate scenarios that have not yet occurred \cite{eyring2016cmip6}. They have enabled major advances in the detection and attribution of extreme events, and are an important basis for climate policy making \cite{eyring2021ar6ch3}.  
However, systematic biases in the representation of statistics from those models persist due to the reduced number of physics-based simulations, to difficulties in representing complex Earth processes or in limited spatial resolution \cite{flato2013ar5ch9}\cite{seneviratne2021ar6ch11}, as illustrated for the Community Earth System Model 2 - Large Ensemble (CESM2-LENS) \cite{danabasoglu2020cesm2} in Figure~\ref{fig:bias_intro}: in boreal winter, the model mean near-surface temperature departs from the ECMWF atmospheric reanalysis (ERA5) \cite{hersbach2020era5} by several degrees over large continental regions, and its local distributions are shifted, too narrow or too wide compared with the reanalysis, such as in New York, Paris, Yaoundé, and New Delhi, as illustrative examples.
Such biases translate into limited forecasting skill and capacity to simulate changes in extreme events, as documented by dedicated recent emulation benchmarks  \cite{watsonparris2022climatebench, kaltenborn2023climateset} .

One way to partially address this challenge is to increase the number of ESM simulations. Large ensembles better sample internal variability by integrating the same model many times under identical external forcing but with slightly perturbed initial conditions. CESM2-LENS is a prominent example of such a strategy and has become a key resource for separating forced responses (e.g., greenhouse gases) from internal variability \cite{danabasoglu2020cesm2, rodgers2021cesm2le}. Yet, a robust separation of the forced signal from internal variability remains difficult when the number of realizations is limited, which directly affects the benchmarking of climate emulators \cite{lutjens2024internalvariability}, and matters particularly for characterizing when a forced change in extremes emerges above the background noise \cite{hawkins2009noise}. Further, the sampling of very rare events is inherently limited by the number of simulations. Even 100 members remain insufficient to correctly sample the rarest and most impactful events: at a single grid point, a centennial precipitation event may occur only a handful of times or not occur at all across the entire observational or simulation archive, and compound (multivariate) extremes are even less constrained \cite{zscheischler2020compound, bevacqua2023compound}. Recent work has shown that a warming climate can produce record-shattering extremes that exceed previous records by unprecedented margins \cite{fischer2021recordshattering}, and that those events are largely absent from the observational archives and poorly sampled even in large ensembles. Extending ESM ensembles is limited by their computational cost \cite{sphericaldyffusion}. 
Further, model simulation are only an approximation of the true climate and can still suffer from important global and regional biases across different variables, so that the models' statistics might not be directly transferable to the real world, notably for extremes. 

Historical data, especially from atmospheric reanalyses provide a complementary view to those large ensembles. ERA5 reanalysis is based on the assimilation of observations into a numerical weather prediction system to reconstruct the best estimate of the historical atmosphere state with high physical consistency and spatial detail, and for many applications it is treated as the closest available proxy for the actual atmospheric state \cite{hersbach2020era5}. However, ERA5 represents only one possible realization of historical weather conditions under a given climate forcing, limiting its ability to capture the full range of extreme events that could have occurred. Moreover, it cannot be used to sample future climate conditions. Inferring the probability of a 100-year rainfall event from a few decades of reanalysis at a single location therefore remains dominated by sampling uncertainty and chance.

This contrast demonstrates a fundamental gap in climate change science related to extreme-event assessment and projections. On the one hand, ESMs provide future scenarios and ensemble diversity, but are biased and expensive; on the other hand, reanalyses provide observational realism, but are historically limited. 
Simply averaging across models would not resolve this limitation. Although multi-model means, or multi-run means, can reduce certain mean-state biases, they also suppress physically meaningful variability, obscure model-specific dynamics, and smooth out extremes, thereby failing to adequately represent the tails of the climate distribution. An alternative approach is therefore needed to preserve a climate-change signal projected by reference ESMs while accurately reproducing the historical climate and its statistical properties. 
Statistical bias correction~\cite{francois2020mbc} and climate emulation~\cite{beusch2022chain,nath2022mesmerm} each address part of this problem: bias correction adjusts ESM output toward reanalysis to make them more realistic but yields no more realizations than the ESM provides, while emulators generate new realizations at low cost but inherit the biases of the model they are trained on. 
Here, we propose \genevra, for \textit{GENerative Emulation of climate Variability and Rare events, Adapted to reanalysis}, an approach built to overcome these limitations and be able to sample very rare events and thus to finely sample the distribution of events at a fraction of the cost of ESMs, so that the approach remains usable and tractable for a broad range of stakeholders, while reducing computing cost and associated emissions. 

The framework consists of two stages. First, the generator is pretrained on a large ensemble of ESM realizations subject to identical external forcing, allowing it to learn the distribution of internal variability around the forced response; a distribution that neither a single simulation nor reanalysis alone can adequately characterize. The generator is then fine-tuned on reanalysis data to align its historical statistics with the observational record while preserving the forced climate-change signal and the diversity of extremes learned from the ensemble.

Built on flow matching \cite{lipman2023flowmatching}, \genevra efficiently generates large ensembles of physically plausible temperature and precipitation fields, enabling detailed characterization of the tails of their joint distribution that govern compound extremes. By combining the historical realism of reanalysis with the forced climate-change response learned from ESM simulations, the framework produces climate projections that retain the modeled response while remaining consistent with observed historical statistics \cite{brenowitz2025cbottle}.

\section*{Results}

\subsection*{Reproducing the statistics of a large ensemble}

\begin{figure}[H]
    \centering
  \includegraphics[width=\linewidth]{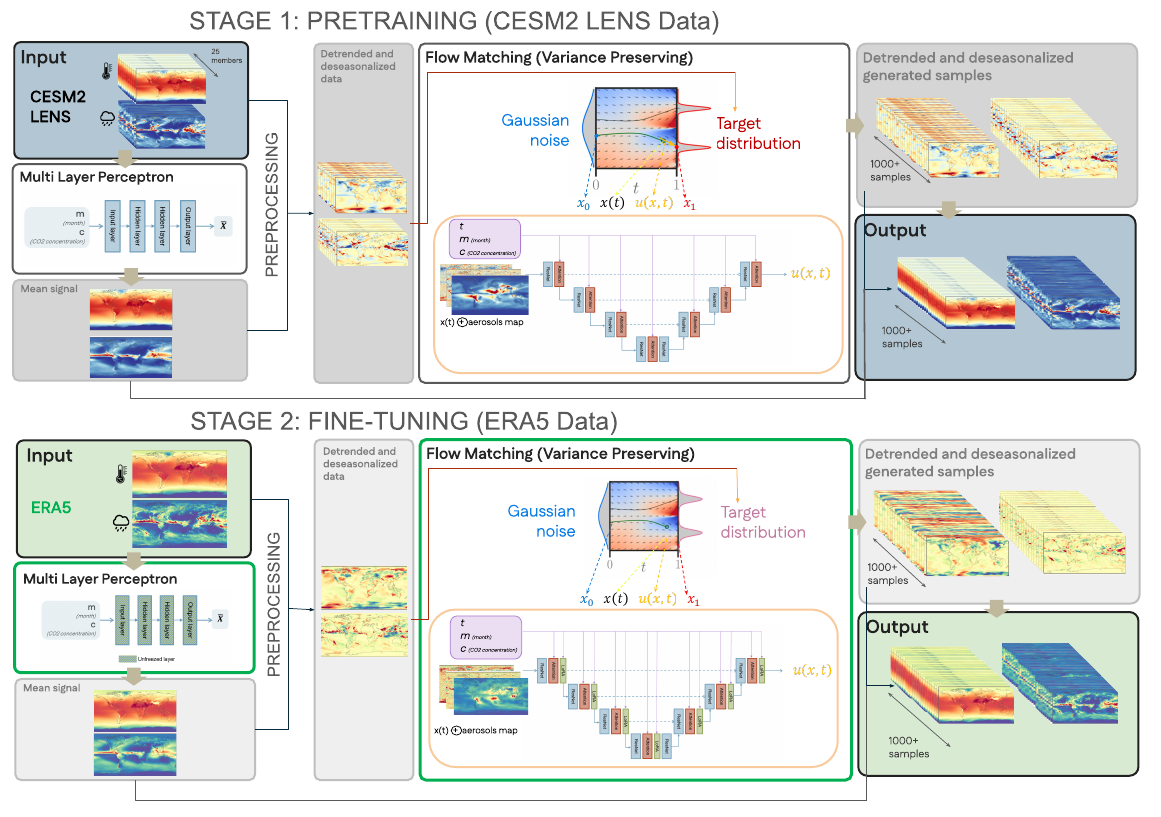}
  \caption{\textbf{\genevra two-stage pipeline combining forced-response estimation and stochastic generation and two-stage training.}
    The raw climate field is first decomposed into a deterministic forced mean component and a residual anomaly. The forced component is estimated with a point-wise MLP. The residual anomaly is then modeled with conditional flow matching. During sampling, a latent draw from a simple multivariate Gaussian distribution is integrated through a probability-flow ordinary differential equation until it becomes a multivariate anomaly field with realistic temperature and precipitation structure. The same architecture is
fine-tuned on reanalysis. In both stages, the generated residual
anomalies are reconstructed into physical fields by adding back the estimated
forced response.}
    \label{fig:flow-cesm}
\end{figure}

Our first objective is to learn the conditional joint distribution of monthly near-surface temperature and precipitation fields simulated by CESM2-LENS under the SSP3-7.0 scenario. Rather than modeling the raw fields directly, we decompose each variable into a mean component, capturing the seasonal cycle and forced climate response, and a residual anomaly (Fig.\ref{fig:flow-cesm}, Stage 1). To estimate the mean component, we train a pixel-wise multilayer perceptron (MLP) to predict the ensemble-mean signal as a function of calendar month and CO$_2$ concentration. This estimated signal is then subtracted from each CESM2-LENS realization, yielding residual fields on which the flow-matching (FM) model is trained.

By removing the seasonal cycle and mean forced response, this preprocessing allows the generative model to focus on stochastic climate variability, including regional anomalies, spatial dependence, and the joint dependence structure of temperature and precipitation. To account for the nonstationarity of this variability, the FM model remains conditioned on calendar month and CO$_2$ concentration through learned embeddings, with aerosol optical depth provided as an additional input channel. Further details on forced-signal removal and data splitting are provided in Materials and Methods.

\begin{figure}[H]
    \centering
    \includegraphics[width=1.0\linewidth]{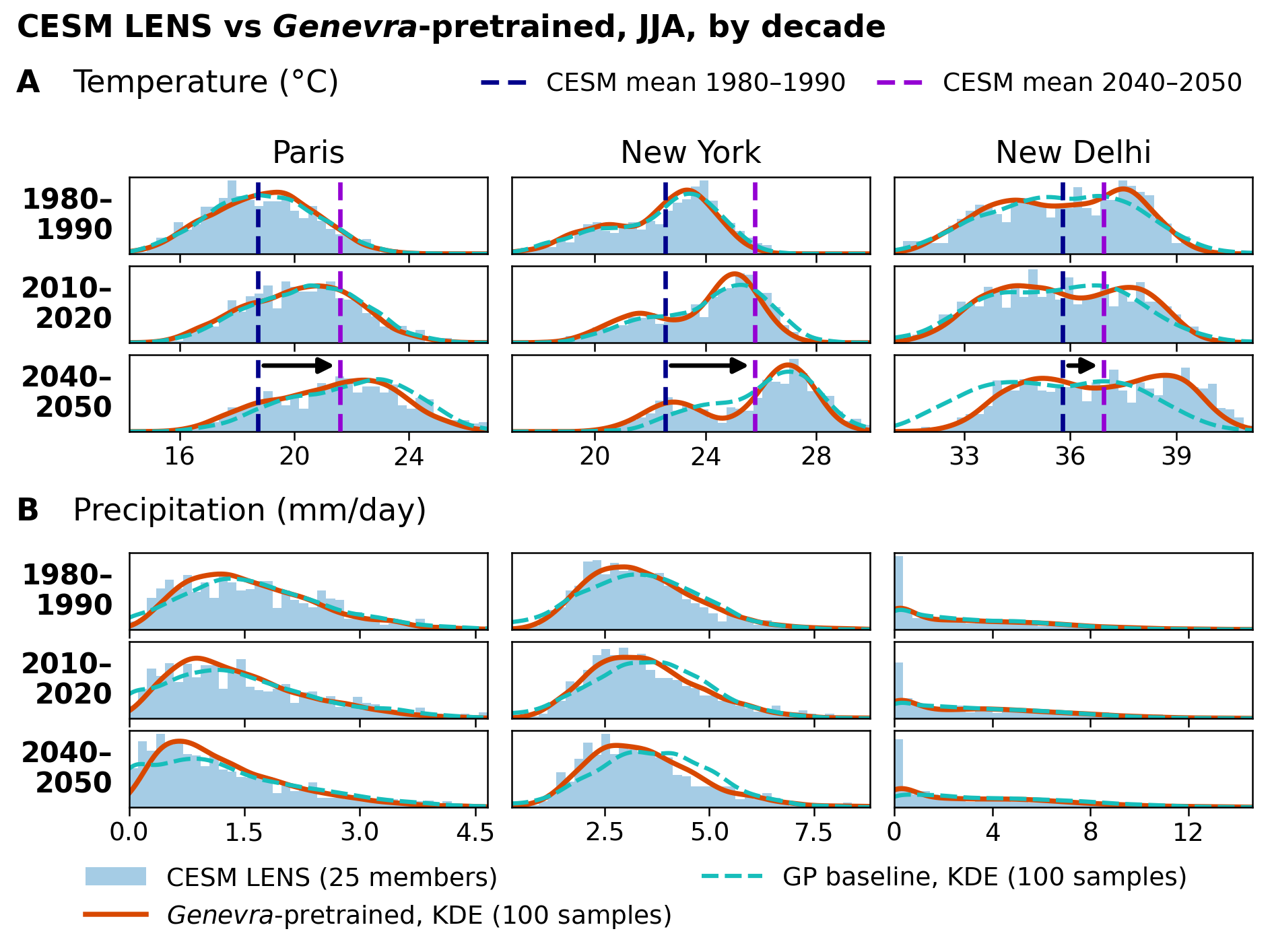}
    \caption{\textbf{Local monthly distributions in the pretrained generator and CESM2-LENS.}
    Distributions of June–August (JJA) monthly mean temperature (A) and precipitation rate (B) in Paris, New York, and New Delhi. Columns correspond to locations, and rows to three periods: 1980–1990, 2010–2020, and 2040–2050. Blue histograms represent 25 held-out CESM2-LENS members, while orange solid and cyan dashed curves show kernel density estimates from \genevrapre and Gaussian-process baseline, respectively, each based on 100 generated realizations per conditioning date. In (A), dark blue and magenta vertical lines indicate the CESM2-LENS mean temperatures for 1980–1990 and 2040–2050, respectively, with arrows highlighting the projected warming between these periods. Temperature is expressed in degrees Celsius and precipitation as a monthly mean rate in millimeters per day. Additional locations and comparisons with smaller generated ensembles are provided in fig. S3.}

    \label{fig:hist_part1}
\end{figure}

\begin{figure}[H]
    \centering
    \includegraphics[width=1.0\linewidth]{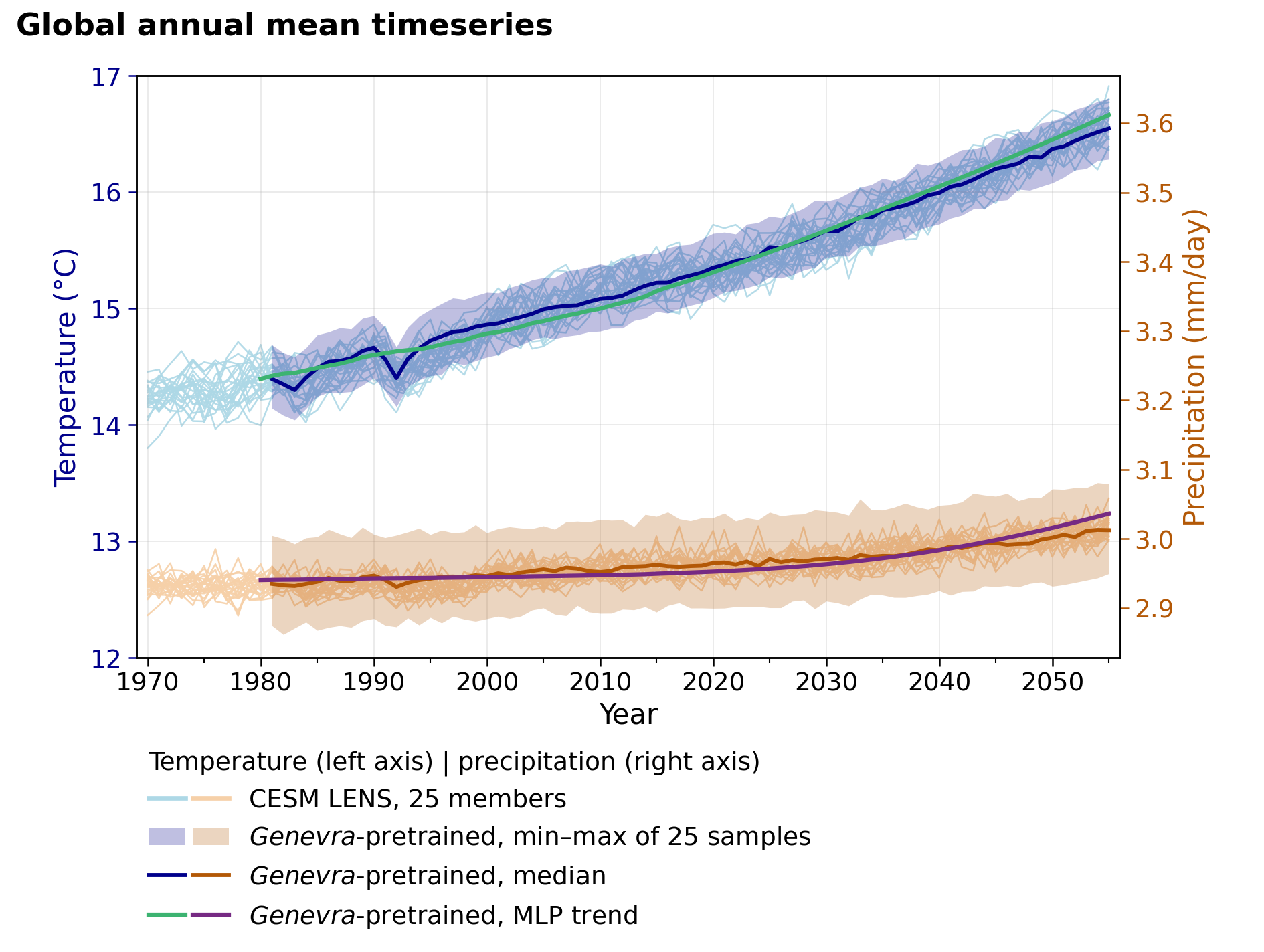}
    \caption{\textbf{Global annual means from CESM2-LENS and the pretrained generator.}
    Global annual mean near-surface air temperature (left axis, degrees Celsius) and precipitation rate (right axis, millimeters per day). Thin light blue and light orange lines represent the 25 CESM2-LENS members for temperature and precipitation, respectively. Solid blue and orange lines indicate the medians of 25 generated realizations, with shaded bands spanning their minimum and maximum values. Green and purple lines show the global annual means of the MLP-estimated mean components for temperature and precipitation, respectively. The time series illustrate how the estimated mean components evolve relative to the variability across CESM2-LENS members and generated realizations. Shaded bands represent ensemble spread rather than confidence intervals.}
    \label{fig:timeserie_part1}
\end{figure}

At representative grid points spanning contrasting climates, Fig.~\ref{fig:hist_part1}, the generator pretrained on CESM2 data, \genevrapre, closely matches the marginal distributions of held-out CESM2-LENS members for both temperature and precipitation. This agreement holds across different periods, suggesting that the model learns not only the historical distribution of internal variability, but also its evolution under a changing climate and forcing. 
At the global scale, the deterministic MLP trend follows the CESM2-LENS ensemble mean, and the generated realizations fluctuate around it (Fig.~\ref{fig:timeserie_part1}).
Quantitatively, the natural reference is the distance between two independent samples of the same ensemble, which measures sampling variability alone and is therefore the floor that no emulator of internal variability can pass. The median grid-point 1-Wasserstein distance between the generator and the held-out members exceeds this floor by 5-9\% for temperature and 1-3\% for precipitation, at matched sample size.
Per-season Wasserstein distances (a distribution distance), mean differences, standard-deviation ratios, and L-moments are reported in Supplementary Section~S5,
and they confirm this agreement beyond the median. Mean differences remain small (0.05–0.09°C and 0.06–0.07 mm.day$^{-1}$; table~S5), the weight of the tails is reproduced (L-kurtosis within 0.003 of the reference; table~S7), and the local temperature–precipitation coupling is preserved, with a pattern correlation of 0.96–0.97 between generated and held-out correlation maps (table~S8). The remaining departures are a slight under-dispersion, with a median standard-deviation ratio of 0.91–0.94 for temperature and 0.95–0.96 for precipitation, against 1.02–1.03 and 1.04–1.05 between two subsets of CESM2-LENS (table~S5), and generated precipitation is slightly less right-skewed (L-skewness difference of about $-0.02$; table~S7).
Having verified that \genevrapre reproduces the source-domain (ESM) distribution, to within a few percent of the sampling floor, we then adapt it toward ERA5.

\subsection*{Bridging the gap between model data and historical data}

\begin{figure}[H]
    \centering
    \includegraphics[width=1.0\linewidth]{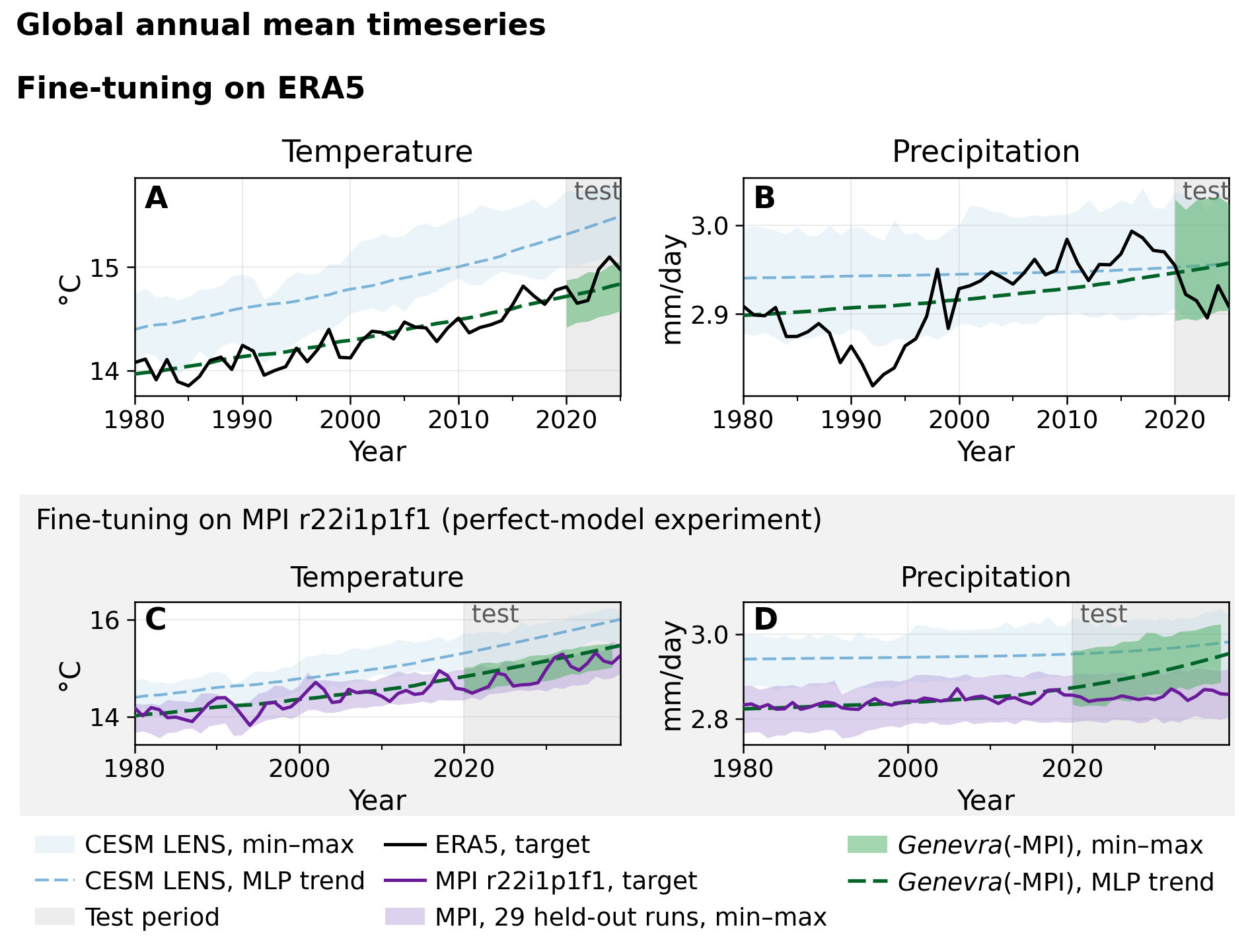}
    \caption{\textbf{Changes in global annual means following adaptation to a single target realization.}
Global annual mean temperature (A and C) and precipitation rate (B and D) for the ERA5 adaptation experiment, \genevra (A and B) and the MPI-GE perfect-model experiment, \genevrampi (C and D). Light blue shading indicates the CESM2-LENS ensemble range, while light blue dashed lines represent its MLP mean component. In (A) and (B), the black line represents ERA5. In (C) and (D), the purple line represents MPI-GE member r22i1p1f1, used as the adaptation target, while purple shading indicates the range of the remaining 29 MPI-GE members. Green dashed lines represent the mean component after fine-tuning, and green shading indicates the range of realizations generated by the fine-tuned model during the evaluation period. Gray shading denotes the generator test period. Temperature is expressed in degrees Celsius (°C), and precipitation as the annual average of monthly mean rates, in millimeters per day (mm\,day$^{-1}$). Ensemble ranges are defined by their minimum and maximum values, and their widths depend on ensemble size.}
    \label{fig:timeserie_part2}
\end{figure}

\begin{figure}[H]
    \centering
    \includegraphics[width=1.0\linewidth]{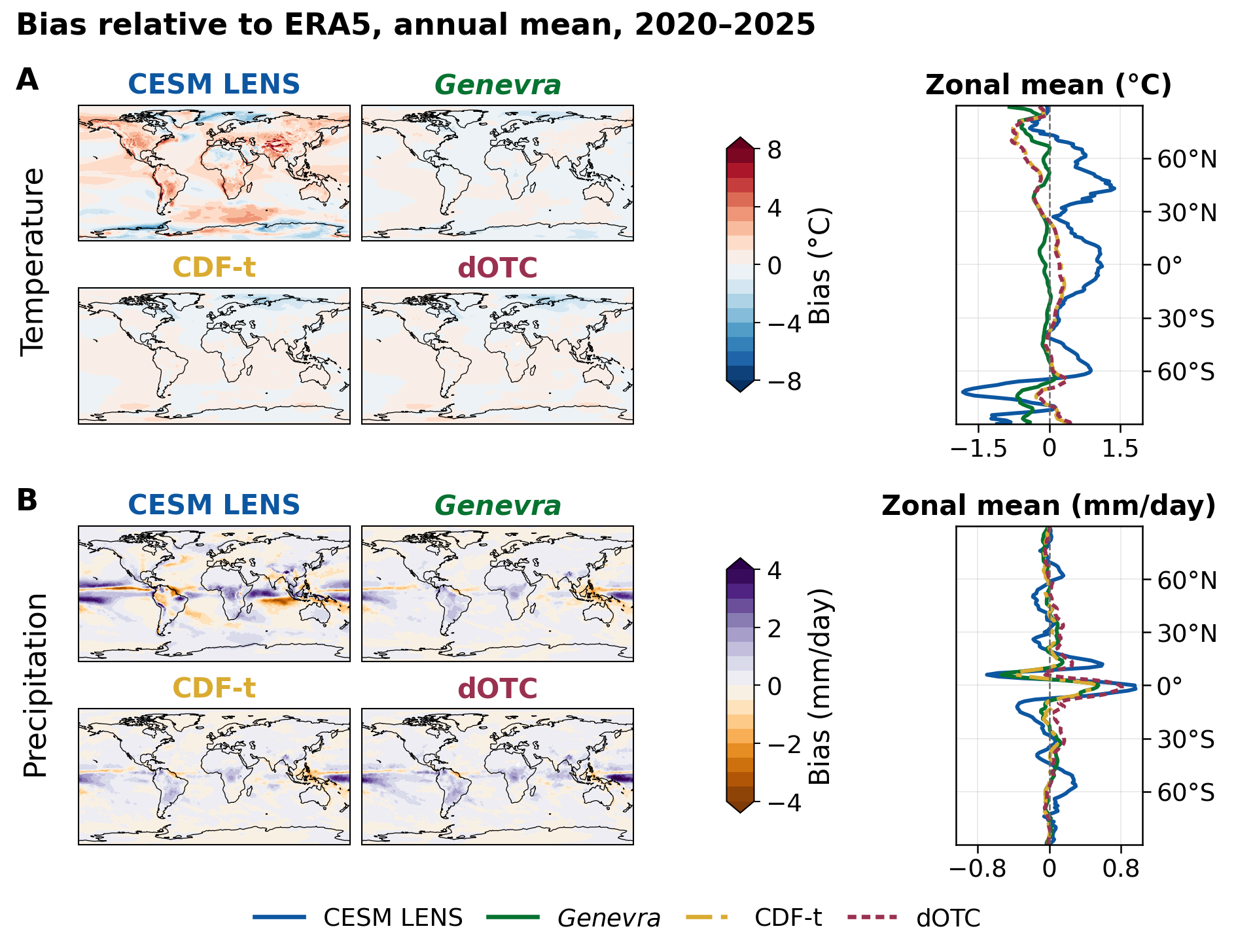}
    \caption{\textbf{Mean temperature and precipitation biases relative to ERA5 during 2020-2025.}
Time-mean biases relative to ERA5 in near-surface air temperature (A) and precipitation rate (B). Maps compare the CESM2-LENS ensemble, \genevra, and two statistical bias-correction methods, CDF-t and dOTC. Profiles on the right show the zonal mean signed bias for each method. Corresponding seasonal diagnostics are provided in Figs. S8 and S9.}

\label{fig:bias_part2}
\end{figure}

CESM2-LENS differs from ERA5 through regional mean-state biases, overly smooth spatial patterns and too little high-frequency variability, as shown in \ref{fig:bias_intro} and section~S7. The second stage aims at tackling those issues by adapting the pretrained generator to ERA5 by low-rank adaptation (LoRA) of the flow-matching model, after re-fitting the forced-signal model on ERA5 (Fig.~\ref{fig:flow-cesm}, stage~2). Because the generator stays conditioned on month and greenhouse-gas forcing, it can be evaluated against ERA5 over the held-out period 2020-2025 (Fig.~\ref{fig:timeserie_part2}). 
Fine-tuning on a single short trajectory could overfit the calibration period at the expense of the forced response. We tested this in a perfect-model experiment (\genevrampi, detailed in section~S9) in which one realization of the MPI Grand Ensemble~\cite{olonscheck2023mpige} (MPI-GE) replaced ERA5 as the target and the 29 other MPI-GE realizations served as an out-of-sample reference (Fig.~\ref{fig:timeserie_part2}C-D). Over the fine-tuning years, \genevrampi follows the forced response of the MPI target. Beyond them, its trend converges back to that of CESM2-LENS, so that future projections inherit the climate sensitivity learned during pretraining. This perfect-model setting is  used here as an out-of-sample reference against which to evaluate how well the generator reproduces extremes.
We then evaluate how much fine-tuning brings the generator closer to ERA5, not just in terms of mean but also in terms of distribution, over the test period 2020-2025. We compare it with established bias-correction methods applied to the same CESM2-LENS fields: CDF-t~\cite{michelangeli2009cdft} (univariate) and dOTC~\cite{robin2019mbc} (multivariate).
On the mean state, fine-tuning yields results similar to those of the bias-correction methods.
It reduces the global area-weighted absolute bias wrt ERA5 from 1\,°C to 0.3\,°C for temperature and from 0.56 to 0.28 mm\,day$^{-1}$ for precipitation. The univariate baseline CDF-t reaches comparable values with the same zonal-mean profiles (Fig.~\ref{fig:bias_part2}; section~S6). This is expected, since quantile-based methods are built to match marginal distributions.

\begin{figure}[H]
    \centering
    \includegraphics[width=1.0\linewidth]{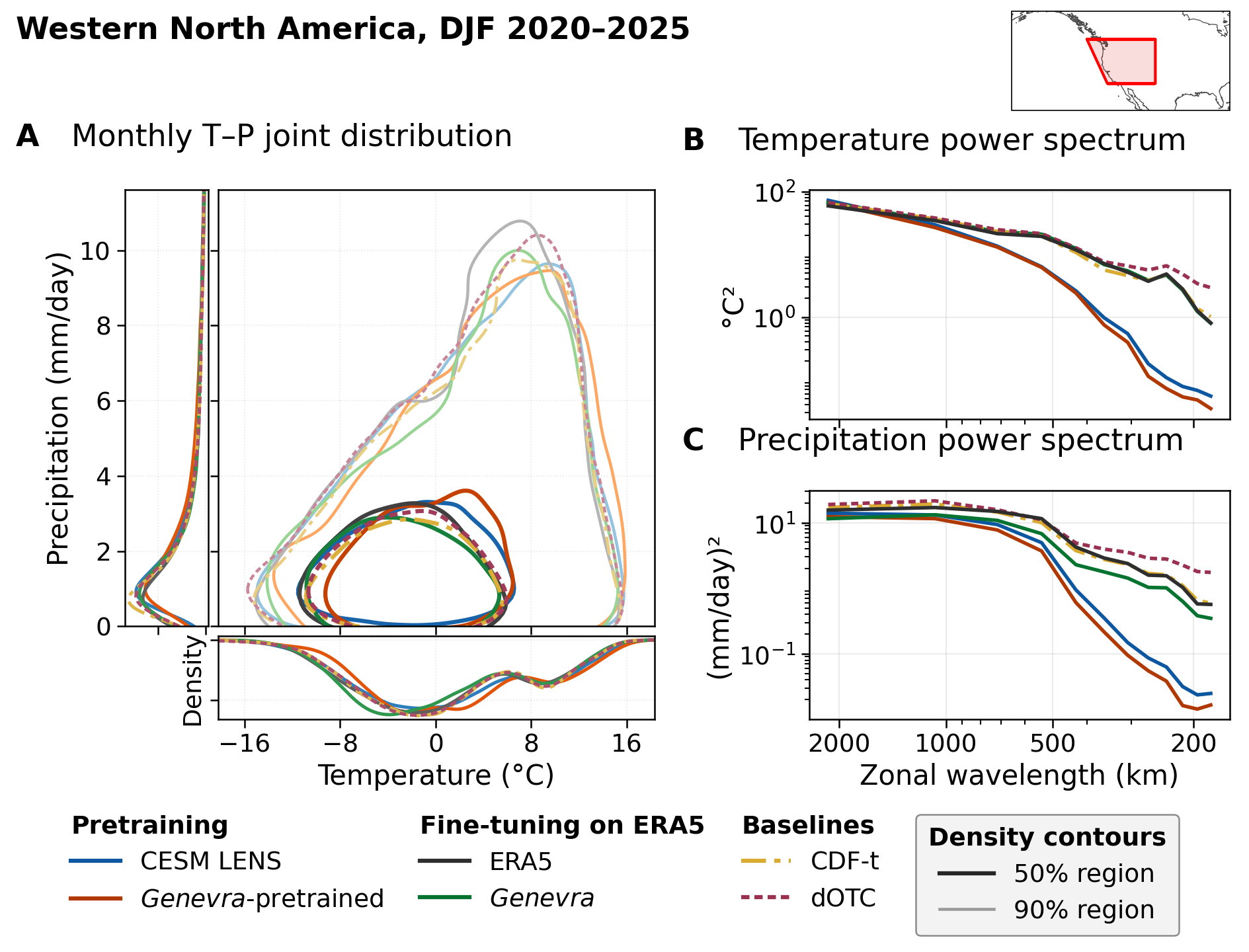}
    \caption{\textbf{Regional spatial spectra and joint temperature-precipitation distributions.}
Diagnostics for western North America in DJF, 2020-2025; the inset outlines the region. (A) Joint distributions of monthly mean temperature and precipitation pooled over the region, with marginal density estimates below and to the left. Dark and light contours enclose 50\% and 90\% of the estimated probability mass, respectively. (B and C) Zonal power spectra of temperature and precipitation, respectively, plotted against zonal wavelength on logarithmic axes. Blue and orange lines represent CESM2-LENS and \genevrapre; black and green lines represent ERA5 and \genevra. Gold and burgundy lines represent CDF-t and dOTC, respectively. The regional joint distributions include differences among grid cells as well as temporal variability within grid cells. Additional regions and seasons are shown in figs. S10 to S18.}
\label{fig:corr_part2}
\end{figure}

Temperature and precipitation are physically coupled through circulation, moisture availability, radiation, and land–atmosphere feedbacks \cite{seneviratne2010soil, berg2015coupling}, so a univariate statistical calibration that acts on each variable independently may not preserve their joint structure. 
Beyond mean-state biases, we assess changes in the joint temperature-precipitation distribution and in the distribution of variance across spatial scales. Over western North America during DJF 2020-2025, the model fine-tuning shifts the regional joint distribution toward ERA5: the 50\% and 90\% highest-density contours lie closer to the reanalysis than those of CESM2-LENS and the associated pretrained generator (Fig.~\ref{fig:corr_part2}-A). Standard statistical corrections yielded comparable adjustments, although differences between methods varied by region and season (Supplementary Section~S7). Because these regional densities pool grid cells and therefore combine spatial heterogeneity with temporal variability, we separately examine local temperature-precipitation correlations. Across seasons, \genevra produces smaller deviations from ERA5 correlations than CDF-t, while dOTC achieves comparable agreement (Supplementary Section~S8). The analysis of the spatial spectra provides a complementary perspective on this: CESM2-LENS and the pretrained generator exhibit less power than ERA5 at small wavelengths (high frequency) for both variables (Fig.~\ref{fig:corr_part2}B, C). Fine-tuning increases the resolved power spectrum over these wavelengths, bringing the temperature spectrum closer to ERA5, while a slight short-wavelength deficit remains for precipitation. The global diagnostics confirm a reduction in normalized spectral divergence after adaptation in every season for both variables (Supplementary Section~S7, table~S10). CDF-t also reduces spectral discrepancies, yielding lower divergences for most variables and seasons. Fine-tuning therefore improves agreement with the reanalysis statistics and spectrum.
Together, these diagnostics show that fine-tuning our generative model reduces discrepancies against ERA5 beyond the mean state. In addition to recalibrating the simulated statistics, \genevra can produce additional joint realizations under prescribed conditioning. We next examine how this sampling capability translates into the representation of distributional tails and record-level monthly anomalies.

\subsection*{Generating out-of-distribution extremes}

\begin{figure}[H]
    \centering
    \includegraphics[width=1.0\linewidth]{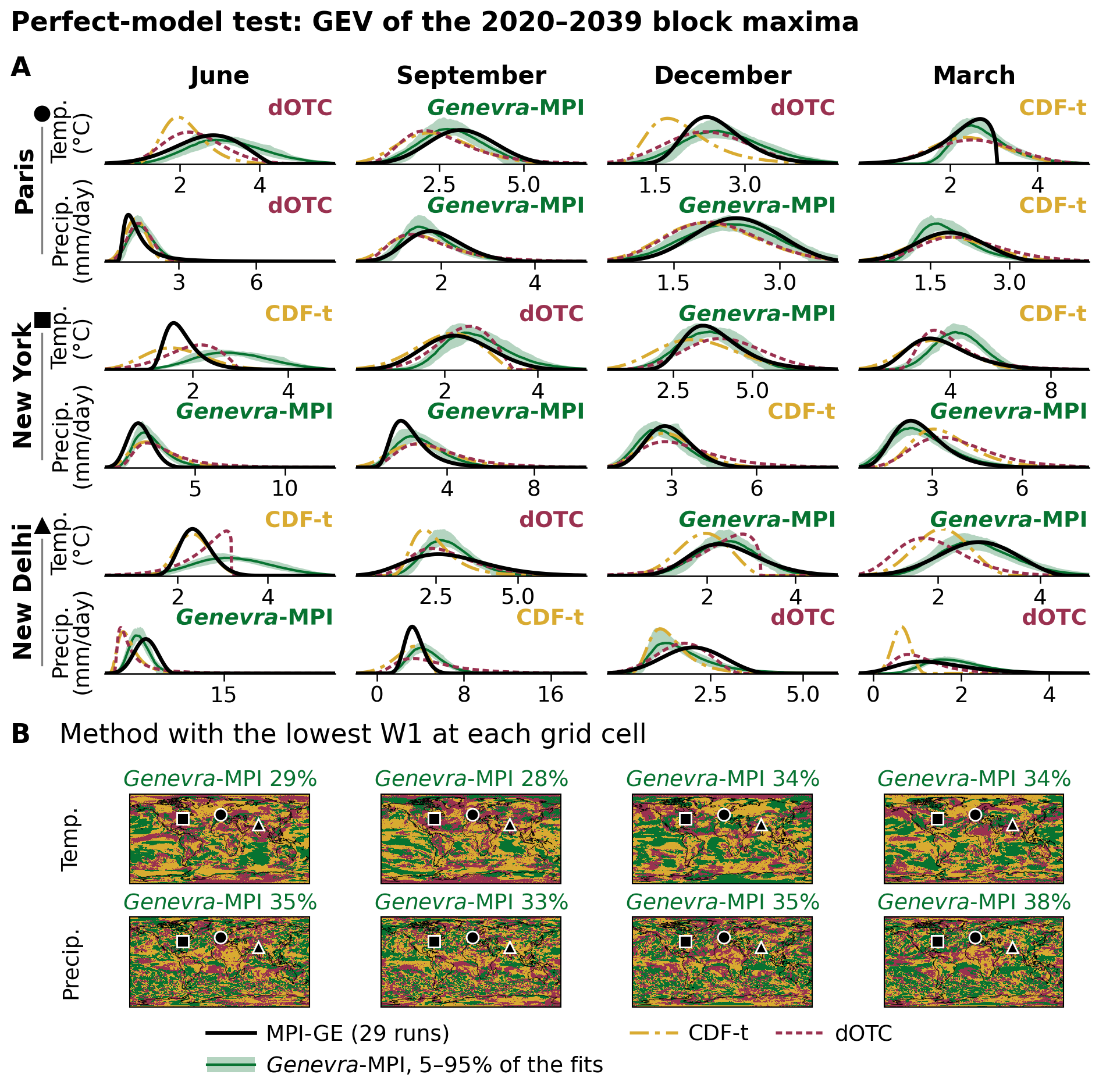}
    \caption{\textbf{Block-maximum distributions in the perfect-model experiment.}
(A) Generalized extreme value (GEV) distributions fitted to 2020–2039 block maxima for June, September, December, and March. The three pairs of rows show results for Paris, New York, and New Delhi, with temperature above precipitation in each pair. Black curves represent the reference GEV fitted to the 29 MPI-GE members held out from adaptation. Green curves show the GEV fitted to \genevrampi, with shading indicating the 5th–95th percentile range across repeated fits. Gold and burgundy curves represent CDF-t and dOTC, respectively. Colored method labels above each panel indicate which method yields the smallest 1-Wasserstein distance to the reference GEV.
(B) Global maps showing, at each grid cell, which of the three methods (\genevrampi, CDF-t or dOTC) yields the GEV closest to the reference GEV, measured by the 1-Wasserstein distance between the two fitted distributions; colors follow panel A. Green annotations give the percentage of the global area where \genevrampi is closest, for each month and variable. Symbols mark Paris (circle), New York (square) and New Delhi (triangle).
}
\label{fig:gev_part3}
\end{figure}

\begin{figure}[H]
    \centering
    \includegraphics[width=1.0\linewidth]{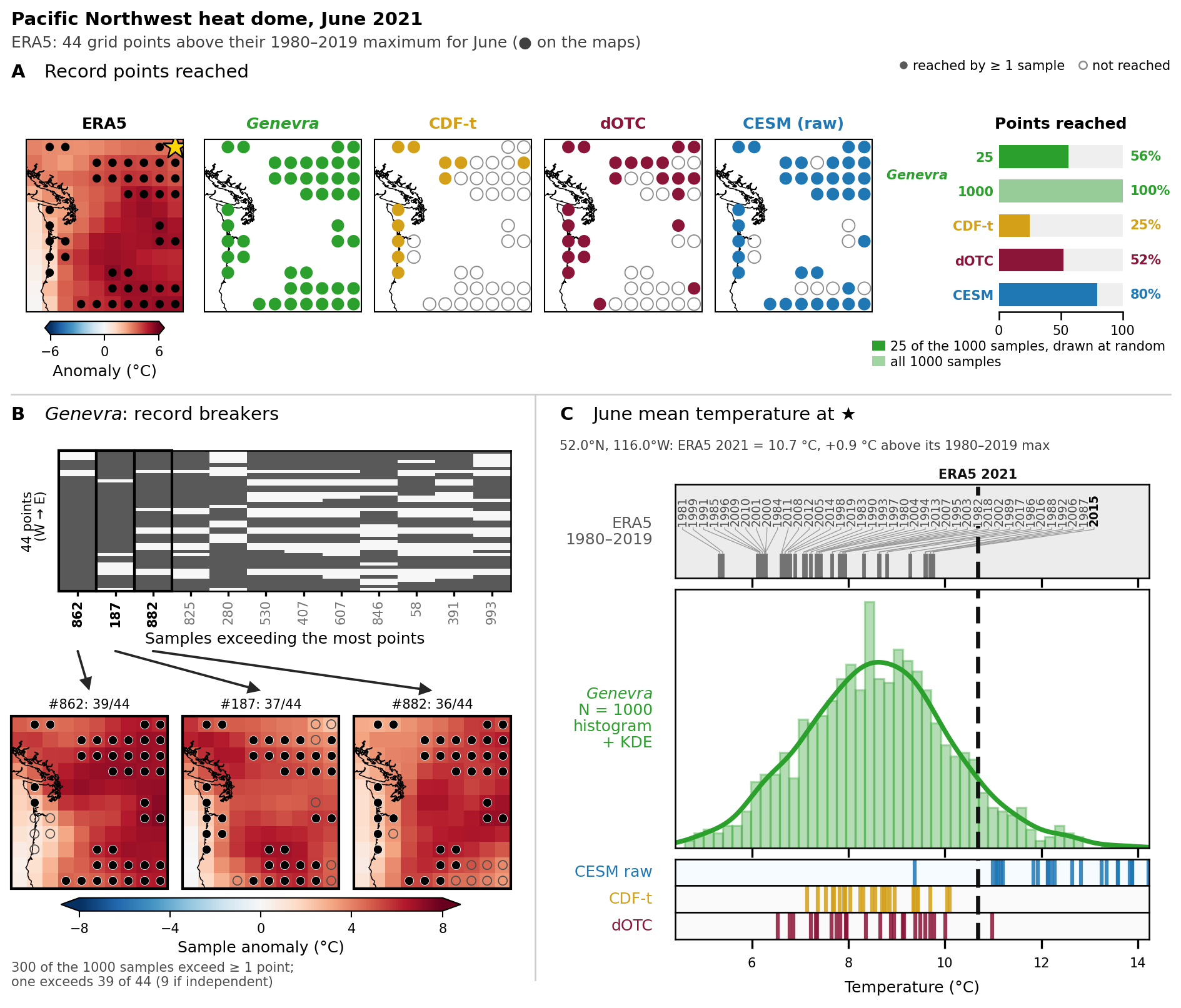}
    \caption{\textbf{Sampling monthly temperature records associated with the June 2021 Pacific Northwest heat event.}
(A) ERA5 June 2021 temperature anomalies relative to the 1980--2019 June climatology and grid cells where June 2021 temperatures exceeded all previous June values in ERA5. In the method-specific maps, filled circles indicate record cells where at least one realization reaches or exceeds the June 2021 ERA5 temperature, whereas open circles indicate cells where this threshold is not reached. Bars show the fraction of the 44 record cells reached by 1,000 realizations from \genevra, a random subset of 25 generated realizations, and the 25-member raw, CDF-t-, and dOTC-corrected CESM2-LENS ensembles.
(B) Exceedance patterns across selected generated realizations and temperature anomaly maps for the three realizations reaching the greatest number of record cells. In the binary exceedance matrix, rows represent record cells ordered from west to east, and columns represent individual realizations. Filled circles on the anomaly maps mark cells where the June 2021 ERA5 temperature is reached or exceeded.
(C) Distribution of June mean temperatures at the starred grid cell (52°N, 116°W). Shown are historical ERA5 temperatures, 1,000 generated temperatures summarized by a histogram and kernel density estimate, and temperatures from the raw and bias-corrected CESM2-LENS ensembles. The vertical dashed line indicates the June 2021 ERA5 temperature (10.7°C).}
\label{fig:extreme_part3}
\end{figure}

Once calibrated on ERA5, \genevra can be sampled under various prescribed month and forcing CO$_2$ level, producing ensembles much larger than CESM2-LENS and at a fraction of the cost in time and resources (see Materials and Methods). 
These samples are intended to represent plausible monthly climate states drawn from the ERA5-calibrated distribution. In this section, we assess whether they remain realistic in the distribution tails, where calibration data are most limited.
For comparison, we fitted generalized extreme value (GEV) distributions to monthly block maxima and compared the adapted generator and statistical bias-correction methods against this reference. Because the ERA5 test period is too short for reliable GEV fitting, we perform this comparison in a perfect-model setting. For each calendar month, we define the block maximum of each realization as its largest value over 2020–2039, yielding one maximum per realization. The reference GEV is fitted to the 29 maxima from the held-out MPI members. For the generator, we randomly select 29 of its 100 realizations, fit a GEV to their maxima, and repeat this procedure 100 times. The resulting 5th–95th percentile range is shown in Fig.~\ref{fig:gev_part3}. For the bias-correction methods, GEV distributions are fitted to the maxima from the 25 corrected CESM2-LENS members.
Over the globe, \genevrampi yields the GEV distribution closest to the reference over 28--34\% of the area for temperature and 33--38\% for precipitation, depending on the month (Fig.~\ref{fig:gev_part3}-B), with no coherent regional pattern for either variable. 
Across the three selected locations, \genevrampi provides the closest match to the perfect-model reference in 10 of the 24 month–variable combinations (Fig.~\ref{fig:gev_part3}-A), but performs worst in others, notably for June temperature in New York and New Delhi. Its performance relative to the Gaussian-process (GP) baseline is more favorable before fine-tuning: \genevrapre produces GEV distributions closer to the CESM2-LENS reference in 9 of the 12 temperature cases and 10 of the 12 precipitation cases (Fig.~S4). This is expected, as the generator is evaluated against the ensemble on which it was trained. However, this comparison does not account for the key distinction between our approach and statistical bias correction: the stochastic nature of the generator.
Indeed, statistical bias correction methods such as CDF-t and dOTC retain the ensemble size of the parent model, whereas \genevra can produce additional stochastic realizations at negligible computational cost. This distinction is particularly relevant for rare extremes, as larger ensembles are more likely to sample events comparable to or exceeding observed records. To quantify the practical implications of this added sampling capacity, we examine monthly extremes that exceeded the historical records established over 1980–2019.
We then selected ERA5 months over the test period 2020-2025 that broke a climate record over an entire region, and retained events that ranged from heat waves to heavy rainfall across seasons and continents (section~S10). These comparisons characterize monthly temperature extremes and their representation in finite ensembles, rather than the probability of the daily heatwave. We focus here on the Pacific Northwest heat dome of June 2021, a canonical case that exceeded previous regional records by several standard deviations~\cite{philip2022pnw, white2023pnw} and fell outside the range simulated by most ESM ensembles~\cite{bartusek2022pnw}. For each event, we drew 1000 realizations from \genevra, conditioned only on the month and the forcing level, and compared them with 25 CESM2-LENS members before and after statistical correction.
Among the grid points where ERA5 broke its record, samples from \genevra reach the record everywhere, whereas the CDF-t and dOTC bias-corrected ensembles reach it only at the margins and leave the core of the heat dome untouched (Fig.~\ref{fig:extreme_part3}A). Raw CESM2-LENS reaches many record cells, but simply because the model is too warm so that its temperature distribution is shifted towards high values, so that even a random draw of 25 generated realizations outperforms both corrections. These record values are not scattered noise: single realizations of \genevra break the record over almost the entire region at once, forming one coherent heat anomaly with the extent and amplitude of the observed event (Fig.~\ref{fig:extreme_part3}B). At a selected inland grid point (52°N, 116°W), the 2021 value exceeds the entire 1980–2019 ERA5 record by 0.9°C and nearly all bias-corrected realizations, whose maxima are constrained by those of their parent ensemble (Fig.~\ref{fig:extreme_part3}C). By contrast, the generated distribution has a smooth tail extending beyond the observed value. Rather than relying on bias correction to reproduce the record, the generator captures it through stochastic sampling, exploring a region of the distribution rarely reached by the original ensemble of 25 members but more extensively sampled by 1000 draws (an arbitrary experimental choice that can be readily extended).
Several other record-breaking events are shown in section~S10, with the same analysis. The generator reaches the record more widely than the statistical corrections in 10 of the 12 cases, 
and its advantage is the largest where the parent ensemble lacks the event entirely,
as for the Siberian heatwave of 2020 or extreme rainfall over arid regions. 
In summary, pretrained on an ESM ensemble and fine-tuned on reanalysis, \genevra matches statistical bias correction where the record is well sampled, and goes beyond it where the record is limited, which is precisely where most climate hazard lies \cite{fischer2021recordshattering, thompson2017unseen, thompson2022pnw}.

\section*{Discussion}

This study demonstrates that \genevra, a two-stage generative AI emulator, combining a deterministic model of the forced climate response with a conditional flow-matching model of internal variability, can learn both the forced signal and the evolving characteristics of internal variability in an Earth system model ensemble, adapt these distributions toward reanalysis, and generate extremes beyond the historical record. Three main findings emerge. First, the pretrained generator reproduces held-out members of its source ensemble with a discrepancy comparable to that between two independent subsets of the ensemble, approaching the natural limit imposed by internal variability. Second, fine-tuning achieves performance comparable to state-of-the-art statistical bias correction in representing the mean state, tail statistics, and inter-variable dependence. 
Third, and most importantly, because it can be sampled at low cost far beyond the size of the parent ensemble, \genevra reaches observed monthly records absent from the historical archive better than bias-corrected ensembles, whose size is bounded by the number of available climate-model simulations, while ensuring spatially coherent states.

Beyond the fine-tuning period, future generation from \genevra is constrained by CESM2-LENS, as demonstrated by the perfect-model experiment. Indeed, in this case after adaptation to an MPI member, the forced response follows MPI over the fine-tuning years and then converges back to the CESM2-LENS trend. Anchoring the future on one physically based model keeps projections consistent with its dynamics but one could instead fit the forced response entirely on the target and follow its physics, at the cost of extrapolating a trend from a much shorter record \cite{immorlano2026guiding}. The pointwise MLP that carries this forced signal therefore reflects a broader question in climate emulation: which aspects of the climate system can be captured by simple, inexpensive models, and which require more complex tools such as generative models. Linear or weakly nonlinear emulators can already reproduce the ensemble-mean forced response and its spatial pattern with high fidelity~\cite{bassetti2024diffesm3d}, and statistical emulators such as MESMER and MESMER-M likewise separate a smooth forced response from a stochastic residual module~\cite{beusch2020mesmer}. The expensive part, and the part that justifies a generative model, is the stochastic, spatially coherent, multivariate internal variability, especially in its
tails. By isolating the forced signal in an MLP, we let the flow-matching model focus specifically on the component that simpler methods cannot handle, and we made the division between deterministic and stochastic modeling explicit. Accounting for internal variability in this way is also necessary for fair benchmarking of deep-learning climate emulators, since internal variability can dominate the local signal, especially for precipitation~\cite{lutjens2024internalvariability}.

Even though our generative model is performing well on extremes, its generated ensemble also shares some of the limitations of the data it was trained on.
Indeed, we trained our model under a single forcing trajectory (SSP3-7.0) and fine-tuned it from a single model-reanalysis pair (CESM2-LENS to ERA5), although nothing in the framework is specific to this choice. Training on more scenarios would diversify the training distribution, supply more data for tail estimation, and could improve generalization to intermediate or low-forcing futures. Our ensembles sample internal variability, but not the disagreement between models, even though that disagreement dominates regional projections. 
Representing this structural uncertainty would require training on several ESMs, for instance by conditioning the generator on the source model but whether such a multi-model generator remains accurate for each model is an open question.
The strength of the adaptation, that is in our case, how much fine-tuning is allowed to modify the distribution learned during pretraining, is itself a modeling choice, and one that our data constrain poorly. 
Domain adaptation by fine-tuning to historical reanalysis data adjusts the full joint distribution rather than solely the marginals, but this generally comes at a practical cost, and our setting inherits the central difficulty of transfer learning from model output to observations~\cite{immorlano2024transfer, keisler2026serpentflow}: the target provides a single short realization, so the adaptation data are orders of magnitude smaller than the pretraining data. Updating all weights would degrade the variability structure learned from the source ensemble, and the generator would reproduce the reanalysis climatology but lose the internal variability it was trained to represent. Updating too few parameters would leave the source biases intact. No held-out target distribution exists against which to arbitrate, since the single ERA5 trajectory is already used for calibration. Our results are consistent with this tradeoff: adaptation moves the temperature-precipitation dependence away from CESM2-LENS towards but without exactly reaching ERA5, and we expect a stronger adaptation to pull it further away from the original model, at the cost of reduced spread, interannual variability and inter-variable information inherited from the source ensemble, a dependence we did not quantify here. We restricted fine-tuning to low-rank adapters and monitor source-domain diagnostics, but the underlying tension is structural: gaining realism wrt observations costs diversity relative to the ensemble, a controllability-realism tradeoff recently formalized for conditional generative emulators~\cite{immorlano2026guiding}. That recent work proposes an inference-time alternative, interpolating between simulator and observational conditional score functions through a tunable guidance scale. This leaves the pretrained weights untouched and makes the position along this tradeoff explicit rather than an implicit consequence of the training schedule. Comparing weight-space fine-tuning with inference-time guidance on the same extreme-event task is a natural next step, and we expect the two to differ most in the upper tail, where the adaptation is least constrained by data.

The clearest shortcoming of the generator itself is a tendency toward slight under-dispersion in temperature: before adaptation, the spread of the generated ensemble is a bit narrower than that of the held-out CESM2-LENS members over most of the globe, with standard-deviation ratios below one (median standard-deviation ratio of 0.91-0.94 for temperature, against 1.02-1.03 between two subsets of CESM2-LENS; fig.~S5, table~S5). We hypothesize that this reflects, at least in part, the absence of temporal memory. The generator produces independent monthly fields, not temporally autocorrelated trajectories: successive months share their conditioning but have no memory of one another. Yet, a large share of monthly temperature variance is carried by slow, persistent modes, such as ENSO, sea-surface temperature anomalies, soil moisture and sea ice, whose state in a given month is set by the ocean and land memory of the preceding months. Without that context, the generator must reconstruct these modes from noise for every month, and a distribution-matching objective can be partly satisfied by drawing them toward climatology. If this is the cause, conditioning each month on the preceding ones, or generating sequences jointly, would address this limitation.

Precipitation given its stochasticity and variability is naturally more challenging to emulate than temperature. First, global mean precipitation trends in ERA5 are less reliable than those of temperature, as they are not directly constrained by observations and inherent changes in the assimilated record. As a result, the forced precipitation response fitted on ERA5 inherits these artefacts, such as the dip of the 1990s visible in Fig.~5B, and should be interpreted with caution. Also, at the finest scales, \genevrapre and \genevra do not recover all the CESM2-LENS and ERA5 spectral variance. This points to a recurring difficulty for the present framework. Temperature and precipitation are organized on very different spatial scales, and a single loss in grid space weights all of them by their variance rather than by their physical relevance. The spectral term we add during adaptation is used as a partial remedy as it corrects the distribution of variance across wavenumbers, but globally, without distinguishing where in space the missing variance should be restored. Wavelet bases ~\cite{mallat1989wavelet} are a natural tool for this type of problems and have recently been combined with flow matching technique reducing spectral biases ~\cite{waveletflowmatching}. For our problem, this would be an attractive solution given the fact that the CESM2-to-ERA5 gap is itself scale-dependent and concentrated at high wavenumbers, so an adaptation parameterized by scale could target it directly. Whether this translates into better-resolved tails, rather than only smoother-looking fields, remains an open question.

The present framework also offers several opportunities for further development. Monthly resolution provides a useful basis for climate-hazard diagnostics at seasonal timescales, but extending the emulator to daily fields would enable a more detailed representation of short-duration precipitation extremes, atmospheric rivers, and multi-day heatwave and rainfall persistence. Such an extension is a natural next step, although it would require greater model capacity to capture the richer temporal structure of daily variability and extremes. Similarly, while ERA5 provides a valuable observational reference for adapting the generator, it remains subject to uncertainties associated with the underlying assimilation model, changes in the observing system, and limited observations in data-sparse regions. These uncertainties should be considered when interpreting the fine-tuned simulations. Finally, the ability to generate extremes beyond the historical record is a promising feature of the framework, although the reliability of such extrapolation depends on the learned conditioning and the support of the training data. These generated extremes are therefore best interpreted as physically plausible realizations from a calibrated emulator, offering a means to explore climate states that are not represented in the available simulation archive, rather than as guaranteed future events.

In summary, \genevra opens practical avenues to assess past and future extreme events. In addition, because month, forcing level and random seed can be varied independently as drivers of the generative model, the model could support controlled counterfactual sampling: it can isolate how the probability of a regional extreme changes between two forcing states while holding the sampling protocol fixed, which is precisely the quantity needed for event-attribution studies~\cite{philip2020protocol}. Overall, \genevra offers a scalable path between two imperfect resources, computationally expensive climate-model ensembles and observationally realistic but historically limited reanalyses. By generating large, joint, physically structured ensembles at low cost, it could support extreme-event attribution, infrastructure stress testing and probabilistic climate services.

\section*{Materials and Methods}

\subsection*{Datasets}

\paragraph{Choice of variables}

We train \genevra on near-surface temperature (\texttt{t2m}, in K, displayed in
$^\circ$C) and precipitation rate (\texttt{pr}, in mm\,day$^{-1}$)
simultaneously. This multivariate formulation matters because
temperature and precipitation are not independent: their joint
distribution reflects land--atmosphere coupling, convective regimes,
drought conditions, and large-scale circulation. Learning both variables
jointly helps preserve physical correlations that would be weakened by
variable-by-variable modeling. The two variables also pose a deliberate
contrast: near-surface temperature is relatively smooth, close to
Gaussian, and dominated by large-scale low-frequency variability,
whereas precipitation is intermittent, stochastic, non-Gaussian, and
rich in high-frequency spatial variability. This makes the joint
temperature-precipitation problem a stringent test of the generator.

The conditioning variables are the globally averaged atmospheric CO$_2$
concentration (\texttt{co2conc}, in ppm) and the aerosol optical depth
field at 550~nm (\texttt{AOD}, dimensionless), used respectively as a compact proxy for the greenhouse-gas-driven forced response and as a spatially resolved representation of the radiative effect of aerosols. A static land fraction mask (\texttt{lsm}, dimensionless, from Natural
Earth) is supplied as an additional input channel to the generator, so
that the network can distinguish the two surface regimes, whose
variability statistics differ markedly at monthly resolution. The role
of each variable in the two model components is summarized in table~S1.

All data are used at monthly temporal resolution on a common
$1^\circ$ latitude-longitude grid ($180 \times 360$ cells, latitudes
$-90^\circ$ to $89^\circ$).

\paragraph{Data origin and scope}

We use a combination of Earth system models and reanalyses: CESM2-LENS
for pretraining, ERA5 together with NOAA CO$_2$ observations for
fine-tuning, and an independent large ensemble for the perfect-model
experiment. CESM2-LENS was chosen for its large number of realizations
under identical external forcing, which is the property the pretraining
stage requires: its members differ only through internal variability, so
the distribution the generator learns is exactly the quantity of
interest. Of the 50 available members, 25 are used to train and validate the
generator and 25 further members are held out for evaluation
(table~S4).

The perfect-model experiment uses the Max Planck Institute Grand
Ensemble with CMIP6 forcing \cite{olonscheck2023mpige}, based on
MPI-ESM1.2-LR \cite{mauritsen2019mpiesm}, which provides 30 realizations under SSP3-7.0. One realization plays the role of the observational target during adaptation and the remaining 29 provide a reference distribution over an evaluation period held out from adaptation. The full protocol is described in Supplementary Section~S9.

Table~\ref{tab:datasets} summarizes the datasets and the preprocessing applied to each.

\begin{table*}[!t]
\centering
\scriptsize
\caption{\textbf{Datasets used in the study and preprocessing applied.}
All fields are brought to a common $1^\circ$ grid and cropped to
$180 \times 360$ cells.}
\label{tab:datasets}
\renewcommand{\arraystretch}{1.4}
\setlength{\tabcolsep}{4pt}
\begin{tabular}{|p{1.4cm}|p{2.0cm}|p{1.5cm}|p{1.9cm}|p{2.1cm}|p{1.9cm}|p{1.7cm}|p{2.2cm}|}
\hline
\textbf{Type} & \textbf{Source} & \textbf{Variables} & \textbf{Native resolution} & \textbf{Regridding} & \textbf{Time range} & \textbf{Dimensions} & \textbf{Platform} \\
\hline

Forcing
& input4MIPs
& CO$_2$
& global, annual
& forward-fill to monthly
& 1850--2100, historical $+$ SSP3-7.0
& time
& input4MIPs / ESGF \\
\hline

\multirow{4}{*}{ESM}
& \multirow{2}{*}{CESM2-LENS}
& \texttt{t2m}, \texttt{pr}
& 192×288 (0.9°×1.25°)
& bilinear to $1^\circ$
& 1850--2100, historical $+$ SSP3-7.0
& member, time, lat, lon
& NCAR / UCAR; cmip6 50 members \\
\cline{3-8}

&
& \texttt{AOD}
& $192 \times 288$
& bilinear to $1^\circ$
& 1850--2100, historical $+$ SSP3-7.0
& time, lat, lon
& CESM2-LENS, \texttt{r2i1p1f1}, single realization \\
\cline{2-8}

& \multirow{2}{*}{MPI-GE}
& \texttt{t2m}, \texttt{pr}
& native grid T63
& bilinear to $1^\circ$
& 1850-2100, historical $+$ SSP3-7.0
& member, time, lat, lon
& ESGF; 30 members \\
\cline{3-8}

&
& \texttt{AOD}
& $1^\circ$
& none
& 1850-2100, historical $+$ SSP3-7.0
& time, lat, lon
& ESGF, \texttt{r1i1p1f1} \\
\hline

\multirow{2}{*}{Reanalysis}
& ERA5
& \texttt{t2m}, \texttt{pr}
& $1^\circ$ ($181\times360$)
& monthly means computed in pipeline
& 1980-01-01 to 2026-03-27
& time, lat, lon
& Copernicus CDS \\
\cline{2-8}

& MERRA-2 \cite{randles2017merra2aerosol}
& \texttt{AOD}
& $0.5^\circ \times 0.625^\circ$ ($361\times576$)
& bilinear to $1^\circ$
& 1980-01 to 2026-02
& time, lat, lon
& NASA GES DISC, \texttt{tavgM\_2d\_aer\_Nx} \\
\hline

Observations
& NOAA GML
& CO$_2$
& global, annual
& annual value repeated over the 12 months
& 1980-2025
& time
& NOAA Global Monitoring Laboratory \\
\hline

Static
& Natural Earth
& binary land mask
& $1^\circ$
& none
& static
& lat, lon
& Natural Earth \\
\hline

\end{tabular}
\end{table*}

\subsection*{Methods}

\subsubsection*{Problem setting}

We formulate the problem as a domain adaptation task between a source
climate distribution and a target observational distribution. In this
study, the source domain $\mathcal{S}$ corresponds to CESM2-LENS and
the target domain $\mathcal{T}$ corresponds to ERA5. We use the
generic notation $\mathcal{S}$ and $\mathcal{T}$ to emphasize that
the framework is not specific to this particular pair of datasets.

We use two related conditioning vectors. The forced-response model is
conditioned on
\begin{equation}
z_\mu = (m,\, c_{t},\, \mathbf{s}),
\end{equation}
where $m$ is the calendar month, $c_{t}$ the globally averaged
atmospheric CO$_2$ concentration and $\mathbf{s}$ the grid-cell
position, encoded through Fourier features of latitude and longitude.
The flow-matching model is conditioned on the enriched vector
\begin{equation}
z_\theta = (m,\, c_{t},\, a_{t},\, \ell),
\end{equation}
where $a_{t}$ denotes the aerosol optical depth field and $\ell$ the
static land-ocean mask. CO$_2$ is a global scalar, whereas aerosol
optical depth is a two-dimensional field and is therefore supplied to
the network as an additional input channel rather than as an embedding.

Let $Y^{d}_{z_\theta,r}$ denote a raw multivariate climate field
in domain $d \in \{\mathcal{S},\mathcal{T}\}$, for
realization $r$, and conditioning vector $z_\theta$. The field $Y$
contains the target variables, here near-surface temperature and
precipitation. The realization index $r$ denotes either an ensemble
member in the source domain or the single available realization in the
target domain.

We decompose each climate field into a deterministic forced component and a stochastic residual:
\begin{equation}
Y^{d}_{z_\theta,r}
=
\mu^{d}_{\phi}(z_\mu)
+
X^{d}_{z_\theta,r}.
\end{equation}
$ \mu^{d}_{\phi}(z_\mu) $ is the first-order forced and seasonal
response, estimated with the point-wise MLP. In the source domain we
train it on the ensemble mean of the 25 training and validation
members of the flow-matching stage, and subtract the same trend from every individual realization. It depends on month, CO$_2$ concentration and spatial position, but not on aerosol optical depth and not on the realization index. The residual $X$ therefore contains the realization-dependent internal variability around a single common forced response.

The generative model is trained on residual fields. In the source
domain, the pretraining objective is to learn
\[
p^{X}_{\theta,\mathcal{S}}(X \mid z_\theta),
\]
the conditional distribution of residual internal variability in
$\mathcal{S}$. We recover the corresponding distribution of raw climate
fields by adding back the forced component:
\begin{equation}\label{eq:reconstruction}
\hat{Y}^{d}(s)
=
\mu^{d}_{\phi}(z_\mu,s)
+
\hat{X}^{d}(s),
\qquad
\hat{X}^{d} \sim p^{X}_{\theta,d}(X \mid z_\theta).
\end{equation}
This reconstruction is the same for both domains; only the
parameters $\theta$ and the forced component $\mu^{d}_{\phi}$ change
between pretraining and fine-tuning.

This decomposition separates the learning problem into two parts: the
MLP captures the smooth forced response, while the flow-matching model
learns the stochastic residual variability, regional anomalies, and
joint dependence between temperature and precipitation.

\subsubsection*{Preprocessing and standardization}

We bring all datasets onto a common $1^\circ$ latitude--longitude grid
and crop them to $180 \times 360$ cells spanning latitudes $-90^\circ$
to $89^\circ$.

We train the forced-response model on the ensemble mean of the training
members, standardizing inputs and outputs per grid cell. We obtain the
residual of a given realization by subtracting the fitted trend, using
the same trend for every member. We then standardize the residuals by a
single global scalar per variable, taking the mean and standard
deviation jointly over time and space on the training and validation
members. We standardize aerosol optical depth by a global mean and
standard deviation, scale CO$_2$ by min-max, and use the land-ocean mask
unscaled.  For the flow matching step, all these statistics are computed once in the source domain and reused unchanged during fine-tuning, including for the MERRA-2 and MPI-GE aerosol fields, so that the pretrained generator receives its inputs in the same units in both stages.

\paragraph{Treatment of precipitation.}

\label{sec:clip}
Our model generates monthly precipitation in mm\,day$^{-1}$ as the sum of a trend and a generated residual. This sum can be negative, and negative values are set to zero before any evaluation. We quantify this step over 100 samples per configuration, with cos-latitude weighting over all grid cells and months. For the model pretrained on CESM2-LENS, 2.2\,\% of the values generated over 1990-2020 are clipped (4.2\,\% over land), fewer than the share of CESM2-LENS months below 0.1\,mm\,day$^{-1}$ over the same period (6.4\,\%; 11.9\,\% over land); clipping raises mean precipitation by 0.002\,mm\,day$^{-1}$ on global average (0.05\,\% of the mean) and by at most 0.09\,mm\,day$^{-1}$ at a grid cell. For the model fine-tuned on ERA5, 4.6\,\% of the values generated over 2020-2025 are clipped (8.2\,\% over land), raising mean precipitation by 0.009\,mm\,day$^{-1}$ (0.3\,\% of the mean) and by at most 0.35\,mm\,day$^{-1}$ at a grid cell. Clipped values concentrate in arid regions, with 40\,\% of the values in the Sahara, 34\,\% in eastern Arabia, 23\,\% in Sindh and 26\,\% in the Horn of Africa, where ERA5 itself has 84, 74, 43 and 26\,\% of months below 0.1\,mm\,day$^{-1}$ over the same period. The mass at zero created by clipping therefore does not exceed the observed frequency of nearly dry months in these regions, although it can make dry records trivially reachable where the two are comparable (section~S10).

\subsubsection*{Flow-matching generative model}

Flow matching defines a continuous transport between a simple source
distribution and the target residual distribution
\cite{tong2023cfm,albergo2023interpolants}. Let \[p_0 = \mathcal{N}(0,I)\]
be a Gaussian source and let $p_1$ denote the empirical distribution
of residual climate fields. The goal is to learn a time-dependent
velocity field
\begin{equation}
u_\theta : \mathbb{R}^{d} \times [0,1] \times \mathcal{Z}
\rightarrow \mathbb{R}^{d},
\end{equation}
which transports samples from $p_0$ to $p_1$ through the ordinary
differential equation
\begin{equation}
x(0) = x_0 \sim p_0,
\qquad
\frac{d x(\tau)}{d \tau}
= u_\theta(x(\tau),\tau,z_\theta),
\qquad
\tau \in [0,1].
\end{equation}
Once the velocity field is learned, sampling requires only drawing
$x_0 \sim p_0$ and integrating this ODE from $\tau=0$ to $\tau=1$.

For intuition, standard conditional flow matching samples a target
residual field $x_1 \sim p_1$ and defines the linear interpolation
$x_\tau = (1-\tau)x_0 + \tau x_1$, with target velocity
$u_\tau = x_1 - x_0$, constant along the path. We train the network
to regress this velocity:
\begin{equation}
\mathcal{L}_{\mathrm{CFM}}(\theta)
=
\mathbb{E}_{\tau,x_0,x_1}
\left[
\left\|
u_\theta(x_\tau,\tau,z_\theta) - (x_1-x_0)
\right\|^2
\right].
\end{equation}

In practice, we replace the linear interpolant with a
variance-preserving conditional path, which provides smoother
probability paths and better-behaved gradients near the endpoints:
\begin{equation}
x_\tau
=
\underbrace{\cos\!\left(\tfrac{\pi \tau}{2}\right)x_0
+
\sin\!\left(\tfrac{\pi \tau}{2}\right)x_1}_{\textstyle \mu_\tau}
\;+\;
\sigma \varepsilon ,
\qquad \sigma = 0.1 ,
\end{equation}
where the perturbation amplitude $\sigma$ is constant along the path and
$\varepsilon$ is drawn from a sub-Gaussian $\alpha$-stable distribution
with $\alpha = 1.7$. We obtain the target velocity by differentiating
the deterministic part of the path; it does not depend on $\varepsilon$:
\begin{equation}
u_\tau
=
\frac{d \mu_\tau}{d\tau}
=
-\tfrac{\pi}{2}
\sin\!\left(\tfrac{\pi \tau}{2}\right)x_0
+
\tfrac{\pi}{2}
\cos\!\left(\tfrac{\pi \tau}{2}\right)x_1 .
\end{equation}

At generation time, we draw $x_0 \sim \mathcal{N}(0,I)$ and integrate
the learned ODE with an explicit Euler solver using $N=50$ uniform steps
($\tau_i = i/50$, $i = 0,\dots,49$). The final state $x_{\tau=1}$ is a
generated residual anomaly; we recover the physical climate field
through Eq.~\eqref{eq:reconstruction}. We generate 100 members per conditioning date for the distributional diagnostics, and 1000 for the 2020-2025 time range after fine-tuning.

\subsubsection*{Neural architecture}

We here describe the neural networks that parameterize the velocity
field and the forced response.

\paragraph{Spherical attention U-Net.}
We parameterize the velocity field $u_\theta$ by an encoder-decoder
U-Net with attention, adapted to the spherical geometry of the data. All
convolutions use circular padding in longitude and zero padding in
latitude, so that the network is continuous across the date line while
treating the poles as boundaries.

The base width is $\texttt{ch}=96$, with channel multipliers
$\texttt{ch\_mult}=[1,2,2,4,4]$, giving five resolution levels, from $128 \times 256$ down to $8 \times 16$, with $96/192/192/384/384$ channels. The encoder uses two residual blocks per
level and the decoder three. Single-head self-attention applies at
the $32 \times 64$ and $16 \times 32$ resolutions, with an additional
attention block at the $8 \times 16$ bottleneck. Normalization is
GroupNorm with 32 groups, the activation is SiLU, and dropout is set to
0.2. The backbone has 63.5~million parameters.

Conditioning enters through two distinct routes. We pass the calendar
month, encoded by its sine and cosine, $\sin(2\pi m/12)$ and $\cos(2\pi m/12)$, and the min-max
scaled CO$_2$ scalar each through a learned multilayer perceptron
producing a 384-dimensional embedding; we sum these with the sinusoidal
embedding of the flow time $\tau$ (projected from dimension 96 to 384)
and inject the result into every residual block through a learned
projection. We instead concatenate spatially resolved conditioners with
$x_\tau$ along the channel axis: the standardized aerosol optical depth
field, supplied raw without embedding, and the land-sea mask. The
network therefore takes four input channels and returns two.

\paragraph{Point-wise MLP.}
We estimate the forced component $\mu^d_\phi$ with a point-wise MLP
applied independently at each grid cell through $1\!\times\!1$
convolutions, so that it learns a forcing-to-climate mapping without
using spatial-neighbourhood information. The network projects the 27
input channels to a hidden width of 128 (GroupNorm with 8 groups,
GELU), applies two hidden blocks with a residual connection
(GroupNorm, GELU, Dropout2d 0.1), and projects to the two output
channels at $1^\circ$ resolution. The input concatenates the CO$_2$
scalar (1 channel), the sine and cosine month encoding (2 channels) and
a Fourier positional encoding of latitude and longitude (6 frequency
bands $\times$ 2 axes $\times$ sine and cosine, 24 channels). The model
has 37{,}634 parameters, three orders of magnitude fewer than the
generator, which is consistent with its role: it carries the smooth
forced signal, not the variability. Full hyperparameters appear in
table~S2.

\subsubsection*{Training objectives}

\paragraph{Area weighting.}
We weight both training objectives by grid-cell area. Each latitude row $j$
receives the exact area of its band, $A_j = \sin\phi_{j+1/2} - \sin\phi_{j-1/2}$,
normalized to unit sum, with a floor that keeps the polar rows from receiving
almost no gradient:
\begin{equation}
\tilde w_j = \max\!\left(\frac{A_j}{\sum_{j'} A_{j'}},\, \frac{c}{H}\right),
\qquad
w_j = \frac{\tilde w_j}{\sum_{j'} \tilde w_{j'}},
\qquad c = 0.5 ,
\end{equation}
where $H$ is the number of latitude rows (128 for the generator, 180 for the
forced-response model) and longitudes are averaged within each row. The floor
only affects rows poleward of about $72^\circ$; all other rows keep their
relative area weights. Diagnostics use pure area weights (Evaluation protocol).

\paragraph{Pretraining objective.}
We train the generator to regress the target velocity with an
area-weighted mean-square error,
\begin{equation}
\mathcal{L}_{\mathrm{FM}}(\theta)
=
\mathbb{E}_{\tau,x_0,x_1}
\left[
\sum_{j,k} w_{j,k}
\left\|
u_\theta(x_\tau,\tau,z_\theta) - u_\tau
\right\|^2_{j,k}
\right],
\end{equation}
sampling $\tau$ uniformly on $[0,1]$.

\paragraph{Forced-response objective.}
We train the point-wise MLP with a per-variable, area-weighted
root-mean-square error against the ensemble mean, augmented with an
explicit climatological bias penalty:
\begin{equation}
\mathcal{L}_{\mathrm{MLP}}(\phi)
=
\sum_{c} \sqrt{\sum_{j,k} w_{j,k}
\left(\mu_\phi - \bar{y}\right)^2_{c,j,k}}
\;+\;
\lambda_{\mathrm{bias}}
\sum_{c} \sqrt{\sum_{j,k} w_{j,k}
\left(\,\overline{\mu_\phi - \bar{y}}^{\,t}\,\right)^2_{c,j,k}} ,
\end{equation}
where $c$ indexes the output variables, $\bar{y}$ is the ensemble-mean
field and the overline denotes a time average. The second term is not
redundant with the first: a model can achieve a low pointwise error
while retaining a systematic offset of constant sign, and such an offset
would propagate directly into the residuals the generator is asked to
learn. We use $\lambda_{\mathrm{bias}} = 0.5$ during pretraining and
$1.5$ during fine-tuning.

\subsubsection*{Domain adaptation and fine-tuning}

After pretraining in the source domain, the objective shifts: we want
a generator for the target distribution
$p^{Y}_{\theta,\mathcal{T}}(Y \mid z_\theta)$. The difficulty is that
the target domain provides only one historical realization, whereas
the source domain provides an ensemble. We therefore use the
source-pretrained generator as a structured prior and fine-tune it on
target-domain residuals. At the residual level, domain adaptation can
be written as
\begin{equation}
p^{X}_{\theta,\mathcal{S}}(X \mid z_\theta)
\;\longrightarrow\;
p^{X}_{\theta,\mathcal{T}}(X \mid z_\theta).
\end{equation}
We then recover the target raw field through
Eq.~\eqref{eq:reconstruction}, using the target-domain forced
component $\mu^{\mathcal{T}}_{\phi}$.

The fine-tuning step adapts the residual distribution from
$\mathcal{S}$ to $\mathcal{T}$ while keeping the same conditional
generative structure. The goal is to preserve the physical variability
and forced-response structure learned from the source ensemble while
shifting generated samples toward the marginal distributions, spatial
structure, and multivariate dependence of the target domain.

\paragraph{Adaptation strategy.}
We adapt the pretrained generator using low-rank adaptation, which
injects trainable low-rank matrices into selected layers while keeping
the pretrained weights frozen \cite{hu2021lora}. We use rank $r = 24$
with scaling factor $\alpha = 32$, giving an effective scale
$\alpha/r = 1.33$. We apply adapters to the query, key, value and
output-projection modules of the 11 attention blocks, and to the
time-embedding projection of the 27 residual blocks, for 71 adapted
modules in total; we additionally unfreeze the output head
(\texttt{norm\_out} and \texttt{conv\_out}). Everything else remains
frozen, including the month, CO$_2$ and flow-time embeddings and all
normalization layers. This leaves 1{,}045{,}634 trainable parameters out
of 64{,}559{,}426, that is 1.62\%, with 98.4\% of the model frozen.

This restriction reflects the asymmetry between the two stages: the
source ensemble provides 25 members over eight decades of monthly
fields, whereas the target provides a single realization over four
decades. Confining the update to a low-rank subspace bounds how far the
representation learned during pretraining can be reorganized by a target
signal that is orders of magnitude smaller.

\paragraph{Fine-tuning loss.}
The fine-tuning objective combines three terms:
\begin{equation}
\mathcal{L}_{\mathrm{total}}
=
0.8\,\mathcal{L}_{\mathrm{FM}}
+ 0.2\,\mathcal{L}_{\mathrm{spec}}
+ 1.5\,\mathcal{L}_{\mathrm{bias}} .
\end{equation}
We evaluate the velocity-matching term $\mathcal{L}_{\mathrm{FM}}$ as
during pretraining, sampling $\tau$ uniformly. We evaluate the two
additional terms instead at a second flow time
$\tau_b = \mathrm{sigmoid}(z)$ with $z \sim \mathcal{N}(2, 0.4^2)$,
whose median is approximately $0.88$. Sampling $\tau_b$ close to the
data end of the path is deliberate: both terms compare a reconstructed
field to the target, and the one-step estimate
\begin{equation}
\hat{x}_1 = x_{\tau_b} + (1-\tau_b)\, u_\theta(x_{\tau_b}, \tau_b, z_\theta)
\end{equation}
is only informative when the remaining integration distance is short.

The spectral term compares the two-dimensional power spectra of the
reconstructed and target fields. After removing the spatial mean, we
take the orthonormal two-dimensional Fourier transform and normalize its
squared modulus to unit sum, giving a spectral density $P$. The loss is
the mean squared difference of log-spectra over all wavenumbers,
\begin{equation}
\mathcal{L}_{\mathrm{spec}}
=
\frac{1}{|\mathcal{K}|}
\sum_{(k_y,k_x) \in \mathcal{K}}
\left(
\log \hat{P}(k_y,k_x) - \log P(k_y,k_x)
\right)^2 ,
\end{equation}
applied without latitude weighting and without additional weighting of
high wavenumbers. The logarithmic form gives comparable weight to all
scales; the raw spectrum spans several orders of magnitude between the
largest and the smallest resolved scales, so an unnormalized comparison
would be dominated by the low-wavenumber range that the pretrained model
already reproduces well.

The bias term penalizes the area-weighted root-mean-square of the
batch-mean error map,
\begin{equation}
\mathcal{L}_{\mathrm{bias}}
=
\sum_{c} \sqrt{\sum_{j,k} w_{j,k}\, M_{c,j,k}^2} ,
\qquad
M = \mathbb{E}_{\mathrm{batch}}\!\left[\hat{x}_1 - y\right] ,
\end{equation}
and it drives the mean-state correction reported in the Results. Its
weight, 1.5, is the largest of the three, reflecting that mean-state
adjustment is the primary objective of the adaptation stage while the
velocity-matching term acts as a regularizer toward the pretrained
distribution.

\paragraph{Fine-tuning settings.}
Tables~S2 and~S3 report the complete configuration of the
forced-response model and of the generator, for both stages. The
fine-tuning stage uses a shorter schedule and, for the generator, a
comparable learning rate applied to a much smaller parameter set, by
design: the adaptation is intended to shift the learned distribution
rather than to relearn it.

\subsubsection*{Train/test splitting}

Table~S4 summarizes the train, validation and test splits used at each
stage, by member and by time period.

We do not split the two components in the same way, because they are not
evaluated against the same requirement. The generator is the object
under test and we hold it out both by member and, for the target domain,
in time. The forced-response model is a preprocessing step whose role is
to define the residual rather than to produce an assessed prediction;
since it estimates a quantity shared by all members by construction, we
fit it on the widest support available. In the target domain we
therefore fine-tune it over 1980-2025, with 2020–2025 used for validation only, rather than on the restricted
window used for the generator, following the same logic that would apply
to a linear regression used to detrend a series before modelling its
residual. One consequence is that the residual over the generator's test
period is not strictly independent of the trend-fitting data; we
consider this acceptable for a smooth first-order signal, and we assess
the extrapolation of the forced response directly in the perfect-model
experiment (Supplementary Section~S9).

\subsubsection*{Computational cost}

We performed all training and inference on single AMD Instinct MI300
accelerators of the Adastra supercomputer (GENCI-CINES). Training the
complete pipeline required 1 GPU-hour for the forced-response MLP on
CESM2-LENS, 20 GPU-hours for the 70-epoch pretraining of the
flow-matching generator, and less than 1 GPU-hour for the ERA5
adaptation of the MLP and of the LoRA adapters. Once trained, the
generator produces one global monthly field of temperature and
precipitation (50 Euler steps) in about 0.3~s on one GPU, including
post-processing and input/output. This amounts to about 4~s per
simulated year, about 5~min for one 1980-2060 realization, and about
8 GPU-hours for the 100-member ensembles analysed here. For comparison,
CESM2-LENS (1850-2100) used about $8\times10^{7}$ CPU core-hours
\cite{rodgers2021cesm2le}, that is about $3\times10^{3}$ core-hours per
simulated year.
In terms of energy, assuming a nominal power of 550\,W for one MI300A accelerator and about 10\,W per CPU core including node overhead, the generator requires about 0.6\,Wh per simulated year, against about 30\,kWh for CESM2-LENS, a ratio of order $10^{4}$-$10^{5}$. This comparison excludes the cost of training (about 22 GPU-hours, i.e.\ roughly 12\,kWh) and the fact that the generator relies on the climate-model simulations it was trained on.

\subsection*{Evaluation protocol}

\paragraph{Two evaluation regimes.}
The generator is evaluated in two regimes that call for different reference objects.
(i) \emph{Pretraining (distributional comparison).} For every conditioning month $t$, the $R=25$
held-out CESM2-LENS members, which share the same external forcing, are exchangeable draws from the
model's conditional distribution of monthly fields. The generator is compared with this ensemble
through its $N_s=100$ samples conditioned on the same month and forcing. Unless stated otherwise,
distributional statistics are computed across the ensemble dimension (members or samples) at fixed
$t$, and only then averaged over the months of a season and period. This avoids mixing the forced
trend and the seasonal cycle into the distributions being compared.
(ii) \emph{Fine-tuning (single-trajectory comparison).} ERA5 provides a single realization. \genevra is therefore evaluated through time-mean biases, temporal statistics and joint
distributions pooled over the months of a season within the test period (2020--2025). Pooling
assumes approximate stationarity within these short windows.

\paragraph{Data conventions.}
All metrics are calculated in physical units (°$C, {mm.day^{-1}}$), after the forced component $\mu_\phi^{d}$ has been added to the generated residual (Eq.~\ref{eq:reconstruction}). 
Seasons are defined by calendar months (DJF: December, January, February, MAM: March, April, May, JJA: June, July, August, SON: September, October, November) within the stated
period. 

\paragraph{Area weighting.}
Spatial averages use weights proportional to grid-cell area, normalized over the set $\mathcal{V}$
of valid (non-missing) cells of the domain considered:
\begin{equation}
  w_{j,k} = \frac{\cos\varphi_j}{\sum_{(j',k')\in\mathcal{V}} \cos\varphi_{j'}},
  \qquad
  \langle f\rangle = \sum_{(j,k)\in\mathcal{V}} w_{j,k}\, f_{j,k},
  \label{eq:areamean}
\end{equation}
where $j$ and $k$ index latitude $\varphi_j$ and longitude. The same weights define area-weighted
quantiles of a map (e.g.\ the domain median): the smallest value $v$ such that the cells with
$f_{j,k}\le v$ cover a fraction $\ge q$ of the valid area. Zonal-mean profiles are unweighted means
along longitude.

\paragraph{Sample sizes.}
The empirical Wasserstein distance and the GEV fits are sample-size dependent. For these, the
generated side is subsampled to the size of the reference ensemble (25 draws), as detailed below.
The joint-density and case-study figures show sources with their native sample sizes (reported in
each panel), because they are compared visually rather than through a sample-size-dependent
statistic.

\subsection*{Distributional metrics}

\paragraph{Mean bias and spread.}
For a source with realizations $r=1,\dots,R$ (members or samples; $R=1$ for ERA5), let
$x_{r,t,j,k}$ be the value at month $t$ and cell $(j,k)$, and let $\mathcal{T}$ be the set of
months of a season within the evaluation period. The time-mean bias against a reference is
\begin{equation}
  B_{j,k} = \frac{1}{|\mathcal{T}|}\sum_{t\in\mathcal{T}} \bar x^{\,\mathrm{gen}}_{t,j,k}
          - \frac{1}{|\mathcal{T}|}\sum_{t\in\mathcal{T}} \bar x^{\,\mathrm{ref}}_{t,j,k},
  \qquad
  \bar x_{t,j,k} = \frac{1}{R}\sum_{r=1}^{R} x_{r,t,j,k},
\end{equation}
and is summarized by its area-weighted mean absolute value $\mathrm{MAE}_B=\langle |B|\rangle$
(Eq.~\ref{eq:areamean}). The relative reduction reported in the Results is
$1-\mathrm{MAE}_B^{\mathrm{gen}}/\mathrm{MAE}_B^{\mathrm{CESM}}$.
In the pretraining regime, the spread is the ensemble standard deviation at fixed month,
$\sigma_{t,j,k} = \big[R^{-1}\sum_r (x_{r,t,j,k}-\bar x_{t,j,k})^2\big]^{1/2}$. It is compared
through the standard-deviation ratio
$\rho^{\sigma}_{j,k} = |\mathcal{T}|^{-1}\sum_{t\in\mathcal{T}} \sigma^{\mathrm{gen}}_{t,j,k}/\sigma^{\mathrm{ref}}_{t,j,k}$,
where $\rho^{\sigma}=1$ indicates a correctly dispersed generator.
For comparisons that involve ERA5, which has no ensemble dimension, the spread is instead the
temporal (interannual) standard deviation of monthly anomalies,
\begin{equation}
  s_{j,k} = \Big[\frac{1}{|\mathcal{T}|-1}\sum_{t\in\mathcal{T}}
            \big(x_{t,j,k}-\hat x_{m(t),j,k}\big)^2\Big]^{1/2},
  \label{eq:tempstd}
\end{equation}
where $\hat x_{m,j,k}$ is the mean of calendar month $m$ over the period. Removing
$\hat x_{m(t)}$ prevents the within-season seasonal cycle from inflating the spread. For
CESM2-LENS, $s$ is computed for each member and then averaged over members, so that model and
reanalysis spreads are like-for-like (Fig.~1).

\paragraph{Higher-order moments.}
Skewness and excess kurtosis are estimated at each cell and month across the ensemble dimension,
with the moment estimators
\begin{equation}
  g_1 = \frac{m_3}{m_2^{3/2}},\qquad g_2 = \frac{m_4}{m_2^{2}} - 3,\qquad
  m_p = \frac{1}{R}\sum_{r=1}^{R}\big(x_{r}-\bar x\big)^p .
\end{equation}
They are then averaged over $\mathcal{T}$. For each moment $M$, the pointwise bias
$B^{M}_{j,k}=M^{\mathrm{gen}}_{j,k}-M^{\mathrm{ref}}_{j,k}$ is summarized by
$\mathrm{MAE}_M=\langle|B^M|\rangle$. These diagnostics matter for precipitation, whose extremes
depend on asymmetry and tail weight as well as on the first two moments.

\paragraph{L-moments.}
Because sample moments of order three and four are highly sensitive to outliers in heavy-tailed
samples, we also report L-moments \cite{hosking1990lmoments}. For a random variable $X$ with
quantile function $F^{-1}$, the $r$-th L-moment is
\begin{equation}
  \lambda_r = \frac{1}{r}\sum_{k=0}^{r-1}(-1)^k\binom{r-1}{k}\,\mathbb{E}\big[X_{r-k:r}\big],
\end{equation}
where $X_{i:r}$ is the $i$-th order statistic of an i.i.d.\ sample of size $r$. Thus $\lambda_1$
is the mean and $\lambda_2=\tfrac12\mathbb{E}|X-X'|$ is half the mean absolute difference of two
independent draws. From a sample $x_{(1)}\le\dots\le x_{(n)}$, the L-moments are estimated through
the unbiased probability-weighted moments
$b_p = n^{-1}\sum_{i=1}^{n}\frac{(i-1)(i-2)\cdots(i-p)}{(n-1)(n-2)\cdots(n-p)}\,x_{(i)}$, as
$\hat\lambda_1=b_0$, $\hat\lambda_2=2b_1-b_0$, $\hat\lambda_3=6b_2-6b_1+b_0$ and
$\hat\lambda_4=20b_3-30b_2+12b_1-b_0$ \citep{hosking1990lmoments}.
We compare the dimensionless L-moment ratios $\tau_3=\lambda_3/\lambda_2$ (L-skewness) and
$\tau_4=\lambda_4/\lambda_2$ (L-kurtosis). They satisfy $|\tau_3|<1$ and
$\tfrac14(5\tau_3^2-1)\le\tau_4<1$, and are displayed in L-moment ratio diagrams, where theoretical
families such as the GEV appear as curves \cite{hoskingwallis1997}. They are computed across
the ensemble dimension at each cell and month (implementation: \texttt{lmoments3}) and reported in
Supplementary Section~S5.

\paragraph{Wasserstein distance.}
To compare complete distributions rather than summary statistics, we use the 1-Wasserstein
(earth mover's) distance \cite{panaretos2019statistical, villani2009ot}, which has been
used before to evaluate ESMs \cite{vissio2020evaluating}. For univariate distributions
$P$ and $Q$ with CDFs $F_P,F_Q$,
\begin{equation}
  W_1(P,Q) = \int_0^1 \big|F_P^{-1}(u)-F_Q^{-1}(u)\big|\,\mathrm{d}u
           = \int_{\mathbb{R}} \big|F_P(x)-F_Q(x)\big|\,\mathrm{d}x .
\end{equation}
$W_1$ is the minimal expected distance over which probability mass must be transported to turn
$P$ into $Q$ (optimal transport with cost $|x-y|$). It is expressed in the units of the variable.
For two samples of equal size $n$, it reduces to the mean absolute difference of order statistics,
\begin{equation}
  \widehat W_1 = \frac{1}{n}\sum_{i=1}^{n}\big|x_{(i)}-y_{(i)}\big| .
\end{equation}
At each cell and month, we compute $\widehat W_1$ across the ensemble dimension between the 25
held-out CESM2-LENS members and $n=25$ generated samples drawn without replacement from the 100
available. We average over $B=20$ such draws, then over the months of the season and period.
Because the empirical distance between two finite samples is positively biased even when they come
from the same distribution, $\widehat W_1$ is not compared with zero. It is compared with the
internal-variability floor $\widehat W_1^{\mathrm{IV}}$: the same statistic computed between the
25 training members and the 25 held-out members (see Baselines). We report maps of
$\Delta W_1=\widehat W_1^{\mathrm{gen}}-\widehat W_1^{\mathrm{IV}}$ and area-weighted domain
medians. $\Delta W_1\approx 0$ means that, at this sample size, the generator cannot be
distinguished from an independent draw of the ensemble.

\paragraph{High quantiles.}
For a probability level $q$, the quantile bias is
$B^{q}_{j,k}=\widehat Q^{\mathrm{gen}}_{q,j,k}-\widehat Q^{\mathrm{ref}}_{q,j,k}$, with empirical
quantiles obtained by linear interpolation of order statistics \citep[definition~7 of][]{hyndmanfan1996}. The quantiles are pooled over the ensemble dimension and the months of
the season. We restrict $q$ to levels supported by the reference sample size ($q\le 0.99$ for
CESM2-LENS; $q\le 0.95$ for ERA5 over the test period). For more extreme levels, the empirical
quantile reduces to the sample maximum; those levels are addressed with extreme-value theory.

\subsection*{Extreme-value analysis}

\paragraph{Block maxima.}
Monthly-mean fields contain one value per year for a given calendar month $m$. We therefore
define blocks along time within each realization. For a period of $n$ years,
the block maximum of realization $r$ is its $n$-year record for that month,
\begin{equation}
  M_r = \max_{y=1,\dots,n} X_{y,m,r}.
\end{equation}
This gives one block maximum per CESM2-LENS member (25) and one per generated sample (100).
Successive generated months are independent draws conditioned on the forcing of each month, so
$M_r$ is the maximum of $n$ conditionally independent values along the forced trajectory. ERA5
contributes a single block, its observed $n$-year record for month $m$, which is therefore one
draw from the distribution being estimated. We assume stationarity of the block-maximum
distribution over the $n$-year window.

\paragraph{GEV fit.}
The block maxima are modeled by the generalized extreme value (GEV) distribution \cite{jenkinson1955frequency, coles2001evt},
\begin{equation}
  G(z)=\exp\Big\{-\Big[1+\xi\Big(\frac{z-\mu}{\sigma}\Big)\Big]^{-1/\xi}\Big\},
  \qquad 1+\xi\,(z-\mu)/\sigma>0,
\end{equation}
with location $\mu$, scale $\sigma>0$ and shape $\xi$. $\xi>0$ gives a heavy, unbounded upper tail
(Fr\'echet type), $\xi=0$ the Gumbel limit
$G(z)=\exp\{-\exp[-(z-\mu)/\sigma]\}$, and $\xi<0$ a bounded upper tail at $\mu-\sigma/\xi$
(Weibull type). Parameters are estimated by maximum likelihood (\texttt{scipy.stats.genextreme},
whose shape parameter is $c=-\xi$). For $n$-year blocks, the $T$-year return level $z_T$, the
level exceeded with annual probability $1/T$, satisfies $G(z_T)=(1-1/T)^{n}$ under independence
between years, that is
\begin{equation}
  z_T=\mu+\frac{\sigma}{\xi}\Big\{\big[-n\log(1-1/T)\big]^{-\xi}-1\Big\}\quad(\xi\neq 0),
  \qquad
  z_T=\mu-\sigma\log\big[-n\log(1-1/T)\big]\quad(\xi=0).
\end{equation}
For $n=1$, this reduces to the usual return level for annual maxima \cite{coles2001evt}.

\subsection*{Spatial and multivariate structure}

\paragraph{Spatial power spectrum.}
To assess the distribution of variance across spatial scales, we compute zonal power spectra along latitude circles, which are periodic, unlike the meridional direction of a global latitude-longitude grid \cite{durran2017practical,rasp2024weatherbench}. For each field
$x(\varphi_j,\lambda_\ell)$ on $L=360$ longitudes, let
$\hat x_j(\kappa)=L^{-1}\sum_{\ell=0}^{L-1}x(\varphi_j,\lambda_\ell)\,e^{-2\pi i\kappa\ell/L}$.
The one-sided power at zonal wavenumber $\kappa$ (cycles per latitude circle) is
$S_j(\kappa)=c_\kappa|\hat x_j(\kappa)|^2$, with $c_\kappa=2$ for $0<\kappa<L/2$ and $c_\kappa=1$
otherwise. Hence $\sum_\kappa S_j(\kappa)$ equals the mean square of the field along the circle (Parseval). 
Regional spectra are computed over the bounding rectangle of each AR6 region: each monthly field is linearly detrended and Hann-tapered along every latitude row, Fourier-transformed in longitude, and the power is averaged over rows, months and realizations. Wavelengths use the zonal spacing at the rectangle's mean latitude; for high-latitude boxes (Russian Arctic) this conversion is approximate, but all sources share it, so ratios to ERA5 are unaffected.
The
$\kappa=0$ term (the zonal mean) is not shown. Generated fields are produced on a 256-longitude grid and interpolated to
$1^\circ$. They therefore carry no variance beyond $\kappa = 128$ and are
damped close to it, so we compare spectra up to this wavenumber. Where a scalar summary is needed, we use the
spectral divergence
$D=\sum_\kappa p_\kappa\log(p_\kappa/q_\kappa)$ between the normalized reference and generated
spectra, $p_\kappa=S^{\mathrm{ref}}(\kappa)/\sum_{\kappa'}S^{\mathrm{ref}}(\kappa')$, with
$q_\kappa$ defined in the same way for the generated spectrum.

\paragraph{Temperature-precipitation correlation.}
The coupling between temperature and precipitation is measured by the local Pearson correlation
of monthly anomalies (Eq.~\ref{eq:tempstd}) over the months of a season and period,
\begin{equation}
  \rho^{T,P}_{j,k}=\frac{\sum_{t}\,T'_{t,j,k}P'_{t,j,k}}
  {\big(\sum_t T'^2_{t,j,k}\big)^{1/2}\big(\sum_t P'^2_{t,j,k}\big)^{1/2}},
  \qquad x'_{t}=x_t-\hat x_{m(t)} .
\end{equation}
Using anomalies prevents the climatological differences between the calendar months of a season
from contributing a spurious covariance \cite{trenberth2005relationships}. Correlations are
computed separately for each realization and averaged in Fisher-$z$ space,
$\bar\rho=\tanh\big(R^{-1}\sum_r\operatorname{artanh}\rho_r\big)$, over $R=3$ CESM2-LENS members or
generated samples (ERA5: a single realization). Generated and reference maps are compared through
$|\Delta\rho|$ maps, their area-weighted mean, and the area-weighted (centered) pattern correlation
between the two maps. This dependence is central to compound hot-dry and warm-wet events
\cite{zscheischler2017dependence}.

\paragraph{Joint density.}
Pearson correlation captures only linear dependence. We therefore also compare the joint density
$p(T,P)$ over a region, pooling all cells and months of the season. The density is estimated with
a bivariate Gaussian kernel whose bandwidth follows Scott's rule, with bandwidth matrix
$n^{-1/3}\,\widehat\Sigma$ for $n$ pooled pairs with sample covariance $\widehat\Sigma$
\cite{scott1992}. It is evaluated on a $200\times200$ grid. We display the
highest-density regions containing 50\% and 90\% of the probability mass: the regions
$\{p\ge p_\alpha\}$ with $\int_{p\ge p_\alpha}p=\alpha$ \cite{hyndman1996hdr}, together
with the marginal kernel densities. Pooling over cells means that these densities characterize the
regional joint climatology, including its spatial heterogeneity, rather than the coupling at a
single location, which is measured by $\rho^{T,P}$.

\subsection*{Out-of-sample extremes}

\paragraph{Record months.}
A month $t$ of the test period (2020-2025) at cell $(j,k)$ is labeled a record if its ERA5 value
lies above the maximum (or below the minimum) of the 40 ERA5 values of the same calendar month
over 1980--2019.

\paragraph{Coverage.}
For each record, we test whether the ERA5 value lies within the range
$[\min_s x_s,\max_s x_s]$ of the $N_s=1000$ fine-tuned samples conditioned on that month. The coverage is the fraction of record cells, per variable and jointly, for which this holds. As a reference, a new draw from the same distribution as $N_s$ exchangeable samples falls within their range with probability $(N_s-1)/(N_s+1)\approx0.98$. Records are selected in the tail, however, so this value is an upper bound on the coverage expected from a calibrated generator.

\paragraph{Case studies.}
For individual events (Fig.~9 and Supplementary Section~S10), we show the observed ERA5 value
together with four distributions at the same cell and month: the 1000 fine-tuned samples, the 40 ERA5 values of the same calendar month in 1980-2019 (the historical record), the 25 raw
CESM2-LENS members, and the 25 CDF-t/dOTC corrected members.

\subsection*{Baselines}

Each baseline isolates one aspect of the generator's performance. All bias-correction baselines
use the same 25 CESM2-LENS training members.

\paragraph{Raw CESM2-LENS.}
The uncorrected held-out members serve as the reference for the pretraining stage, and as the
starting point that fine-tuning must improve upon relative to ERA5.

\paragraph{Internal-variability floor.}
In the pretraining regime, the best a generator can achieve is to be as close to the held-out
members as an independent ensemble of the same model is. We estimate this floor by applying every
distributional metric (in particular $\widehat W_1$) to the 25 training members against the 25
held-out members, with the same sample sizes and bootstrap as for the generator. Both are
independent 25-member draws of the same conditional distribution, so the floor measures sampling
variability alone.

\paragraph{Gaussian-process baseline.}
As a classical statistical emulator of the pretraining stage
\cite{watsonparris2022climatebench}, we fitted independent Gaussian-process (GP)
regressions \citep{rasmussen2006gp} per calendar month at several locations, on the nearest CESM2-LENS grid cell and the
25 training members over 1980--2020. After removing each member's per-month
linear trend, the pooled residuals ($n=1025$ per month) are regressed on
standardized CO$_2$ with a squared-exponential kernel plus white noise
(scikit-learn~1.7.2, hyperparameters fitted by maximum marginal likelihood).
We drew 100 independent samples per location and month from the posterior
predictive distribution, added back the ensemble-mean trend, extrapolated
beyond 2020, and truncated precipitation at zero. Conditioned only on month
and CO$_2$, univariate, pointwise and Gaussian, the GP can reproduce a
location, a spread and their smooth dependence on forcing, but not skewness,
intermittency, spatial structure or inter-variable dependence. Beyond the
training CO$_2$ range, the projected change comes from the extrapolated
trend alone. It serves only as a point-scale benchmark for marginal
distributions (Fig.~3) and their extremes (fig.~S4).

\paragraph{CDF-transform (CDF-t).}
The statistical baselines correct the 25 CESM2-LENS members outside the test set, independently for each member, grid cell and calendar month, so that each member is calibrated separately against the same single reference. The reference is ERA5 for the adaptation to observations, with the CESM2-LENS members first regridded onto the ERA5 grid. In the perfect-model experiment it is the MPI-ESM1-2-LR target realization r22i1p1f1. The calibration (historical) period is 1980-2019 and the projection period is 2020-2059.
As a univariate baseline we use the CDF-transform \citep{michelangeli2009cdft, vrac_cdft_2012}.
Plain quantile mapping would apply the transfer function learnt over the calibration period
unchanged. CDF-t instead accounts for how the model distribution changes between the two periods.
It estimates the observed CDF over the projection period as
$F_{o,p}=F_{o,h}\circ F_{m,h}^{-1}\circ F_{m,p}$ and quantile-maps the projection onto it:
\begin{equation}
  \hat x_{m,p}(t)=F_{o,p}^{-1}\big(F_{m,p}(x_{m,p}(t))\big)
  =F_{m,p}^{-1}\Big(F_{m,h}\big(F_{o,h}^{-1}\big(F_{m,p}(x_{m,p}(t))\big)\big)\Big).
\end{equation}
As in the \texttt{CDFt} R package, both model samples are first moved onto the observed
calibration mean. They are shifted by $\bar x_{o,h}-\bar x_{m,h}$ for temperature and scaled by
$\bar x_{o,h}/\bar x_{m,h}$ for precipitation. Without this step, $F_{m,h}\circ F_{o,h}^{-1}$
saturates at 0 or 1 wherever the model bias exceeds the observed range. $F_{m,h}$ and $F_{m,p}$ in
the equation are the CDFs of these adjusted samples. Each empirical CDF is piecewise linear through
the sorted sample at plotting positions $(i-0.5)/n$ and constant beyond it. It uses all 40
calibration and 40 projection values of each calendar month, with no quantile binning and no
jittering. Ranks then sample the within-period trend and the tails in the same way in both periods. The corrected members are evaluated over the sub-periods of each analysis (e.g.\ 2020--2025 against ERA5). CDF-t corrects each variable and cell separately with (near-)monotonic transforms. It therefore leaves the model's spatial and inter-variable rank dependence essentially unchanged.

\paragraph{dOTC (multivariate).}
To benchmark the joint temperature-precipitation correction, we use the dynamical optimal
transport correction \cite{robin2019mbc}. It corrects the bivariate distribution
while transferring the model's projected change of that joint distribution. Let $X_0$, $X_1$ and
$Y_0$ be the bivariate samples of the model over the calibration and projection periods and of the
observations over the calibration period. dOTC first computes an optimal transport plan between
$X_0$ and $X_1$, which defines for each model point $x_{0,i}$ an evolution $v_i$. This evolution is
a difference for temperature and a ratio for precipitation. A second plan between $X_0$ and $Y_0$
maps each point to an observed counterpart $y_{0,i}$. The evolution is rescaled by
$D=\operatorname{diag}(\sigma_{Y_0}/\sigma_{X_0})$ and applied to that counterpart: $y_{1,i}=y_{0,i}+(Dv_i)$ for
temperature and $y_{1,i}=y_{0,i}\,(Dv_i)$ for precipitation. The corrected projection is the optimal
transport of $X_1$ onto $\{y_{1,i}\}$. The samples are discretized on histograms with bin origin 0.
The bin widths follow the Freedman--Diaconis rule, estimated jointly on the three samples. The two
intermediate maps use bin centres, and each corrected value is drawn uniformly within its target
bin. Before each transport, each variable is divided by the largest distance between the values of
the two samples being matched. The transport problems are solved exactly with the network simplex of
\texttt{POT} \citep{flamary2021pot} (\texttt{xsdba}~v0.7.0). dOTC is applied per member and
calendar month, with the same calibration period and references as CDF-t. The implementation requires
$X_0$, $X_1$ and $Y_0$ to have the same size, so it is applied over 2020-2059 (40 values per
month) and evaluated over the same sub-periods.

\bibliographystyle{unsrtnat}
\nocite{blanchard2023antarctica}
\nocite{iturbide2020ar6regions}
\nocite{olonscheck2023mpige}
\bibliography{references}

\section*{Acknowledgments}

We thank the Celest.Science team for their contributions to the R\&D effort, code development, computational infrastructure, and technical support. In particular, we thank Jérémie Sicard, Milan Clerc, Sébastien Mandela, Antoine Sicard and Alexandre Girard.

\textbf{Funding:} This work was supported by Celest.Science. 
MV also acknowledges support from state aid managed by the National Research Agency under France 2030 bearing the references ANR-22-EXTR-0005 (TRACCS-PC4-EXTENDING project) and ANR-22-EXTR-0011 (TRACCS-PC10-LOCALISING project).
Computing and storage resources were provided by GENCI at CINES through grant
2025-A0180116153 on the Adastra supercomputer (MI250x/MI300 partition).

\textbf{Author contributions:}
Conceptualization: VL, MV, PG, LL
Methodology: VL, MV, PG
Software: VL
Investigation: VL, MV, FI, PG
Visualization: VL, MV, PG, LL
Supervision: MV, PG, LL
Funding acquisition: LL, PG, MV, SM
Writing, original draft: VL
Writing, review \& editing: VL, MV, PG, FI, LL, SM

\textbf{Competing interests:} The authors declare that they have no competing interests.

\textbf{Use of agentic AI:} AI-assisted tools (Claude, Anthropic), in successive versions up to Claude Opus 5.5, were used for code and language editing assistance. All suggested text and code were reviewed, tested and, where needed, corrected by the authors.

\textbf{Data and materials availability:} All data needed to evaluate the conclusions in the paper are present in the paper and/or the Supplementary
Materials. 
CESM2-LENS data are available from the NCAR Climate Data Gateway (\url{https://doi.org/10.26024/kgmp-c556}); ERA5 from the Copernicus Climate Change Service Climate Data Store (\url{https://doi.org/10.24381/cds.f17050d7}); MPI-GE CMIP6 from the ESGF node at DKRZ (\url{https://esgf-data.dkrz.de/projects/mpi-ge}), MERRA-2 aerosol optical depth from the NASA GES DISC (\url{https://doi.org/10.5067/FH9A0MLJPC7N}).
Pseudo-code for preprocessing, training, fine-tuning and evaluation, together with data extracts, is archived at Zenodo (\url{https://doi.org/10.5281/zenodo.24712813}).

\clearpage
\appendix
\setcounter{figure}{0}\setcounter{table}{0}\setcounter{section}{0}\setcounter{equation}{0}
\renewcommand{\thefigure}{S\arabic{figure}}
\renewcommand{\thetable}{S\arabic{table}}
\renewcommand{\thesection}{S\arabic{section}}
\renewcommand{\thesubsection}{S\arabic{section}.\arabic{subsection}}
\renewcommand{\theequation}{S\arabic{equation}}
\renewcommand{\theHfigure}{S\arabic{figure}}
\renewcommand{\theHtable}{S\arabic{table}}
\renewcommand{\theHsection}{S\arabic{section}}
\renewcommand{\theHsubsection}{S\arabic{section}.\arabic{subsection}}
\renewcommand{\theHequation}{S\arabic{equation}}

\section*{Supplementary Materials}
The Supplementary Materials include:
\begin{itemize}
    \item Section S1: Model configuration and experimental design
    \item Section S2: Seasonal extension of the model--reanalysis bias
    \item Section S3: Extended marginal distributions
    \item Section S4: Gaussian process baseline
    \item Section S5: Distributional diagnostics per season
    \item Section S6: Seasonal extension of the bias maps after adaptation
    \item Section S7: Seasonal and regional extension of the joint distributions and spectra
    \item Section S8: Transferring the inter-variable correlations
    \item Section S9: Perfect-model experiment: long term and extreme-event evaluation
    \item Section S10: Additional out-of-distribution extreme events
    \item Figs. S1 to S32
    \item Tables S1 to S13
\end{itemize}

 \FloatBarrier
\section{Model configuration and experimental design}
\label{sec:supp-config}

This section collects the configuration of the two model components and
the data splits used at each stage. Table~\ref{tab:supp_variables}
lists the variables and the role each plays in the pipeline;
tables~\ref{tab:supp_mlp_config} and~\ref{tab:supp_fm_config} report the
complete hyperparameters of the forced-response model and of the
flow-matching generator, for both the pretraining and the fine-tuning
stage; and table~\ref{tab:supp_splits} gives the train, validation and
test splits.

\begin{table}[H]
\centering
\small
\caption{\textbf{Variables used in the study, with abbreviations and units.}
Target variables are generated jointly; conditioning variables enter the
network as described in the Materials and Methods.}
\label{tab:supp_variables}
\renewcommand{\arraystretch}{1.3}
\begin{tabular}{p{3.4cm} p{2.0cm} p{2.4cm} p{6.0cm}}
\toprule
\textbf{Variable} & \textbf{Abbreviation} & \textbf{Unit} & \textbf{Role in the model} \\
\midrule
Near-surface air temperature
& \texttt{t2m}
& K (shown in $^\circ$C)
& Target variable, generated jointly with precipitation \\
Precipitation rate
& \texttt{pr}
& mm\,day$^{-1}$
& Target variable, generated jointly with temperature \\
Aerosol optical depth
& \texttt{AOD}
& dimensionless
& Conditioning variable of the generator; two-dimensional field at 550~nm (\texttt{od550aer}), supplied as an input channel \\
Atmospheric CO$_2$ concentration
& \texttt{co2conc}
& ppm
& Conditioning variable of both components; global scalar, min--max scaled \\
Land fraction
& \texttt{lsm}
& dimensionless
& Static conditioning channel of the generator (Natural Earth, $1^\circ$), supplied unscaled \\
\bottomrule
\end{tabular}
\end{table}
 \begin{table}[H]
\centering
\scriptsize
\caption{\textbf{Configuration of the point-wise MLP forced-response model
during pretraining and fine-tuning.} Settings shared by both stages span the two columns.}
\label{tab:supp_mlp_config}
{
\renewcommand{\arraystretch}{1.2}
\setlength{\tabcolsep}{4pt}
\begin{tabular}{@{}p{2.8cm} p{6.3cm} p{6.3cm}@{}}
\toprule
\textbf{Parameter / block} & \textbf{Pretraining (CESM2-LENS)} & \textbf{Fine-tuning (ERA5)} \\
\midrule
Architecture
& Point-wise MLP applied independently at each grid cell through $1\times1$ convolutions
& Same architecture, initialized from the pretrained weights \\
Physical role
& Learns the deterministic forced mean response
& Adapts the forced mean response to the ERA5 domain \\
Input channels
& \multicolumn{2}{p{12.85cm}@{}}{27 channels: CO$_2$ (1), month sine/cosine (2), Fourier latitude--longitude features (24; 6 bands $\times$ 2 axes $\times$ sine/cosine). No aerosol, no land--sea mask} \\
Output channels
& \multicolumn{2}{p{12.85cm}@{}}{\texttt{t2m} and \texttt{pr} at $1^\circ$ resolution ($180 \times 360$), global} \\
Network blocks
& \multicolumn{2}{p{12.85cm}@{}}{Conv$1\times1$ in$\rightarrow$128, GroupNorm(8), GELU; two hidden blocks (GroupNorm, GELU, Dropout2d 0.1); residual connection $h + h_0$; Conv$1\times1$ output layer} \\
Hidden dimension
& \multicolumn{2}{p{12.85cm}@{}}{128} \\
Parameters
& \multicolumn{2}{p{12.85cm}@{}}{37{,}634} \\
Loss
& Per-variable area-weighted RMSE $+\ 0.5 \times$ per-variable weighted RMS of the climatological bias map
& Same, with bias weight 1.5 \\
Optimizer
& AdamW, learning rate $10^{-3}$, weight decay $10^{-5}$
& AdamW, learning rate $10^{-4}$ ($10^{-3}$ for the output layer), weight decay $10^{-5}$ \\
Scheduler
& Cosine annealing, $\eta_{\min} = 10^{-7}$, no warmup
& Linear warmup over 10 epochs (5\%), then cosine annealing \\
Max epochs
& 100 (early-stopping patience 15)
& 200 \\
Batch size
& 32
& 16 with 2 gradient accumulation steps \\
EMA / clipping
& Off / none
& EMA decay 0.999 / gradient clipping 1.0 \\
Frozen parameters
& None
& GroupNorm layers frozen; only the convolutions are trained \\
Training data
& Ensemble mean of 25 CESM2-LENS members, SSP3-7.0
& ERA5 monthly fields after the same preprocessing pipeline \\
Temporal split
& Train 1980-01 to 2058-12; validation 2059-01 to 2060-01
& Train 1980-01 to 2019-12; validation 2020-01 to 2025-12 \\
Checkpoint used
& \multicolumn{2}{p{12.85cm}@{}}{Last-epoch weights} \\
\bottomrule
\end{tabular}
}
\end{table}

\begin{table}[H]
\centering
\scriptsize
\caption{\textbf{Configuration of the conditional flow-matching generator
during pretraining and fine-tuning.} Settings shared by both stages span the two columns.}
\label{tab:supp_fm_config}
{
\renewcommand{\arraystretch}{1.2}
\setlength{\tabcolsep}{4pt}
\begin{tabular}{@{}p{2.8cm} p{6.3cm} p{6.3cm}@{}}
\toprule
\textbf{Parameter / block} & \textbf{Pretraining (CESM2-LENS)} & \textbf{Fine-tuning (ERA5)} \\
\midrule
Model role
& Learns the distribution of residual internal variability after removal of the forced response
& Adapts the CESM-trained residual generator toward ERA5-like variability \\
Backbone
& \multicolumn{2}{p{12.85cm}@{}}{Spherical attention U-Net: $\texttt{ch}=96$, $\texttt{ch\_mult}=[1,2,2,4,4]$ (96/192/192/384/384); 2 residual blocks per encoder level, 3 per decoder level; single-head attention at $32\times64$ and $16\times32$, plus one bottleneck block at $8\times16$; GroupNorm(32), SiLU, dropout 0.2; circular longitude padding, zero latitude padding. 63.5~M parameters. Internal grid $128 \times 256$. Fine-tuning starts from the last pretraining checkpoint (epoch 69)} \\
Flow-matching type
& \multicolumn{2}{p{12.85cm}@{}}{Variance-preserving conditional flow matching} \\
Probability path
& \multicolumn{2}{p{12.85cm}@{}}{$\mu_\tau = \cos(\pi\tau/2)\,x_0 + \sin(\pi\tau/2)\,x_1$, perturbation $\sigma = 0.1$ with sub-Gaussian $\alpha$-stable noise ($\alpha = 1.7$); $x_0 \sim \mathcal{N}(0,I)$} \\
Predicted quantity
& \multicolumn{2}{p{12.85cm}@{}}{Velocity field $u_\theta(x_\tau,\tau,z_\theta)$, not noise} \\
Conditioning
& \multicolumn{2}{p{12.85cm}@{}}{Channel concatenation of $x_\tau$ with the standardized AOD field and the land--sea mask; learned embeddings of month and CO$_2$ added to the flow-time embedding and injected in every residual block} \\
Loss
& Area-weighted mean-square error on the velocity
& $0.8\,\mathcal{L}_{\mathrm{FM}} + 0.2\,\mathcal{L}_{\mathrm{spec}} + 1.5\,\mathcal{L}_{\mathrm{bias}}$ \\
Flow-time sampling
& Uniform on $[0,1]$
& Uniform for $\mathcal{L}_{\mathrm{FM}}$; logit-normal $\mu = 2.0$, $\sigma = 0.4$ for $\mathcal{L}_{\mathrm{spec}}$ and $\mathcal{L}_{\mathrm{bias}}$ \\
PEFT / LoRA
& None; all parameters trained
& LoRA $r = 24$, $\alpha = 32$ on \texttt{q}, \texttt{k}, \texttt{v}, \texttt{proj\_out} (11 attention blocks) and \texttt{temb\_proj} (27 residual blocks), 71 modules; output head unfrozen. 1{,}045{,}634 trainable parameters of 64{,}559{,}426 (1.62\%); 98.4\% frozen \\
Optimizer
& AdamW, learning rate $5\times10^{-5}$, weight decay $10^{-3}$
& AdamW, learning rate $10^{-4}$, weight decay 0 \\
Scheduler
& Cosine annealing, $T_{\max} = 70$, $\eta_{\min} = 10^{-7}$, no warmup
& Cosine annealing, $T_{\max} = 40$, $\eta_{\min} = 10^{-7}$, no warmup \\
Epochs
& 70 of 70 (patience 25). Best validation loss at epoch 66; the last checkpoint is used
& 40 of 40 (minimum 15, patience 20) \\
Batch size
& 32
& 16 with 2 accumulation steps (32 effective) \\
EMA / clipping / precision
& \multicolumn{2}{p{12.85cm}@{}}{Off / none / fp32} \\
Inference
& \multicolumn{2}{p{12.85cm}@{}}{Explicit Euler, 50 steps, 100 members per conditioning date (1000 for the record-breaking events)} \\
Training data
& CESM2-LENS monthly residual anomalies, SSP3-7.0, 25 members
& ERA5 residual anomalies after removal of the adapted forced response \\
Hardware and implementation
& \multicolumn{2}{p{12.85cm}@{}}{1 AMD MI300A GPU (Adastra); PyTorch Lightning and MLflow} \\
\bottomrule
\end{tabular}
}
\end{table}

\begin{table}[H]
\centering
\scriptsize
\caption{\textbf{Train, validation and test splits used at each stage.}
Pretraining and fine-tuning for the MLP and the flow matching (FM). The two components are not split in the same way because they are not evaluated against the same requirement; the reasoning is given in the
Materials and Methods.}
\label{tab:supp_splits}
{
\renewcommand{\arraystretch}{1.35}
\setlength{\tabcolsep}{5pt}
\begin{tabular}{p{3.2cm} p{3.4cm} p{3.2cm} p{4.2cm}}
\toprule
\textbf{Experiment} & \textbf{Train} & \textbf{Validation} & \textbf{Test} \\
\midrule
Pretraining --- MLP
& Ensemble mean of 25 members, 1980-01 to 2058-12
& Same ensemble mean of 25 members, 2055-01 to 2060-01
& Prediction over 1980-2060, evaluated over the ensemble mean of the 25 test held-out members \\
Pretraining --- FM
& 20 members, 1980-01 to 2060-01
& 5 further members, same period
& 25 held-out members \\
Fine-tuning --- MLP (ERA5)
& 1980-01 to 2019-12
& 2020-01 to 2025-12
& --- \\
Fine-tuning --- FM (ERA5)
& 1980-01 to 2010-12
& 2011-01 to 2019-12
& 2020-01 to 2025-12 \\
Perfect model (MPI-GE, \texttt{r22i1p1f1})
& Same windows as ERA5
& Same windows as ERA5
& 29 remaining members, 2020-01 to 2040-01 \\
\bottomrule
\end{tabular}
}
\end{table}

\FloatBarrier
\section{Seasonal extension of the model-reanalysis bias}
\label{sec:supp-intro-bias}

\begin{figure}[H]
    \centering
    \includegraphics[]{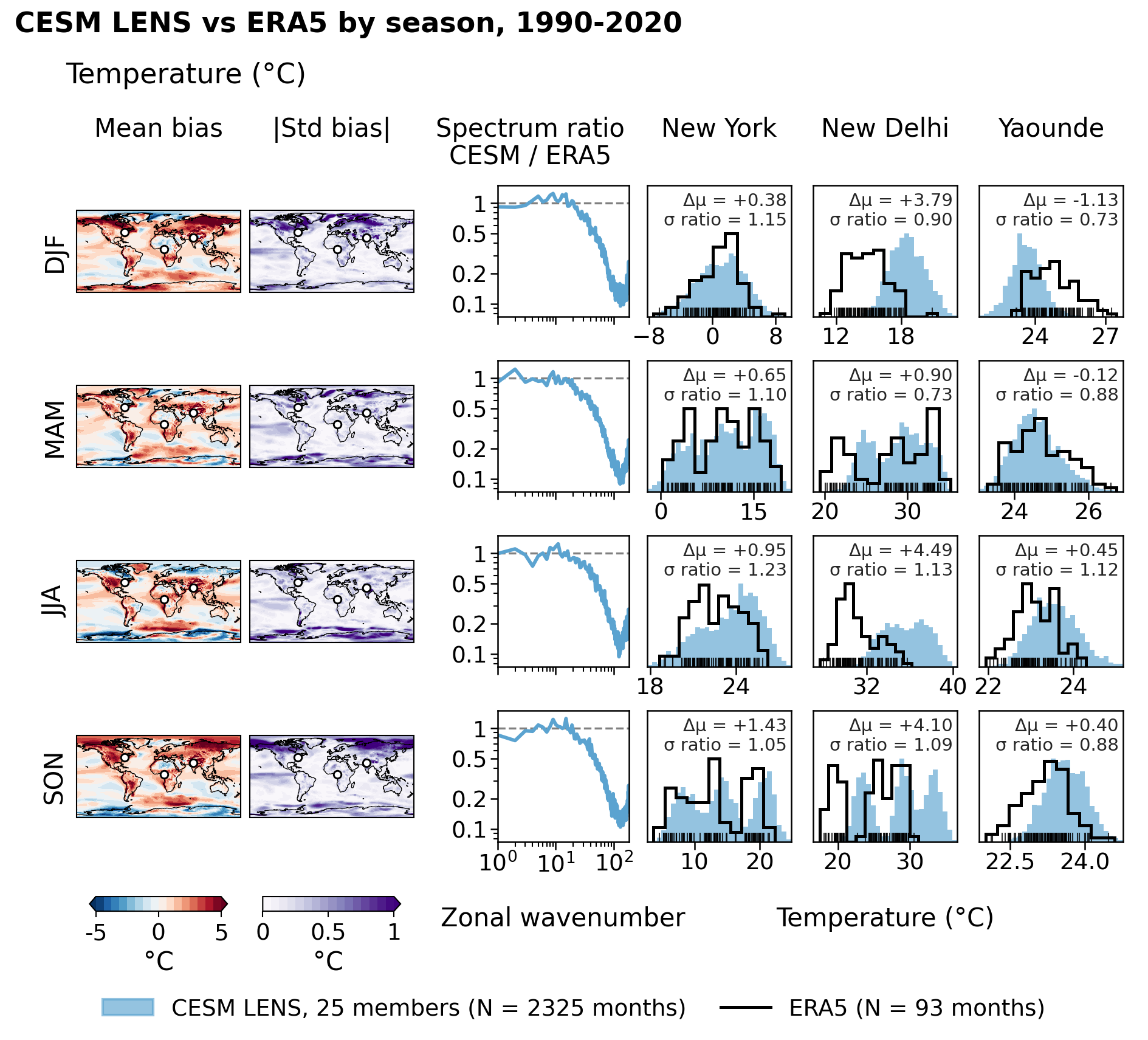}
    \caption{\textbf{Seasonal temperature differences between CESM2-LENS and ERA5.}
    Rows show DJF, MAM, JJA and SON over 1990--2020. The first two columns show the CESM2-LENS minus ERA5 mean temperature and the absolute difference in standard deviation. The third column shows the ratio of the zonal power spectrum of one CESM2-LENS member (r10i1301p1f1) to that of ERA5 over the same years, as a function of zonal wavenumber (log--log axes; the dashed line marks a ratio of 1). Spectra are computed from the full monthly fields along latitude circles between $60^\circ$S and $60^\circ$N, then averaged over latitude with cosine weights and over the months of the season. The remaining columns compare monthly temperature distributions at New York, New Delhi and Yaoundé. Blue histograms pool 25 CESM2-LENS members (2,325 member-month values per location and season); black outlines and rug marks show ERA5 (93 monthly values). Insets give the mean difference and the ratio of CESM2-LENS to ERA5 standard deviations. Maps and distributions are in degrees Celsius; the spectrum ratio is dimensionless.}
    
    \label{fig:supp_intro_bias_seasonal}
\end{figure}

\begin{figure}[H]
    \centering
    \includegraphics[]{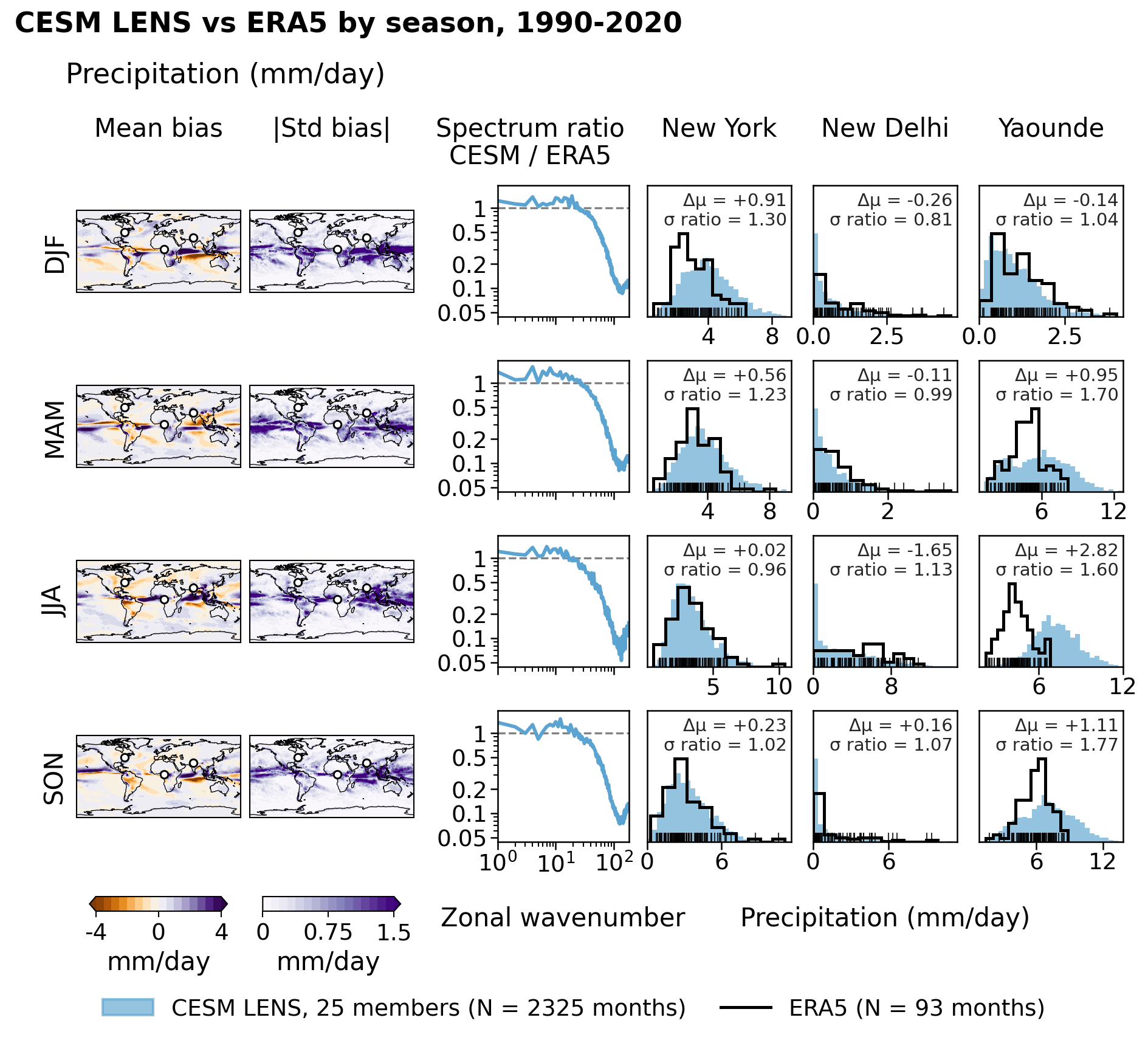}
    \caption{\textbf{Seasonal precipitation differences between CESM2-LENS and ERA5.}
    As in fig. S1, for monthly mean precipitation rate in millimeters per day. Rows show DJF, MAM, JJA and SON over 1990--2020. Maps show the signed difference in mean precipitation and the absolute difference in standard deviation. The third column shows the ratio of the zonal power spectrum of the same CESM2-LENS member (r10i1301p1f1) to that of ERA5 over the same years, computed as in fig. S1 (dashed line: ratio of 1). Distributions at New York, New Delhi and Yaoundé compare 25 CESM2-LENS members with ERA5; insets report the mean difference and standard-deviation ratio. Sample counts are 2,325 member-month values for CESM2-LENS and 93 monthly values for ERA5 in each local seasonal comparison.}
    \label{fig:supp_intro_bias_seasonal_tp}
\end{figure}

Figure~1 of the main text shows the bias of CESM2-LENS relative to ERA5
for boreal winter only. Figures~\ref{fig:supp_intro_bias_seasonal} and~\ref{fig:supp_intro_bias_seasonal_tp} extend
the same diagnostic to the three remaining seasons, confirming that the
model-reanalysis gap that motivates this work is present year-round and
is not an artefact of the season selected for display.

\section{Extended marginal distributions}
\label{sec:supp-marginals}

\begin{figure}[H]
    \centering
    \includegraphics[width=\linewidth,height=0.4\textheight,keepaspectratio]{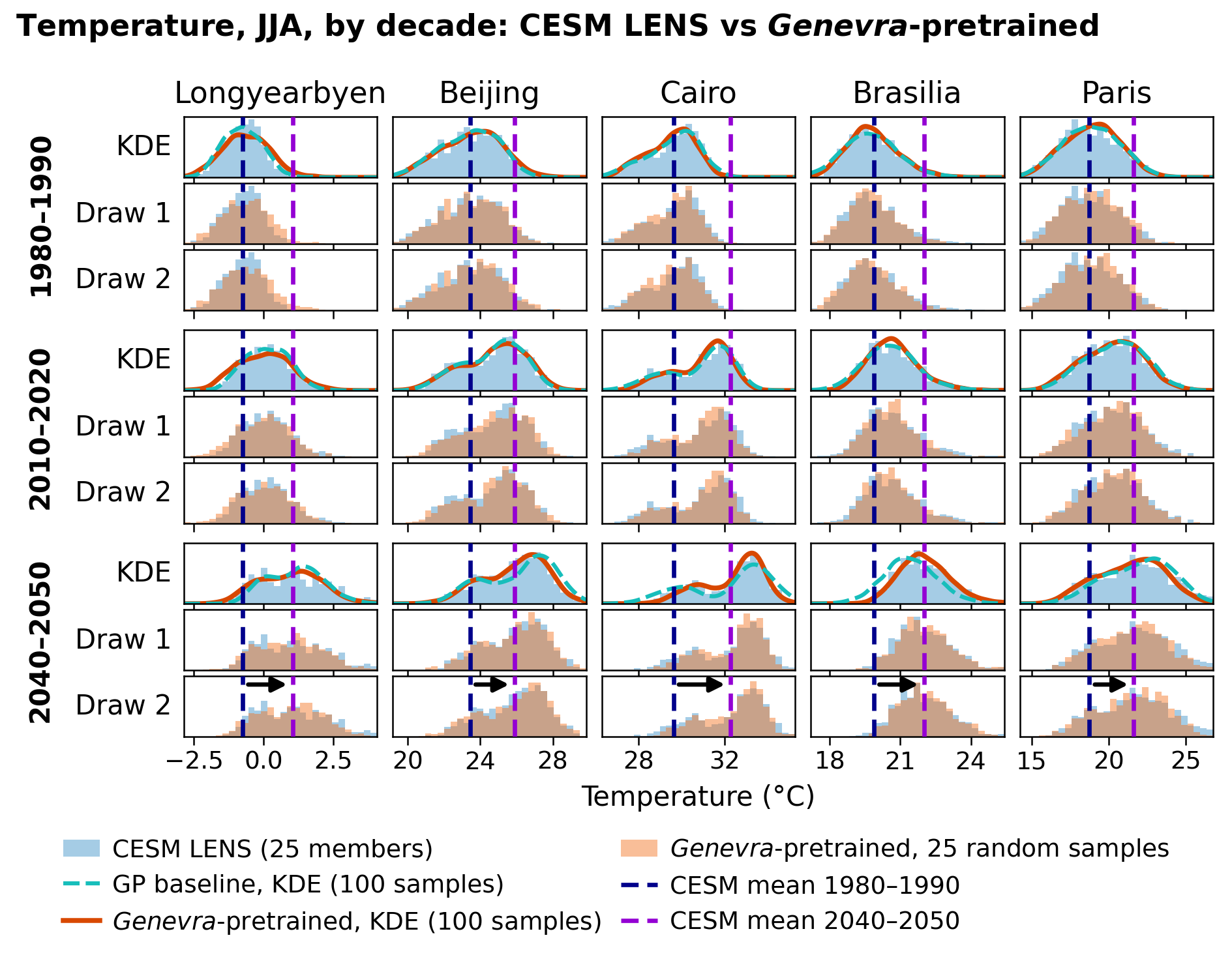}
    \includegraphics[width=\linewidth,height=0.4\textheight,keepaspectratio]{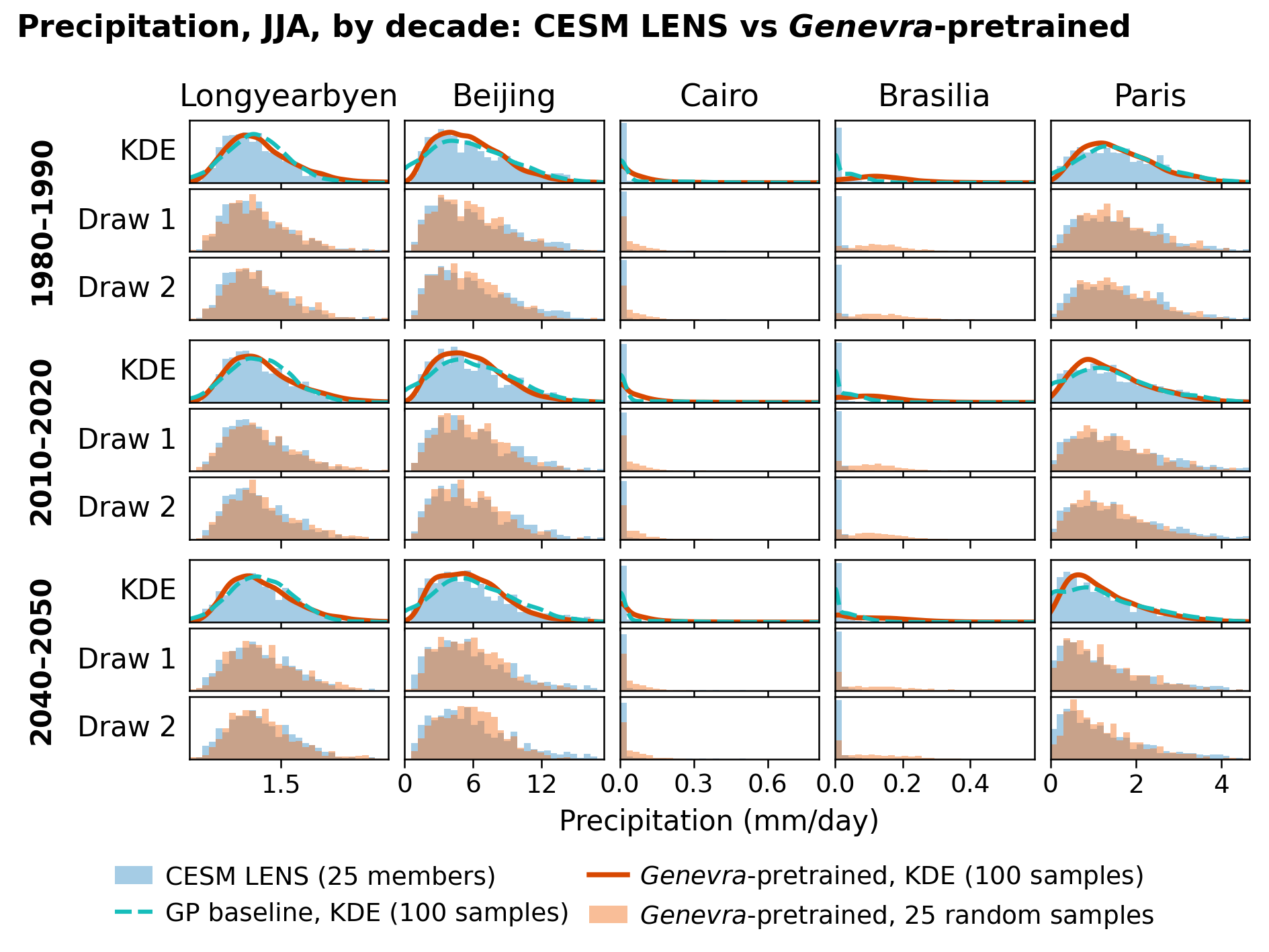}
    \caption{\textbf{Local distributions at five additional grid cells.} JJA monthly temperature (top) and precipitation (bottom) at Longyearbyen, Beijing, Cairo, Brasília and Sydney, for 1980--1990, 2010--2020 and 2040--2050. For each period, the row labeled KDE compares the 25-member CESM2-LENS histogram with kernel density estimates from 100 realizations of \genevrapre and of the GP baseline. The two following rows compare the reference histogram with two independent draws of 25 generated realizations. Dark blue and purple dashed lines mark the CESM2-LENS temperature means for 1980--1990 and 2040--2050; arrows indicate their difference.}
    \label{fig:supp_hist_extended}
\end{figure}

Figure~3 of the main text compares generated and reference marginal distributions at three grid points using kernel density estimates. Kernel smoothing improves readability but can hide the discreteness of precipitation near zero and soften the upper tail. We therefore repeat the comparison for five additional grid points in JJA, showing both kernel density estimates and raw histograms of two independent draws of 25 generated realizations, i.e.\ at the sample size of the CESM2-LENS reference (fig.~\ref{fig:supp_hist_extended}).

The points are chosen to span the regimes in which the residual distribution changes character, rather than to sample geography evenly. Longyearbyen is Arctic, with the largest forced trend and internal temperature variability of the set. Beijing is continental and monsoon-influenced, with a broad, skewed summer rainfall distribution. Cairo is hyper-arid, so its precipitation is concentrated near zero with a long, sparsely sampled right tail, the regime furthest from the Gaussian residual assumption of our formulation. Brasília is in its dry season in JJA.

For temperature, the generator reproduces the CESM2-LENS distributions at all five points and in all three periods, including their non-Gaussian shapes, such as the bimodality at Beijing and Cairo, and the shift of the whole distribution between 1980--1990 and 2040--2050 (arrows). The two 25-member draws are indistinguishable from the reference histograms, which confirms that the agreement does not depend on the larger sample used for the kernel estimates. The GP baseline matches the reference equally well in the first two periods but lags behind the forced shift in 2040--2050 at Brasília, where its distribution sits too cold: beyond the training period, its change is carried by a linearly extrapolated trend, whereas the warming of CESM2-LENS accelerates under SSP3-7.0.

For precipitation, agreement is close at Longyearbyen and Beijing, with a slightly lighter upper tail than the reference at Beijing. The dry regimes reveal the main limitation of the formulation. At Cairo, both the generator and CESM2-LENS concentrate almost all mass near zero. At Brasília, however, CESM2-LENS has a sharp peak of nearly dry months, whereas the generator spreads this mass over small positive values (0--0.3\,mm\,day$^{-1}$): without a variance-stabilizing transformation, the generator does not reproduce the point mass at zero, and the clipping applied in post-processing (Materials and Methods) only partly restores it.

\section{Gaussian process baseline}
\label{sec:supp-gp-baseline}

The Gaussian process (GP) baseline, described in Materials and Methods, is conditioned on calendar month and CO$_2$ only, without aerosol optical depth or spatial input. It indicates what a smooth, pointwise, univariate emulator achieves on the marginal distributions of the pretraining stage.

\paragraph{Marginal distributions.} By construction, the GP can match the location and width of each location--month distribution and their smooth dependence on CO$_2$. For temperature, which is close to Gaussian at monthly resolution, this covers most of what a marginal comparison tests, and the GP matches CESM2-LENS as well as the generator over the training period (Fig.~3; fig.~\ref{fig:supp_hist_extended}). Its limits appear in two places. First, beyond the training period its change is carried by a linearly extrapolated trend, which falls behind the accelerating warming of CESM2-LENS in 2040--2050. Second, for precipitation its Gaussian predictive distribution cannot represent the right skewness of monthly totals, and the truncation at zero converts its negative predictive mass into exactly dry months, whose frequency is set by the Gaussian lower tail rather than by precipitation intermittency. Because temperature and precipitation are fitted and sampled independently, the GP represents no dependence between them.

\begin{figure}[H]
    \centering
    \includegraphics[width=1.0\linewidth]{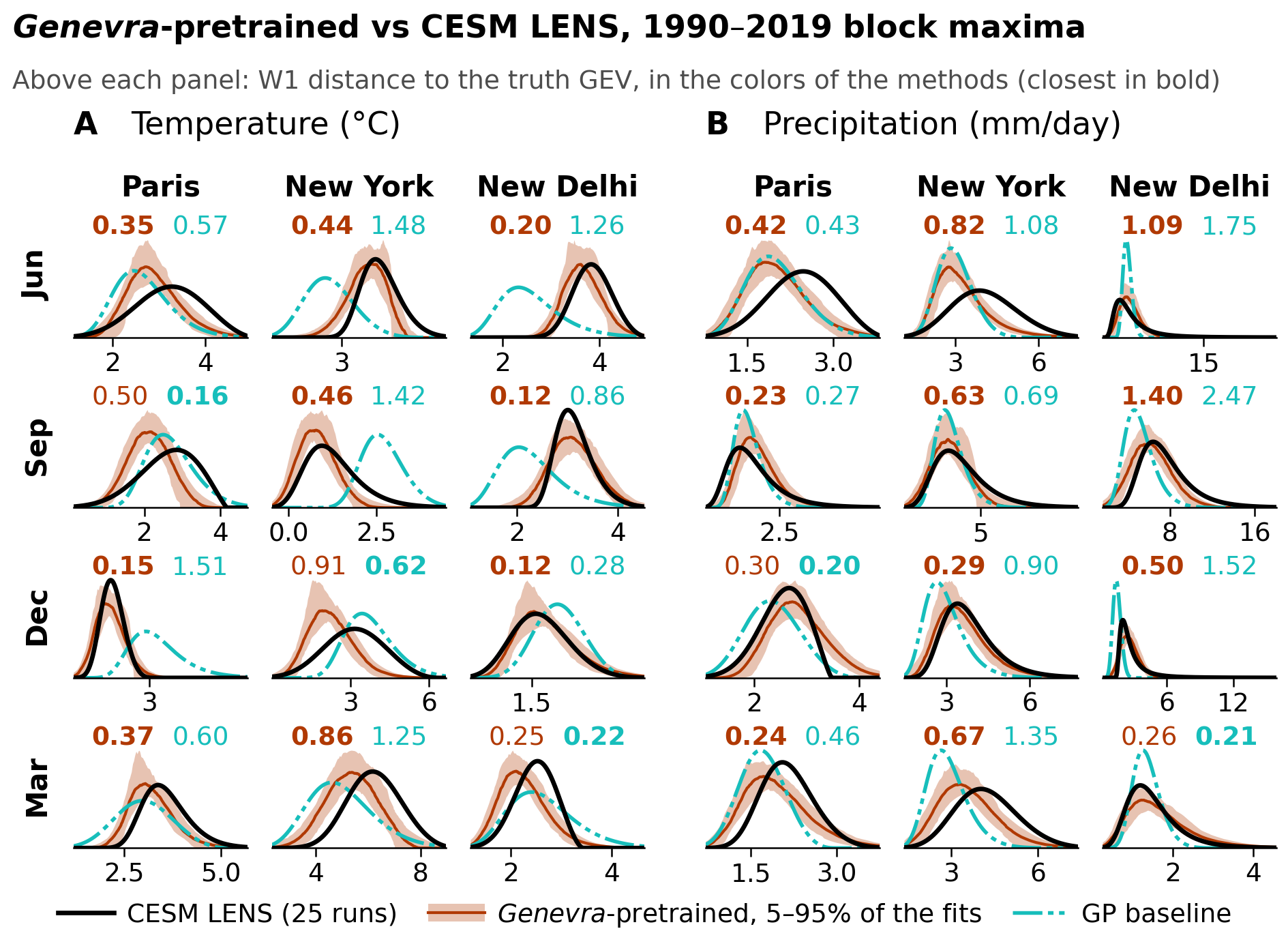}
    \caption{\textbf{\genevrapre and GP fits to CESM2-LENS block maxima.} GEV densities fitted to 1990--2019 block maxima for temperature (A) and precipitation (B) at Paris, New York and New Delhi, for June, September, December and March. Black lines show the fit to 25 CESM2-LENS members; orange lines and shading show \genevrapre and the 5th--95th percentile range of repeated fits; cyan dash-dotted lines show the GP baseline. Numbers above each panel give the 1-Wasserstein distance to the CESM2-LENS GEV, in the color of each method, with the closest in bold.}
    \label{fig:gev_cesm}
\end{figure}

\paragraph{Block maxima.} The difference is clearer in the tails (fig.~\ref{fig:gev_cesm}). For 1990--2019 block maxima at Paris, New York and New Delhi, the GEV fitted to \genevrapre is closer to the CESM2-LENS GEV than that of the GP in 9 of the 12 month--variable cases for temperature and 10 of 12 for precipitation. The GP's errors are large and systematic: its temperature maxima are displaced by up to about 1.5\,°C (June at New York and New Delhi, September at New York, December at Paris), because a Gaussian fitted to all months does not constrain the location of their maximum, and its precipitation maxima are far too narrow at New Delhi, where monsoon extremes are strongly skewed. The generator's errors are smaller but consistent in sign: its temperature maxima tend to sit slightly below those of CESM2-LENS (e.g.\ December and March at New York, 0.9\,°C), in line with the under-dispersion discussed in the main text, and its largest precipitation errors occur in the New Delhi monsoon (1.1--1.4\,mm\,day$^{-1}$ in June and September), where the GP fares worse still (1.8--2.5\,mm\,day$^{-1}$).

\section{Distributional diagnostics per season}
\label{sec:supp-distributional}

This section reports, season by season, the grid-point diagnostics summarized in the main text: mean differences, standard-deviation ratios, 1-Wasserstein distances, L-moment ratios of order three and four, and temperature-precipitation correlations, all between \genevrapre and the held-out CESM2-LENS test members.

Two conventions apply throughout. First, every statistic is computed across the ensemble dimension at fixed conditioning month, and only then averaged over the months of a season, so that the forced trend and the seasonal cycle do not enter the distributions being compared. Second, and more importantly, the relevant point of comparison is not zero. Two independent 25-member samples of the same ensemble differ from each
other by a finite amount that reflects sampling variability alone, and that amount is the floor below which no emulator of internal variability can be expected to go. We therefore report, alongside each generator-versus-test diagnostic, the same statistic computed between the training and the test members, and read the generator against that reference rather than against perfect agreement.

\begin{figure}[p]
    \centering
    \rotatebox{90}{\begin{minipage}{\textheight}
    \centering
    \includegraphics[width=\linewidth,height=0.8\textwidth,keepaspectratio]{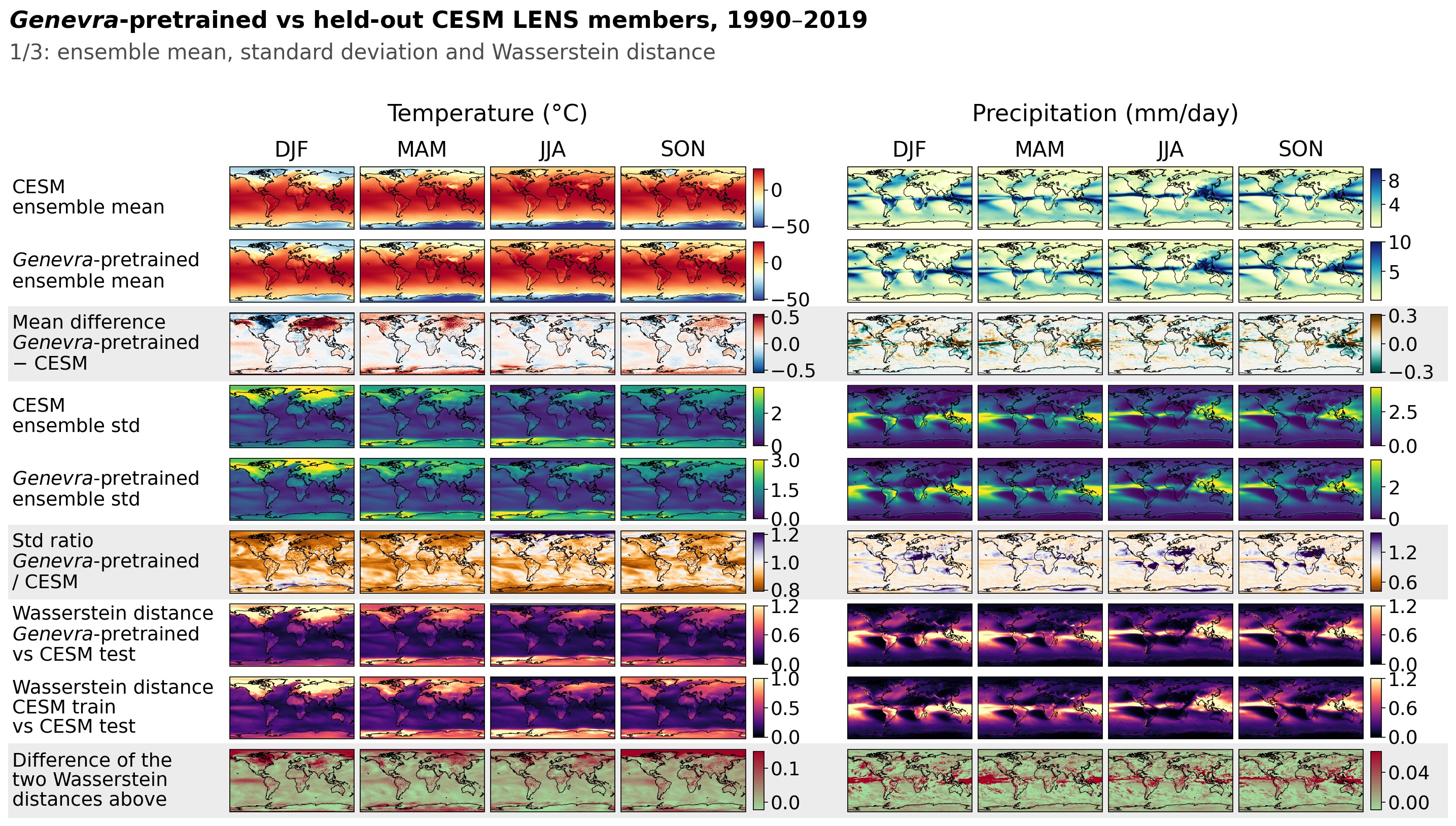}
    \caption{\textbf{Seasonal ensemble mean, standard deviation and Wasserstein distance of \genevrapre against held-out CESM2-LENS members (1/3).}
    Columns: the four seasons (DJF, MAM, JJA, SON) for near-surface temperature (left block, $^\circ$C) and precipitation (right block, mm\,day$^{-1}$), 1990--2019. Each statistic is computed across the ensemble at each grid cell and month, then averaged over the months of the season. CESM refers to the 25 held-out test members of CESM2-LENS; \genevrapre uses all generated samples.
    \textbf{Rows 1--3:} ensemble mean of CESM2-LENS and of the generator, and their difference (generator minus CESM2-LENS).
    \textbf{Rows 4--6:} ensemble standard deviation of CESM2-LENS and of the generator, and their ratio (generator over CESM2-LENS); values below one indicate under-dispersion.
    \textbf{Rows 7--9:} grid-point 1-Wasserstein distance between the generator and the test members (25 generated samples drawn at random, averaged over 20 draws), the same distance between the 25 training members and the test members, and the difference between the two. The train--test distance is the floor set by sampling variability alone: a difference near zero indicates that the generator is indistinguishable from an independent 25-member subset of the ensemble, and positive values give the residual gap to that floor.
    Shaded rows are the generator--CESM2-LENS comparisons. Each row and variable shares one color scale across the four seasons.}
    \label{fig:supp_diagnostics}
    \end{minipage}}
\end{figure}

\begin{figure}[p]
    \centering
    \rotatebox{90}{\begin{minipage}{\textheight}
    \centering
    \includegraphics[width=\linewidth,height=0.8\textwidth,keepaspectratio]{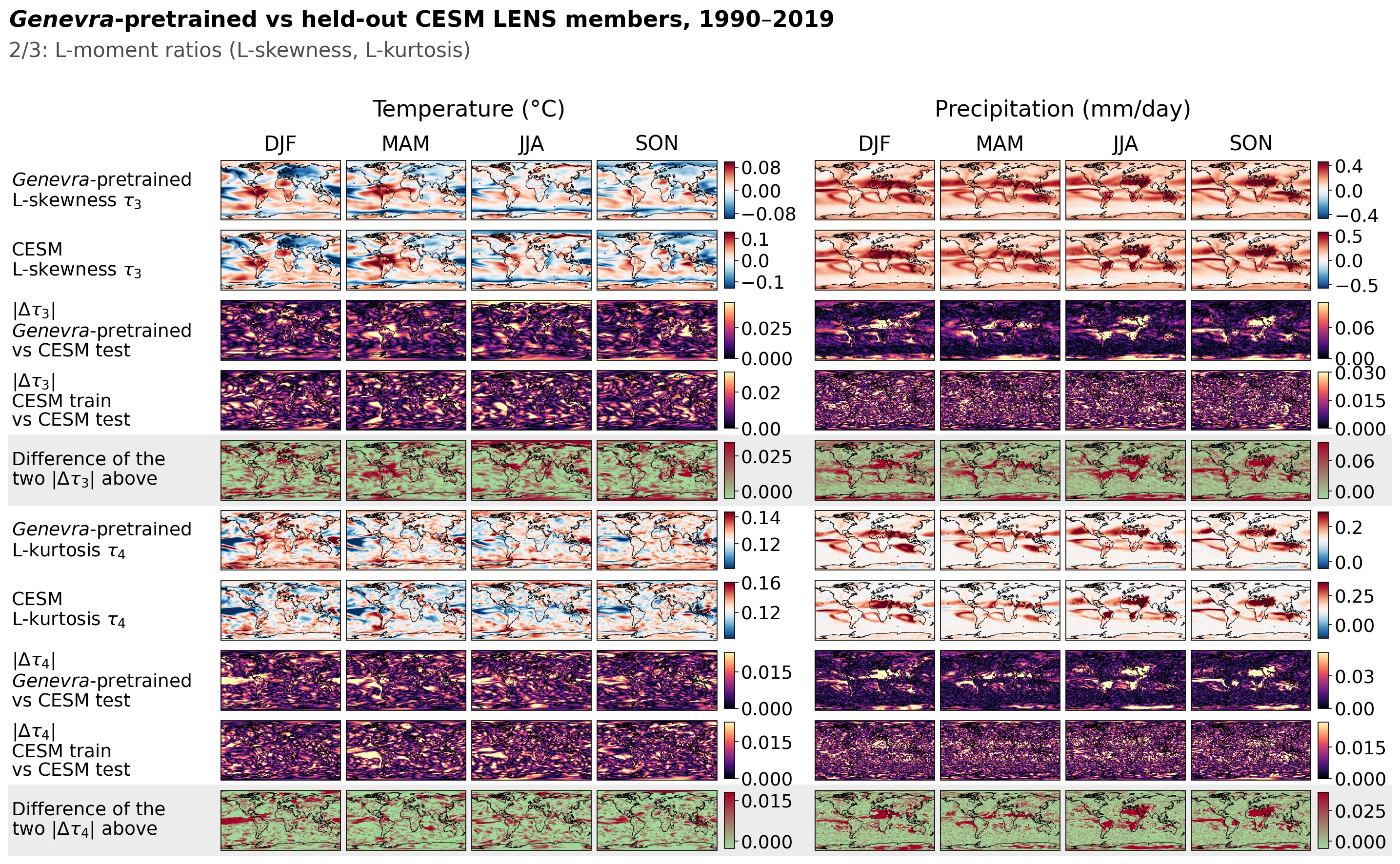}
    \caption{\textbf{Seasonal L-moment ratios of \genevrapre against held-out CESM2-LENS members (2/3).}
    Same columns, period and averaging as Fig.~\ref{fig:supp_diagnostics}. L-skewness $\tau_3$ (rows 1--5) and L-kurtosis $\tau_4$ (rows 6--10), both dimensionless, show whether the shape of the distribution is reproduced beyond its first two moments. For each ratio, the rows show: its value for the generator and for the CESM2-LENS test members; the absolute difference between the generator and the test members; the absolute difference between the 25 training members and the test members (the sampling floor); and the difference between these two absolute differences (shaded rows). Positive values in the shaded rows indicate a shape error larger than sampling alone would produce. Generator ratios are computed on 25 randomly drawn samples, averaged over 20 draws, to match the size of the test ensemble.}
    \label{fig:supp_diagnostics_lmoments}
    \end{minipage}}
\end{figure}

\begin{figure}[p]
    \centering
    \rotatebox{90}{\begin{minipage}{\textheight}
    \centering
    \includegraphics[width=\linewidth,height=0.8\textwidth,keepaspectratio]{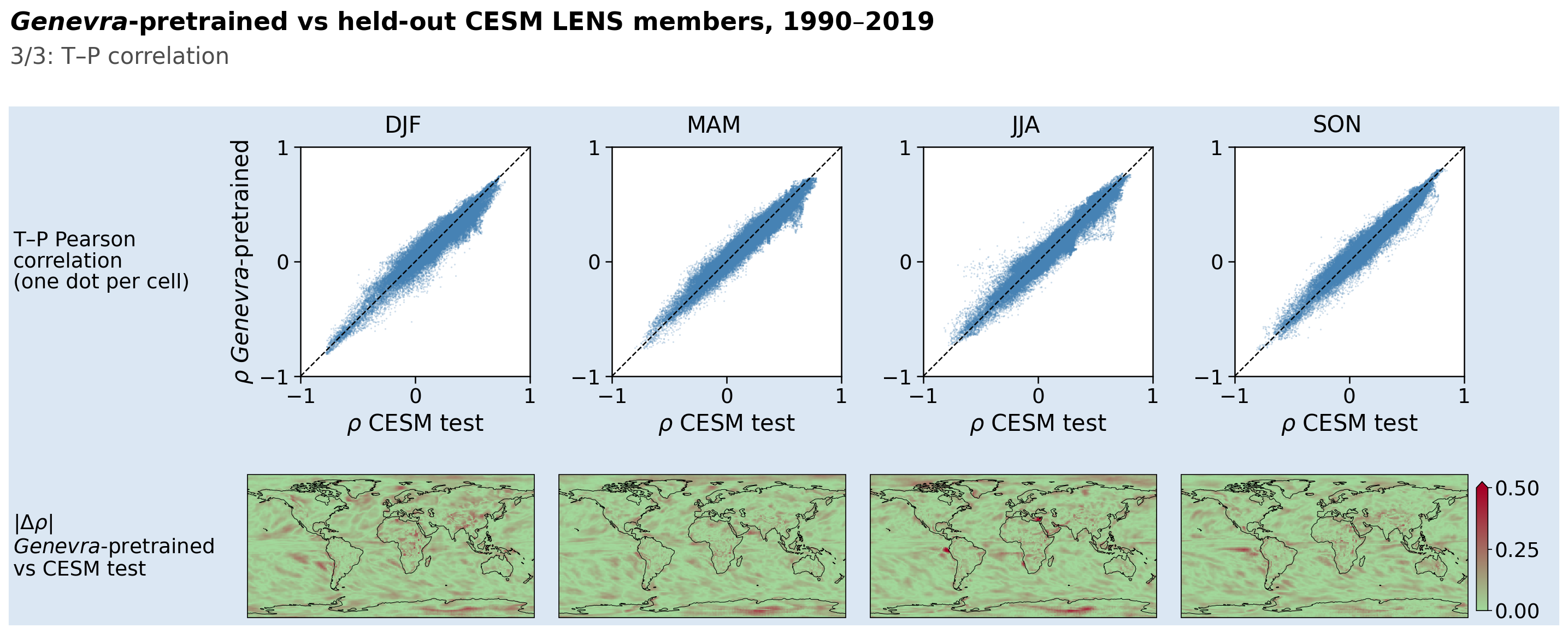}
    \caption{\textbf{Seasonal temperature--precipitation correlation of \genevrapre against held-out CESM2-LENS members (3/3).}
    Columns: the four seasons, 1990--2019. At each grid cell, the Pearson correlation between monthly temperature and precipitation anomalies (deviations from each calendar month's mean) is computed over the months of the season within each ensemble member, then averaged across members with the Fisher $z$-transform (25 CESM2-LENS test members; 25 generated samples).
    \textbf{Top row:} correlation of the generator against that of the test members, one dot per grid cell; the dashed line is the one-to-one line.
    \textbf{Bottom row:} absolute difference $|\Delta\rho|$ between the generator and the test-member correlations at each grid cell.}
    \label{fig:supp_diagnostics_correlation}
    \end{minipage}}
\end{figure}
\clearpage

\subsection{Mean differences and standard-deviation ratios}
\label{sec:supp-mean-std}

The first two rows of Figure~\ref{fig:supp_diagnostics} separate the two
first-order failure modes of a stochastic emulator: placing the
distribution in the wrong location, and giving it the wrong width.

The mean difference isolates the first. Because the generator operates
on residuals and the forced response is added back at reconstruction,
a non-zero mean difference can originate either in the trend model or in
the residual generator, and the two are not distinguishable from this
map alone; it is nonetheless the diagnostic that would reveal a
systematic offset propagating into every downstream statistic.

The standard-deviation ratio isolates the second, and is the more
informative of the two for our purpose. A ratio below unity means the
generator produces an ensemble narrower than the reference. Values are reported in
Table~\ref{tab:supp_mean_std}.
\begin{table}[H]
\centering
\small
\caption{Area-weighted mean absolute difference and median standard-deviation ratio, by season and variable. The train-versus-test rows give the value obtained between two disjoint subsets of CESM2-LENS members and therefore measure sampling variability alone.}
\label{tab:supp_mean_std}
\renewcommand{\arraystretch}{1.4}
{\footnotesize
\begin{tabular}{lllll}
\toprule
Diagnostic & DJF & MAM & JJA & SON \\
\midrule
\multicolumn{5}{l}{\textit{Temperature ($^\circ$C)}} \\
Mean abs. difference, train vs. test (floor) & 0.04 & 0.03 & 0.02 & 0.03 \\
Mean abs. difference, \genevrapre vs. test & 0.09 & 0.07 & 0.05 & 0.07 \\
Std. ratio, train vs. test (floor) & 1.02 & 1.03 & 1.03 & 1.02 \\
Std. ratio, \genevrapre vs. test (median) & 0.91 & 0.92 & 0.94 & 0.93 \\
Std. ratio, \genevrapre vs. test (5--95\%) & 0.83--1.01 & 0.84--1.00 & 0.85--1.04 & 0.83--1.01 \\
Std. ratio, GP baseline vs. test (median, 17 points) & 1.01 & 1.01 & 1.01 & 1.00 \\
\addlinespace
\multicolumn{5}{l}{\textit{Precipitation (mm\,day$^{-1}$)}} \\
Mean abs. difference, train vs. test (floor) & 0.035 & 0.033 & 0.032 & 0.031 \\
Mean abs. difference, \genevrapre vs. test & 0.073 & 0.065 & 0.064 & 0.069 \\
Std. ratio, train vs. test (floor) & 1.04 & 1.04 & 1.05 & 1.04 \\
Std. ratio, \genevrapre vs. test (median) & 0.96 & 0.96 & 0.96 & 0.95 \\
Std. ratio, \genevrapre vs. test (5--95\%) & 0.86--1.29 & 0.86--1.19 & 0.86--1.49 & 0.85--1.39 \\
Std. ratio, GP baseline vs. test (median, 17 points) & 1.00 & 0.98 & 1.01 & 0.99 \\
\bottomrule
\end{tabular}}

\end{table}

\subsection{Wasserstein distances}
\label{sec:supp-wasserstein}

Moments summarize a distribution; the 1-Wasserstein distance compares it in full. It measures the minimal cost of transporting one empirical distribution onto another, is expressed in the units of the variable, and is sensitive to differences anywhere in the distribution, including
the tails that the first two moments do not constrain.

The third row of Figure~\ref{fig:supp_diagnostics} shows the difference between the generator-to-test distance and the train-to-test distance rather than the raw distance, because the raw quantity is positively biased at finite sample size even for two samples drawn from the same distribution. Plotting the difference removes that bias and makes zero the meaningful reference: a value near zero means that, at 25 samples, the generator cannot be distinguished from an independent draw of the ensemble itself.

Table~\ref{tab:supp_wasserstein} reports the domain medians, together with a Gaussian process baseline that indicates what a smooth, pointwise, univariate emulator achieves on the same task.

\begin{table}[H]
\centering
\small
\caption{Median grid-point 1-Wasserstein distance by season and variable, at matched sample size (25 draws, averaged over 20 draws).}
\label{tab:supp_wasserstein}
\renewcommand{\arraystretch}{1.4}
\begin{tabular}{llllll}
\toprule
 &  & DJF & MAM & JJA & SON \\
Variable & Comparison &  &  &  &  \\
\midrule
\multirow[t]{5}{*}{Temperature (°C)} & CESM train vs. CESM test (floor) & 0.25 & 0.25 & 0.21 & 0.23 \\
 & \genevrapre vs. CESM test & 0.27 & 0.26 & 0.23 & 0.25 \\
 & CESM train vs. CESM test, 17 points (floor) & 0.40 & 0.43 & 0.34 & 0.35 \\
 & \genevrapre vs. CESM test, 17 points & 0.40 & 0.46 & 0.37 & 0.39 \\
 & GP baseline vs. CESM test, 17 points & 0.41 & 0.45 & 0.37 & 0.38 \\
\cline{1-6}
\multirow[t]{5}{*}{Precipitation (mm\,day$^{-1}$)} & CESM train vs. CESM test (floor) & 0.332 & 0.350 & 0.293 & 0.303 \\
 & \genevrapre vs. CESM test & 0.336 & 0.353 & 0.296 & 0.312 \\
 & CESM train vs. CESM test, 17 points (floor) & 0.321 & 0.376 & 0.291 & 0.399 \\
 & \genevrapre vs. CESM test, 17 points & 0.355 & 0.381 & 0.298 & 0.430 \\
 & GP baseline vs. CESM test, 17 points & 0.374 & 0.456 & 0.305 & 0.490 \\
\cline{1-6}
\bottomrule
\end{tabular}
\end{table}

\subsection{L-moments}
\label{sec:supp-lmoments}

Sample moments of order three and four are highly sensitive to outliers and are unreliable for the sample sizes available here, particularly for precipitation, whose distribution is intermittent and heavy-tailed. L-moments avoid this: being linear combinations of order statistics, their sample estimators have variance comparable to that of the mean,
and they exist whenever the distribution has a finite first moment.

We compare the two dimensionless ratios. L-skewness
$\tau_3 = \lambda_3/\lambda_2$ measures asymmetry and is bounded in $(-1,1)$; for precipitation it is strongly positive, reflecting the long right tail, and reproducing it is a prerequisite for reproducing wet extremes. L-kurtosis $\tau_4 = \lambda_4/\lambda_2$ measures the weight of the tails relative to the shoulders of the distribution and is bounded below by $\tfrac{1}{4}(5\tau_3^2 - 1)$; it is the quantity that governs how far the distribution extends beyond its bulk, and therefore
the one most directly tied to the extreme-value behaviour examined in the main text.

Rows four and five of Figure~\ref{fig:supp_diagnostics} map the
differences $\Delta\tau_3$ and $\Delta\tau_4$ between generated and reference distributions. A negative $\Delta\tau_4$ would indicate that the generator produces lighter tails than the reference at fixed variance, a compression invisible in the mean and the standard deviation, and the reason these ratios are reported alongside them.

\begin{table}[H]
\centering
\small
\caption{Area-weighted median L-moment ratios and their differences, by season and variable. The train-versus-test rows give the difference obtained between two disjoint subsets of CESM2-LENS members and set the level attributable to sampling alone.}
\label{tab:supp_lmoments}
\renewcommand{\arraystretch}{1.4}
\begin{tabular}{lcccc}
\toprule
Quantity & DJF & MAM & JJA & SON \\
\midrule
\multicolumn{5}{l}{\textit{Temperature}} \\
$\tau_3$ reference (test members) & 0.010 & 0.011 & 0.005 & 0.003 \\
$\Delta\tau_3$, train vs. test (floor) & 0.003 & -0.001 & -0.002 & 0.002 \\
$\Delta\tau_3$, \genevrapre vs. test & -0.001 & -0.004 & -0.002 & -0.002 \\
$\tau_4$ reference (test members) & 0.123 & 0.122 & 0.122 & 0.123 \\
$\Delta\tau_4$, train vs. test (floor) & 0.001 & -0.000 & 0.001 & 0.001 \\
$\Delta\tau_4$, \genevrapre vs. test & 0.003 & 0.003 & 0.002 & 0.002 \\
\addlinespace
\multicolumn{5}{l}{\textit{Precipitation}} \\
$\tau_3$ reference (test members) & 0.172 & 0.168 & 0.158 & 0.162 \\
$\Delta\tau_3$, train vs. test (floor) & 0.001 & 0.000 & 0.001 & -0.000 \\
$\Delta\tau_3$, \genevrapre vs. test & -0.022 & -0.019 & -0.018 & -0.021 \\
$\tau_4$ reference (test members) & 0.136 & 0.135 & 0.136 & 0.136 \\
$\Delta\tau_4$, train vs. test (floor) & 0.001 & 0.000 & 0.001 & 0.000 \\
$\Delta\tau_4$, \genevrapre vs. test & -0.001 & 0.001 & -0.001 & -0.002 \\
\bottomrule
\end{tabular}
\end{table}

\subsection{Temperature-precipitation correlation}
\label{sec:supp-correlation}

The diagnostics above treat each variable separately. A generator can reproduce both marginal distributions exactly and still fail on the quantity that matters for compound events, namely their joint dependence. Because the flow-matching model is trained on joint fields, that dependence is learned rather than imposed, and it is therefore a diagnostic of the generative stage specifically, in contrast to variable-wise bias-correction methods for which it is structurally unconstrained.

We compute the local Pearson correlation between monthly temperature and precipitation anomalies, the anomalies being taken relative to the mean of each calendar month so that the within-season climatological contrast between months does not contribute a spurious covariance. Correlations
are computed per realization and averaged in Fisher-$z$ space, which avoids the bias that arises from averaging bounded quantities directly.

The sixth row of Figure~\ref{fig:supp_diagnostics} maps
$\Delta\rho = \rho^{\mathrm{gen}} - \rho^{\mathrm{ref}}$. The sign of
$\rho$ itself is regionally structured --- negative over most
continental mid-latitudes in summer, where evaporative cooling and cloud
shading link wet months to cool ones, and positive in regions where
moisture convergence accompanies warm advection --- so the relevant
question is not whether $\Delta\rho$ is small everywhere but whether it
is unstructured. A spatially coherent $\Delta\rho$ would indicate that
the generator has learned a dependence of the wrong sign in a particular
regime, whereas scattered residuals of both signs indicate estimation
noise at finite sample size.

\paragraph{Scatter diagnostic.}
The bottom row of Figure~\ref{fig:supp_diagnostics} presents the same
information without spatial structure: each marker is one grid cell,
with the reference correlation on the horizontal axis and the generated
correlation on the vertical axis, and the one-to-one line drawn for
reference. Three features are read from it. The \emph{position} of the
cloud relative to the diagonal gives any systematic bias: a cloud
displaced upward means the generator produces correlations that are
uniformly too positive. The \emph{slope} of the cloud gives a
regression-to-the-mean effect: a slope below one means the generator
compresses the range of correlations, reproducing the sign but
attenuating the amplitude of the coupling, which is the multivariate
analogue of the under-dispersion diagnosed in
Section~\ref{sec:supp-mean-std}. The \emph{width} of the cloud gives the
local error, and is expected to narrow near $\rho = \pm 1$, where the
correlation is bounded and its sampling distribution is compressed.

Table~\ref{tab:supp_correlation} reports the area-weighted mean absolute difference, the centred pattern correlation between the two maps, and the slope of the scatter.

\begin{table}[H]
\centering
\small
\caption{Temperature-precipitation correlation diagnostics, by season. The train-versus-test rows give the values obtained between two disjoint subsets of CESM2-LENS members and set the level attributable to sampling alone.}
\label{tab:supp_correlation}
\renewcommand{\arraystretch}{1.4}
\begin{tabular}{lcccc}
\toprule
Diagnostic & DJF & MAM & JJA & SON \\
\midrule
\multicolumn{5}{l}{\textit{Train vs. test (floor)}} \\
Mean $|\Delta\rho|$ (area-weighted) & 0.023 & 0.023 & 0.023 & 0.021 \\
Pattern correlation of $\rho$ maps & 0.994 & 0.994 & 0.994 & 0.995 \\
Scatter slope & 1.00 & 1.00 & 1.00 & 0.99 \\
Cells with sign disagreement (\%) & 3.5 & 3.4 & 3.8 & 3.1 \\
\addlinespace
\multicolumn{5}{l}{\textit{\genevrapre vs. test}} \\
Mean $|\Delta\rho|$ (area-weighted) & 0.054 & 0.047 & 0.051 & 0.050 \\
Pattern correlation of $\rho$ maps & 0.963 & 0.972 & 0.969 & 0.969 \\
Scatter slope & 0.92 & 0.93 & 0.93 & 0.93 \\
Cells with sign disagreement (\%) & 8.1 & 6.7 & 8.8 & 7.8 \\
\bottomrule
\end{tabular}

\end{table}

\section{Seasonal extension of the bias maps after adaptation}
\label{sec:supp-seasonal-bias}

\begin{figure}[p]
    \centering
    \includegraphics[width=\linewidth,height=0.42\textheight,keepaspectratio]{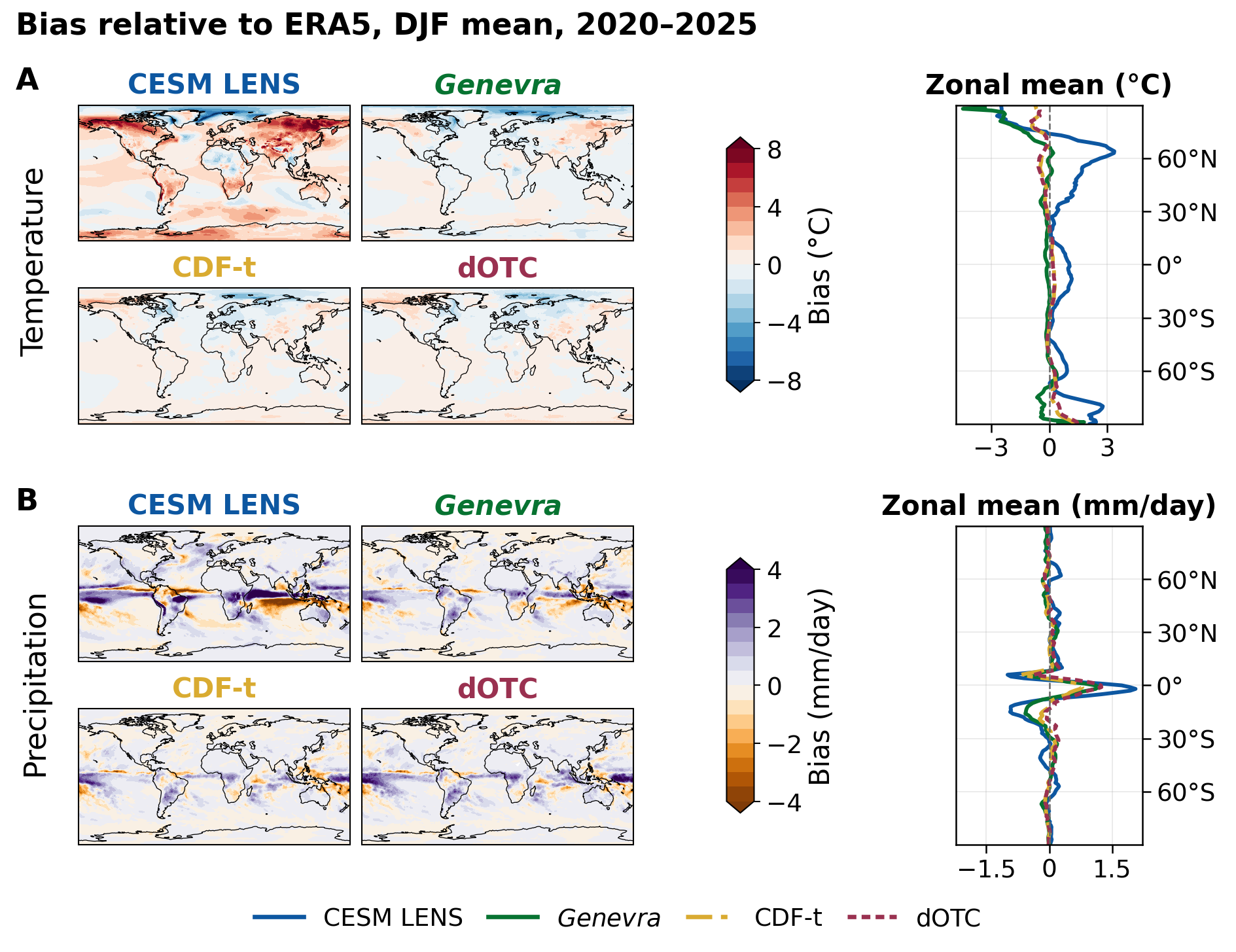}\\[0.4em]
    \includegraphics[width=\linewidth,height=0.42\textheight,keepaspectratio]{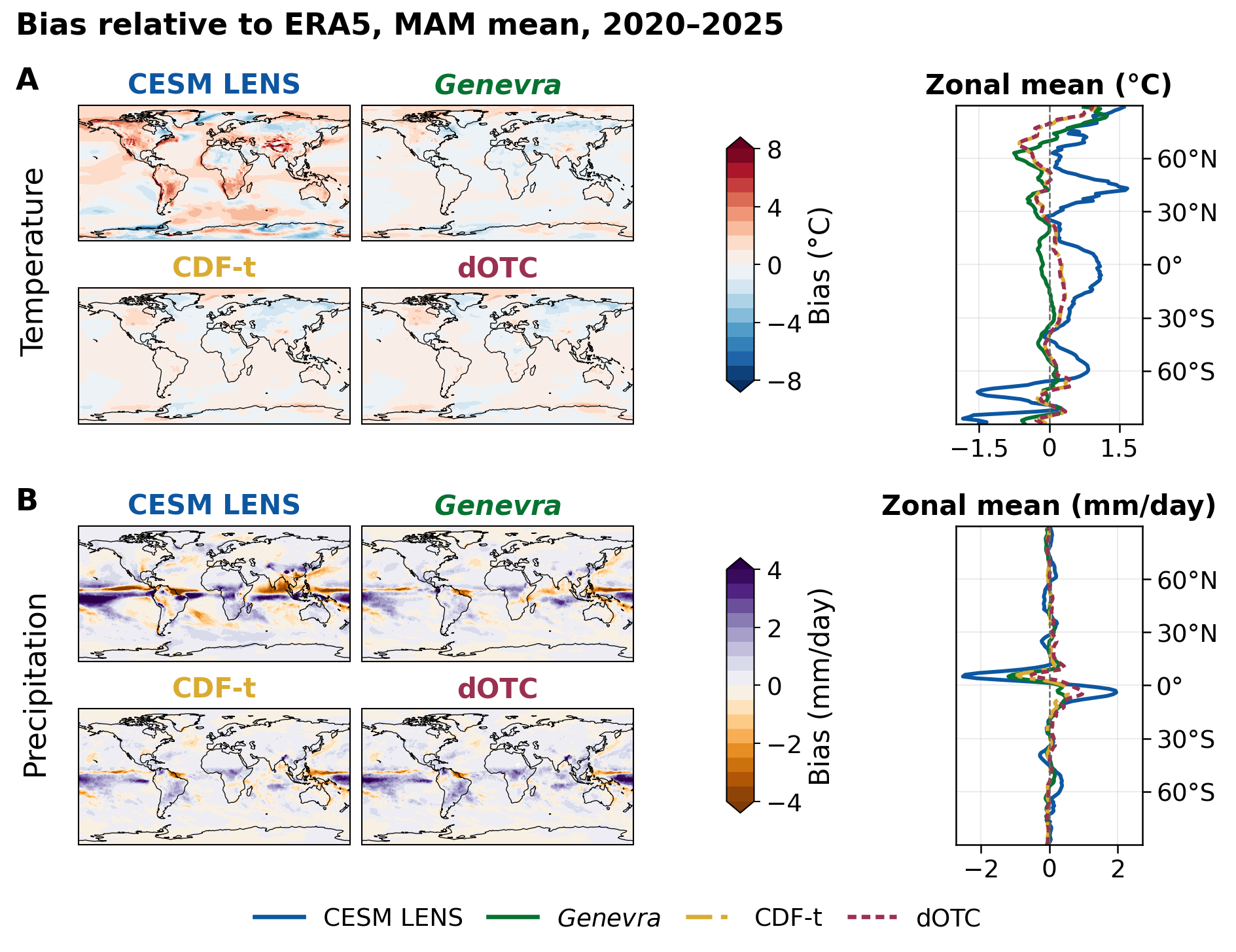}
    \caption{\textbf{Seasonal bias maps relative to ERA5 (DJF and MAM).}
    Seasonal counterparts of Fig.6 for 2020--2025, December--February (top) and March--May (bottom). In each season, panel A shows near-surface temperature and panel B precipitation: mean-bias maps of CESM2-LENS, \textit{Genevra}, CDF-t and dOTC, and the corresponding zonal-mean biases on the right. Biases are defined as each source minus ERA5. Colors and line styles identify the same methods throughout.}
    \label{fig:supp_bias_seasonal}
\end{figure}

The main text reports annual-mean bias maps relative to ERA5 over 2020-2025 (Fig.~6). Figure~\ref{fig:supp_bias_seasonal} shows the same diagnostic for each season, and table~\ref{tab:supp_bias_seasonal} reports the corresponding area-weighted absolute biases. In every season, adaptation reduces the bias of CESM2-LENS by a factor of 2.5-3.6 for temperature and 1.5-1.7 for precipitation. For temperature, \genevra is on par with the two corrections; for precipitation, its residual bias exceeds that of the best correction by 0.06-0.10\,mm\,day$^{-1}$.

\begin{figure}[p]
    \centering
    \includegraphics[width=\linewidth,height=0.42\textheight,keepaspectratio]{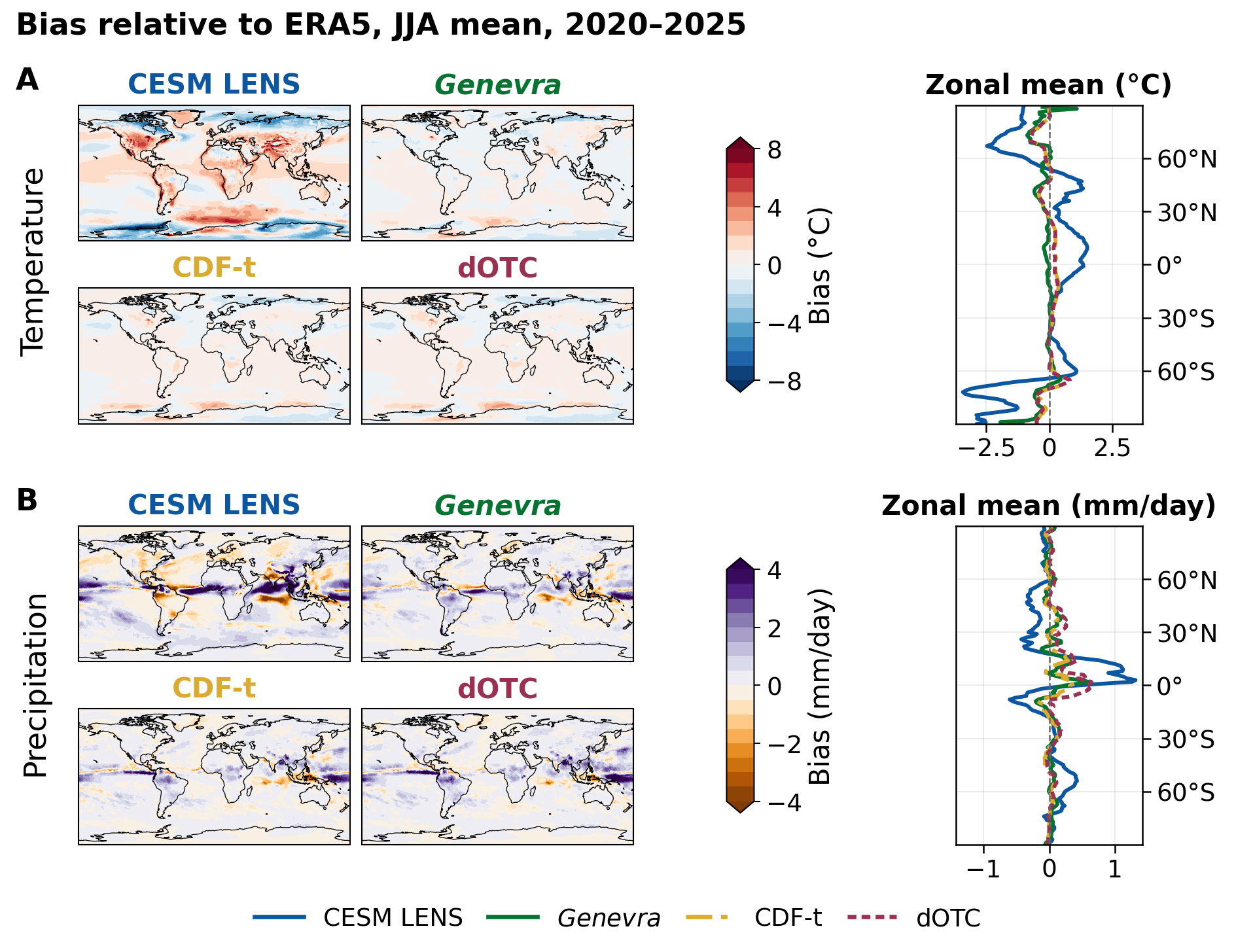}\\[0.4em]
    \includegraphics[width=\linewidth,height=0.42\textheight,keepaspectratio]{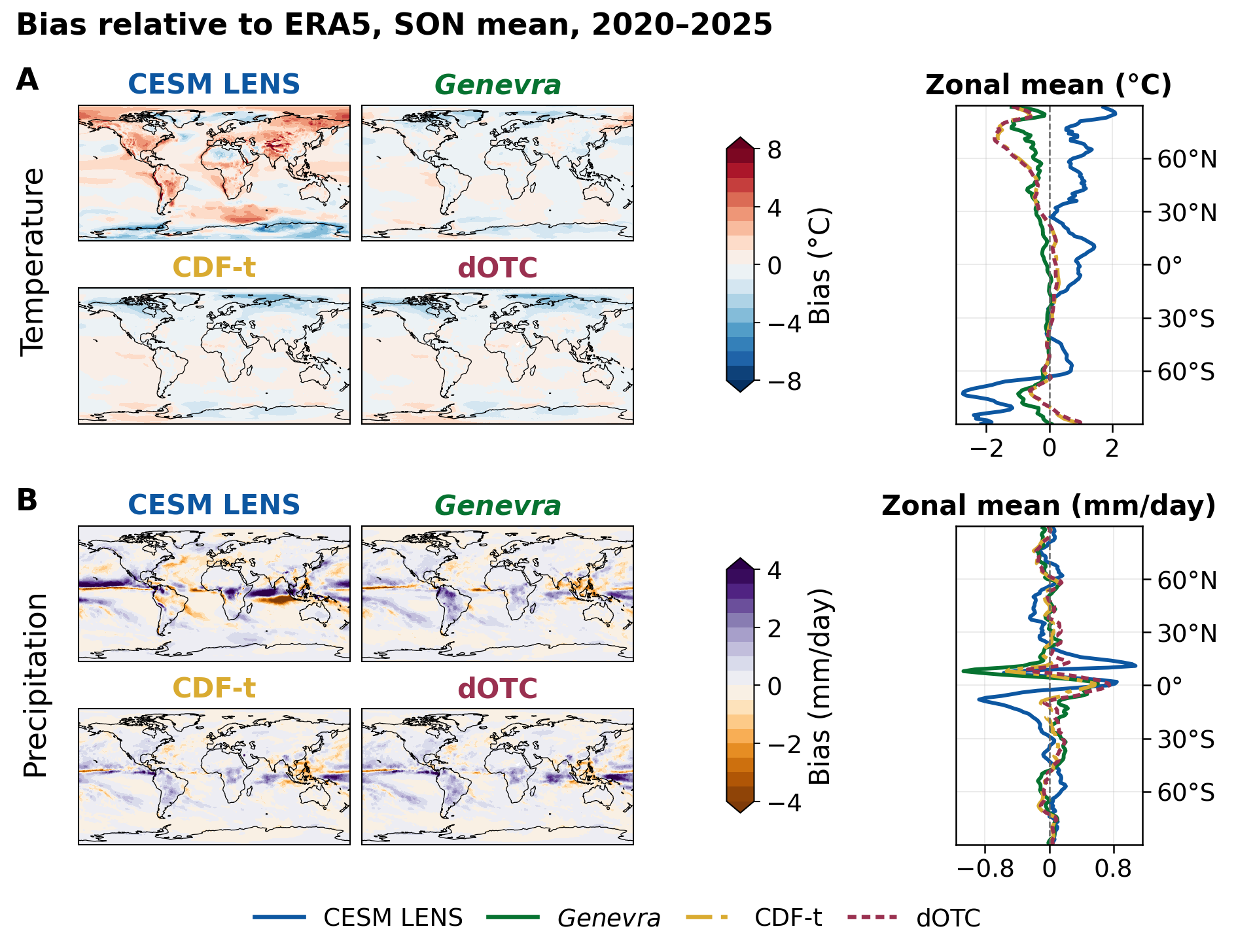}
    \caption{\textbf{Seasonal bias maps relative to ERA5 (JJA and SON).}
    As Fig.~\ref{fig:supp_bias_seasonal}, for June--August (top) and September--November (bottom).}
    \label{fig:supp_bias_seasonal_jja_son}
\end{figure}
\clearpage

\begin{table}[H]
\centering
\caption{\textbf{Bias relative to ERA5 by season (2020-2025).} Mean absolute bias of the time mean, mean bias and mean absolute bias of the standard deviation, for t2m and pr. In parentheses: reduction relative to CESM2-LENS.}

\label{tab:supp_bias_seasonal}
\renewcommand{\arraystretch}{1.4}

{\small
\setlength{\tabcolsep}{4pt}
\begin{tabular}{lcccccccc}
\toprule
 & \multicolumn{4}{c}{t2m ($^\circ$C)} & \multicolumn{4}{c}{pr (mm\,day$^{-1}$)} \\
\cmidrule(lr){2-5} \cmidrule(lr){6-9}
Season & \begin{tabular}[b]{@{}c@{}}CESM2- \\ LENS\end{tabular} & \genevra & CDF-t & dOTC & \begin{tabular}[b]{@{}c@{}}CESM2- \\ LENS\end{tabular} & \genevra & CDF-t & dOTC \\
\midrule
\multicolumn{9}{l}{\textit{Mean absolute bias of the time mean}} \\
Annual & 1.00 & 0.30 (70) & 0.31 (69) & 0.30 (70) & 0.56 & 0.28 (50) & 0.27 (52) & 0.30 (47) \\
DJF & 1.22 & 0.44 (64) & 0.38 (69) & 0.38 (69) & 0.77 & 0.49 (37) & 0.39 (49) & 0.43 (44) \\
MAM & 1.08 & 0.42 (61) & 0.38 (65) & 0.38 (65) & 0.79 & 0.47 (41) & 0.40 (49) & 0.44 (45) \\
JJA & 1.26 & 0.35 (72) & 0.37 (71) & 0.35 (72) & 0.76 & 0.45 (40) & 0.37 (51) & 0.41 (46) \\
SON & 1.12 & 0.45 (60) & 0.43 (61) & 0.43 (62) & 0.64 & 0.44 (31) & 0.38 (41) & 0.41 (37) \\
\addlinespace
\multicolumn{9}{l}{\textit{Mean bias}} \\
Annual & 0.52 & $-$0.11 & 0.01 & 0.00 & 0.04 & 0.04 & 0.03 & 0.14 \\
DJF & 0.73 & $-$0.14 & 0.02 & 0.01 & 0.05 & 0.02 & 0.03 & 0.13 \\
MAM & 0.52 & $-$0.11 & 0.07 & 0.07 & 0.05 & 0.03 & 0.03 & 0.15 \\
JJA & 0.35 & $-$0.10 & 0.08 & 0.06 & 0.07 & 0.06 & 0.05 & 0.15 \\
SON & 0.50 & $-$0.22 & $-$0.12 & $-$0.14 & $-$0.01 & 0.04 & 0.02 & 0.11 \\
\addlinespace
\multicolumn{9}{l}{\textit{Mean absolute bias of the standard deviation}} \\
Annual & 0.15 & 0.13 (10) & 0.11 (24) & 0.13 (9) & 0.32 & 0.25 (22) & 0.20 (39) & 0.27 (17) \\
DJF & 0.21 & 0.21 (2) & 0.17 (18) & 0.20 (7) & 0.45 & 0.37 (19) & 0.31 (31) & 0.38 (16) \\
MAM & 0.21 & 0.18 (15) & 0.17 (21) & 0.19 (8) & 0.45 & 0.32 (28) & 0.30 (32) & 0.37 (17) \\
JJA & 0.21 & 0.19 (6) & 0.17 (19) & 0.17 (16) & 0.40 & 0.32 (19) & 0.27 (33) & 0.31 (21) \\
SON & 0.19 & 0.17 (11) & 0.16 (13) & 0.16 (13) & 0.36 & 0.32 (13) & 0.28 (23) & 0.32 (13) \\
\bottomrule
\end{tabular}}

\end{table}

\section{Seasonal and regional extension of the joint distributions and spectra}
\label{sec:supp-joint-spectra}

\begin{figure}[H]
    \centering
    \includegraphics[width=1.0\linewidth]{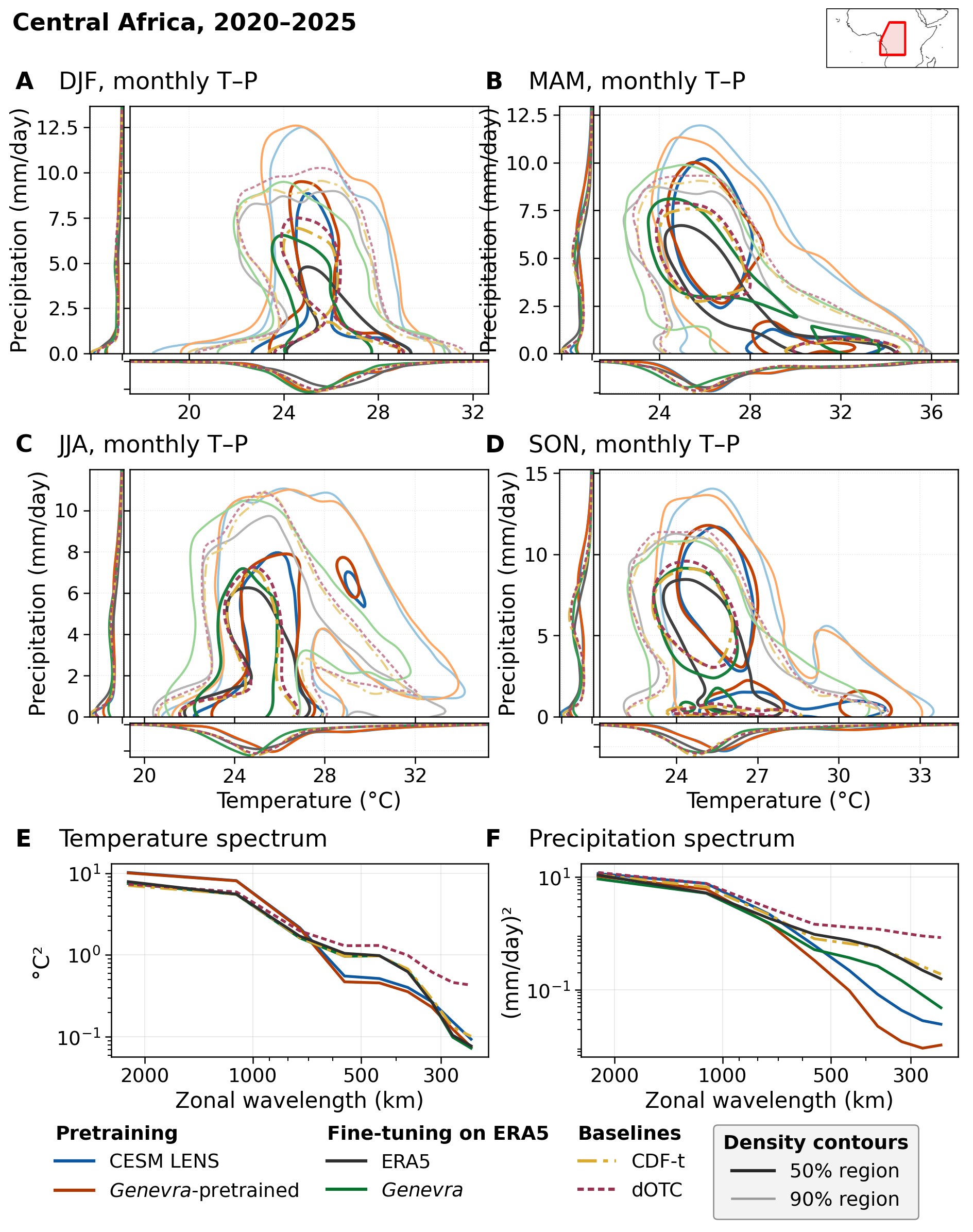}
    \caption{\textbf{Spatial spectra and seasonal joint distributions in Central Africa (CAF), 2020--2025.} (\textbf{A} to \textbf{D}) Joint distributions of monthly temperature and precipitation for DJF, MAM, JJA and SON, with marginal densities; dark and light contours enclose 50\% and 90\% of the probability mass. (\textbf{E} and \textbf{F}) Regional zonal power spectra of temperature and precipitation. The inset shows the region. Sources: CESM2-LENS and the pretrained generator (pretraining), ERA5 and \genevra, and the CDF-t and dOTC baselines.}
    \label{fig:reg_caf}
\end{figure}

\begin{figure}[H]
    \centering
    \includegraphics[width=1.0\linewidth]{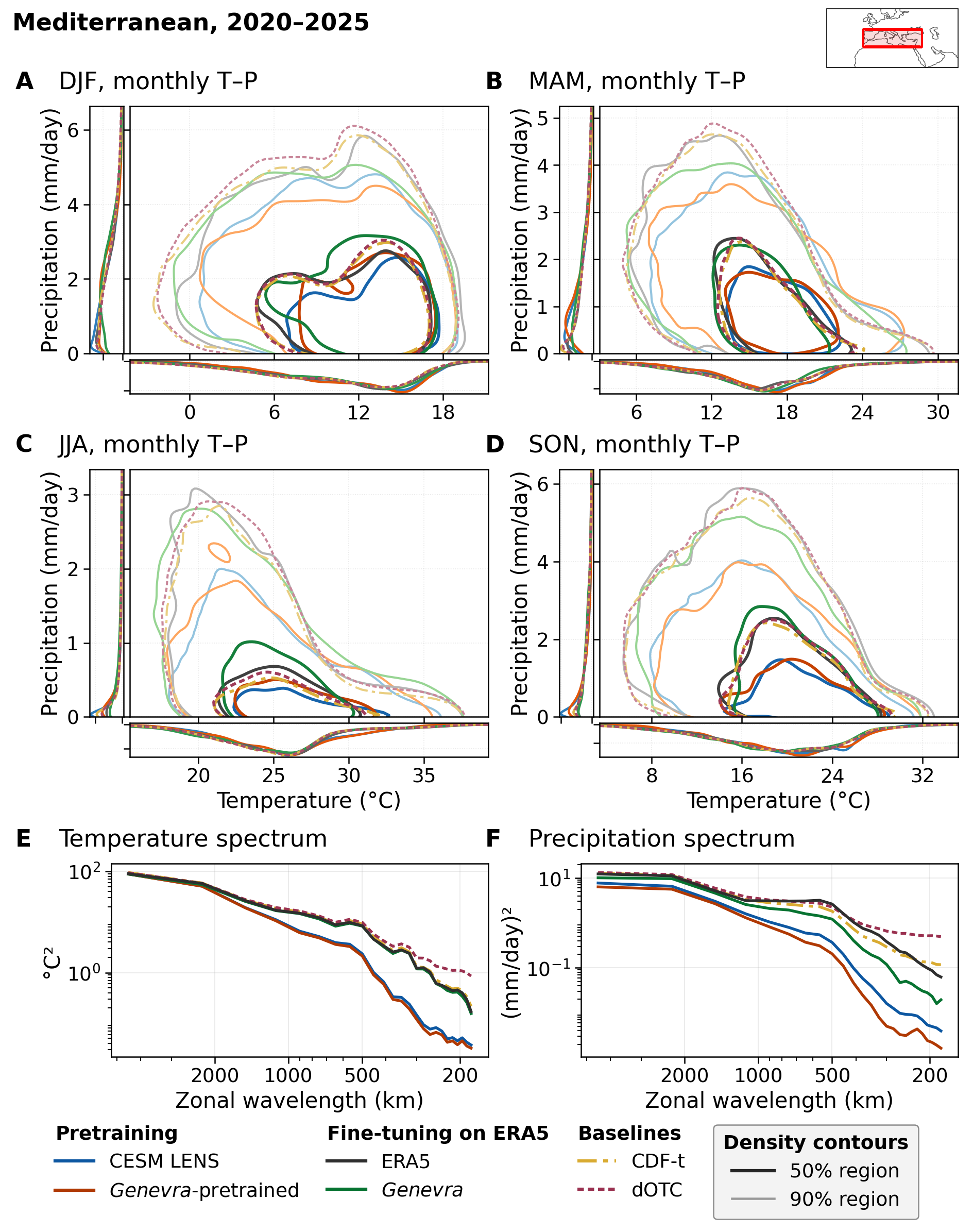}
    \caption{\textbf{As in fig.~\ref{fig:reg_caf}, for the Mediterranean (MED).}}
    \label{fig:reg_med}
\end{figure}

\begin{figure}[H]
    \centering
    \includegraphics[width=1.0\linewidth]{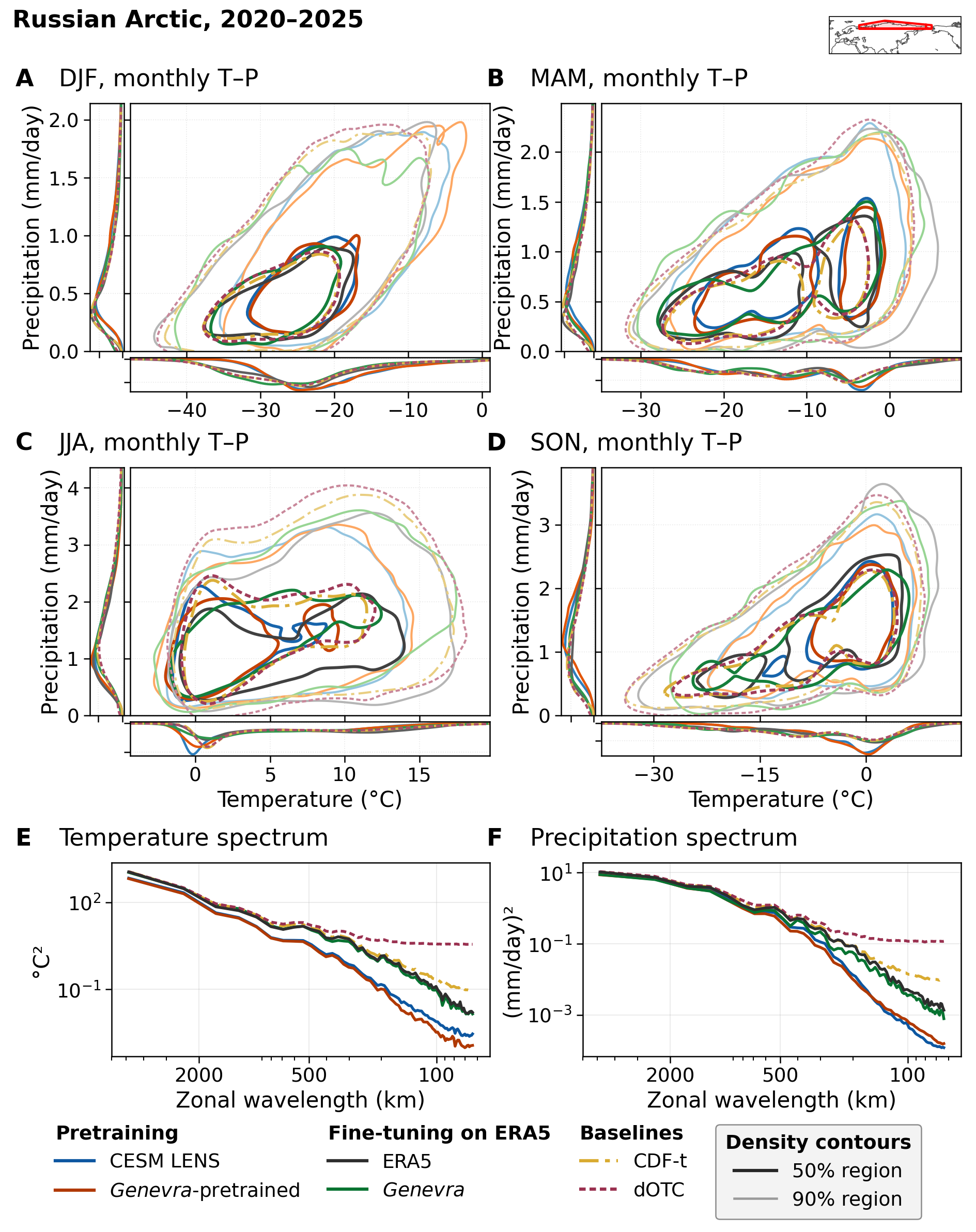}
    \caption{\textbf{As in fig.~\ref{fig:reg_caf}, for the Russian Arctic (RAR).}}
    \label{fig:reg_rar}
\end{figure}

\begin{figure}[H]
    \centering
    \includegraphics[width=1.0\linewidth]{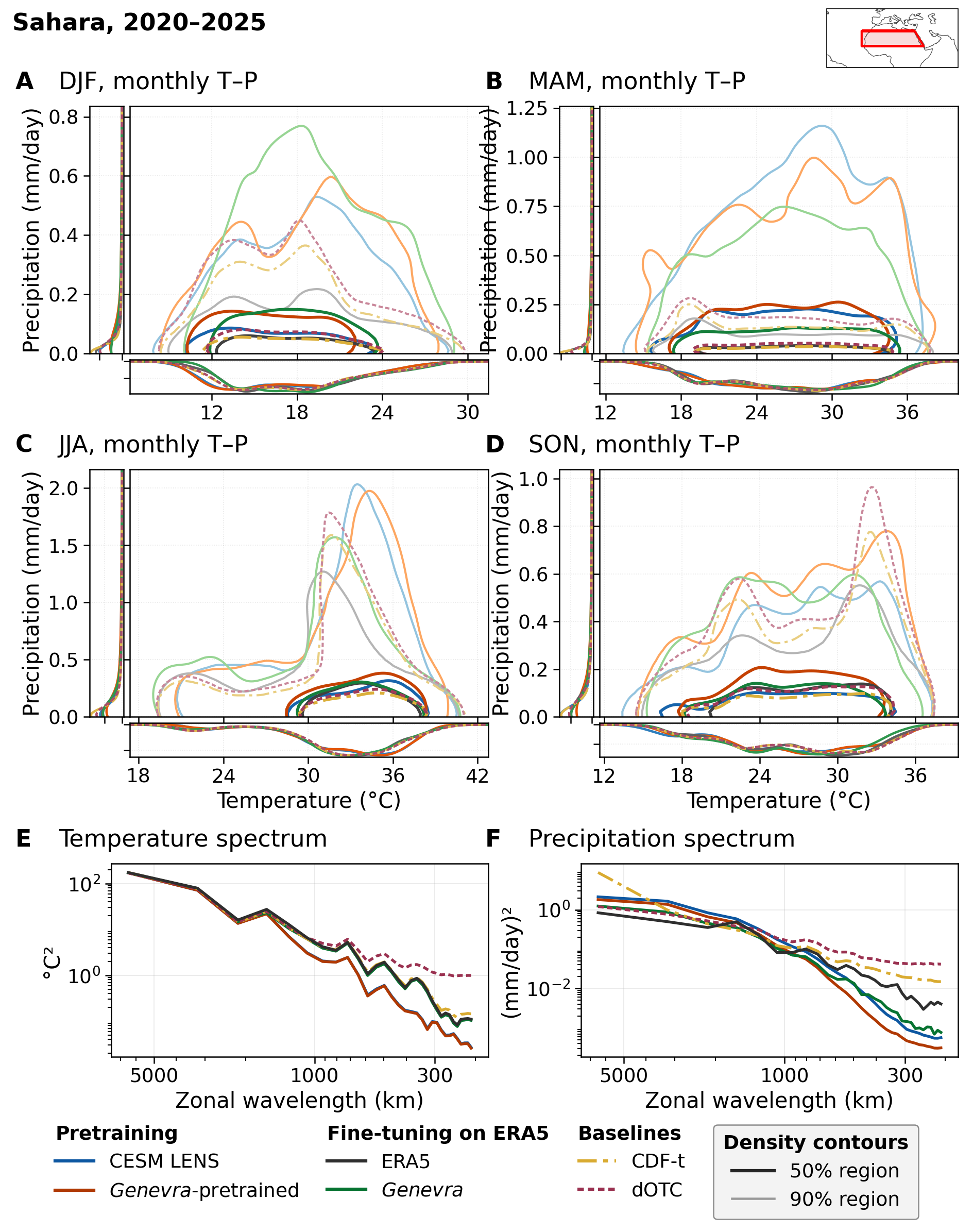}
    \caption{\textbf{As in fig.~\ref{fig:reg_caf}, for the Sahara (SAH).}}
    \label{fig:reg_sah}
\end{figure}

\begin{figure}[H]
    \centering
    \includegraphics[width=1.0\linewidth]{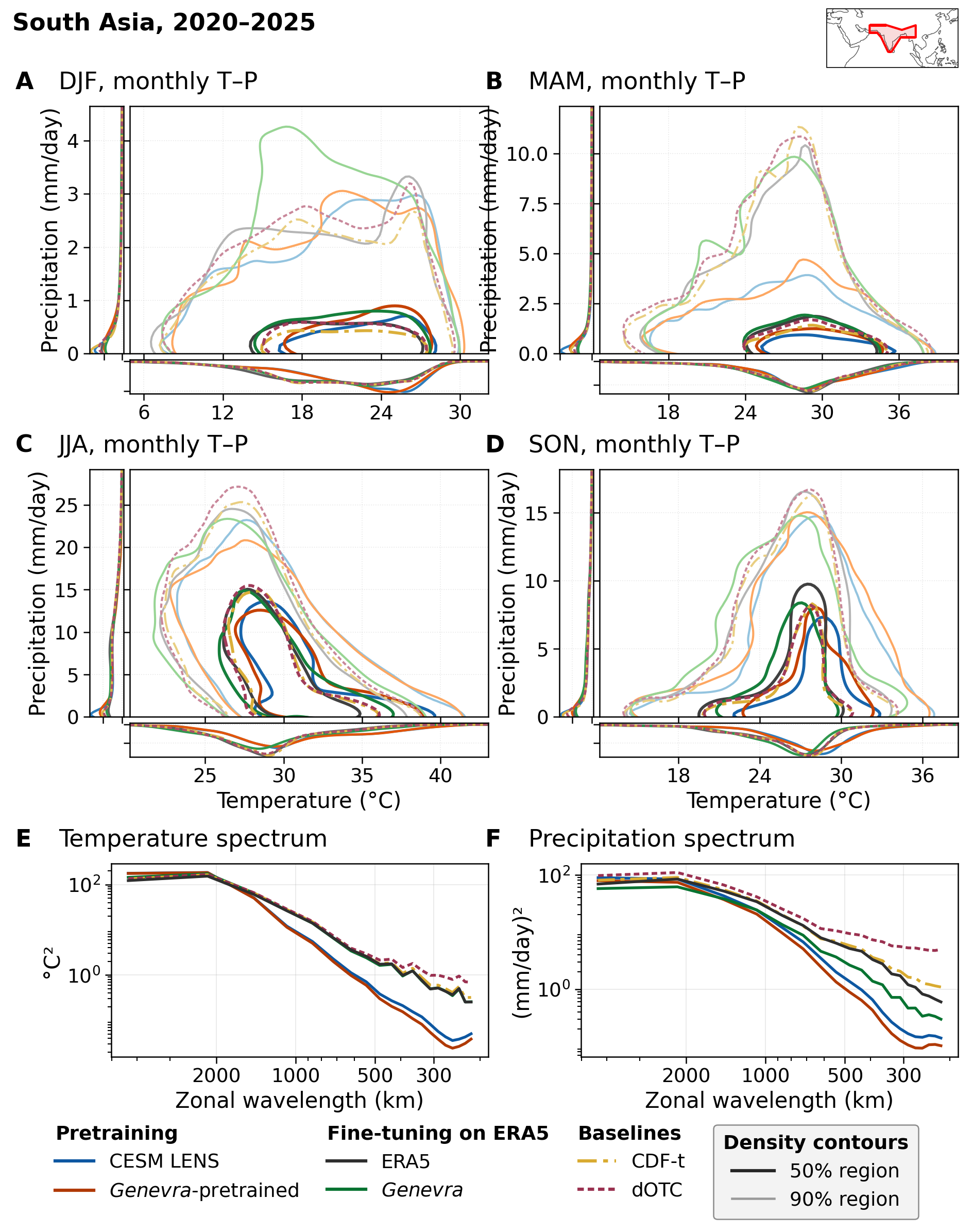}
    \caption{\textbf{As in fig.~\ref{fig:reg_caf}, for South Asia (SAS).}}
    \label{fig:reg_sas}
\end{figure}

\begin{figure}[H]
    \centering
    \includegraphics[width=1.0\linewidth]{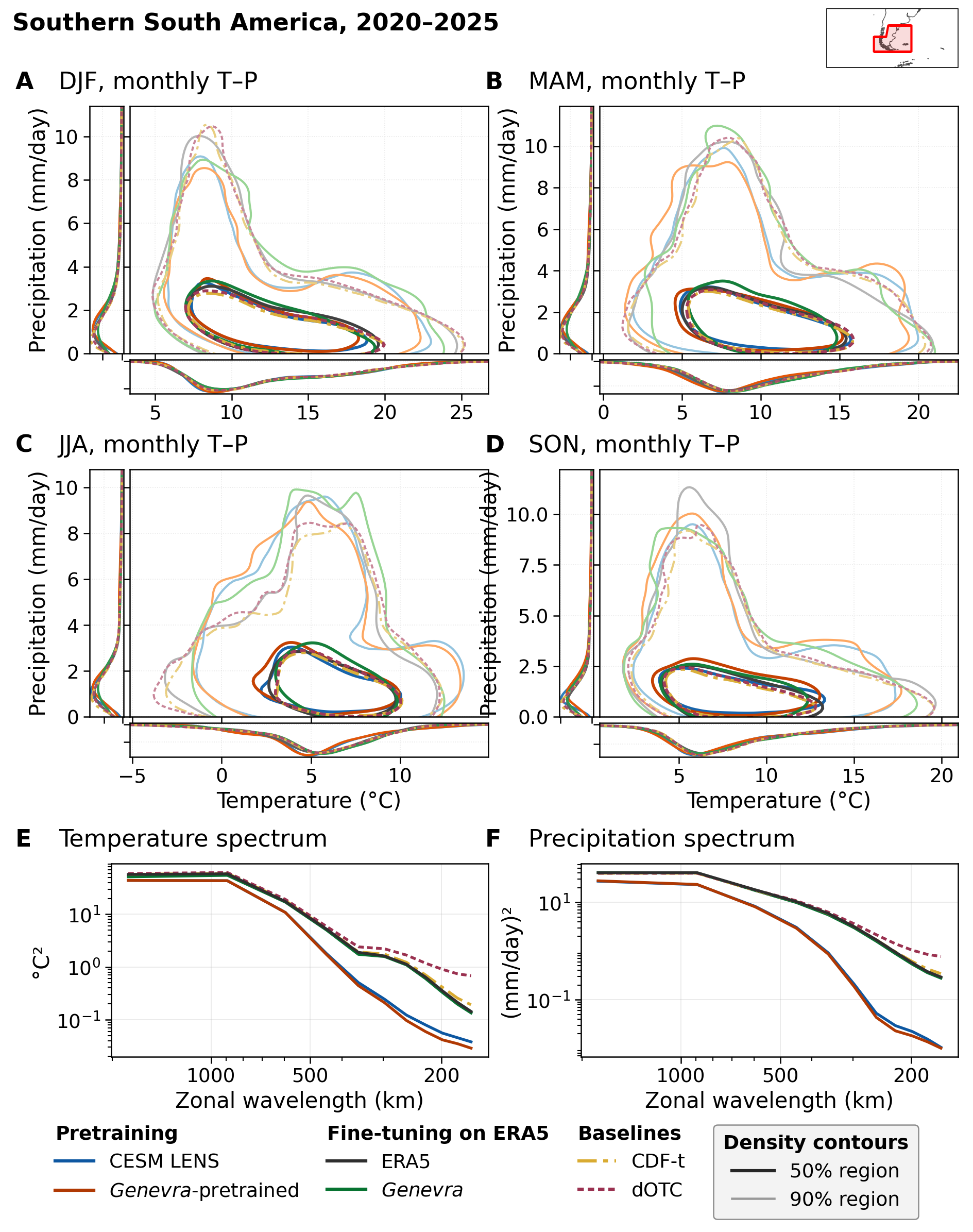}
    \caption{\textbf{As in fig.~\ref{fig:reg_caf}, for southern South America (SSA).}}
    \label{fig:reg_ssa}
\end{figure}

\begin{figure}[H]
    \centering
    \includegraphics[width=1.0\linewidth]{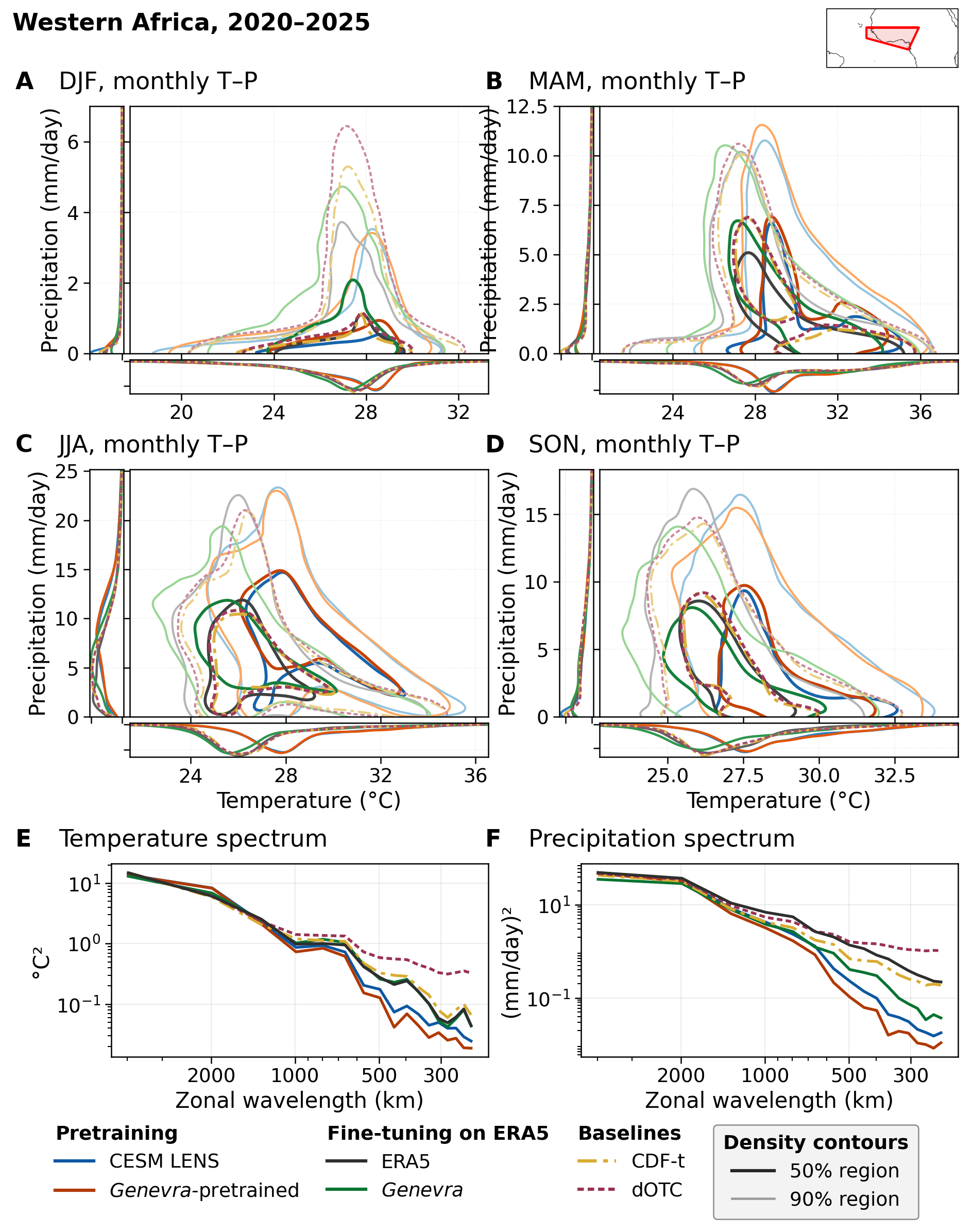}
    \caption{\textbf{As in fig.~\ref{fig:reg_caf}, for Western Africa (WAF).}}
    \label{fig:reg_waf}
\end{figure}

\begin{figure}[H]
    \centering
    \includegraphics[width=1.0\linewidth]{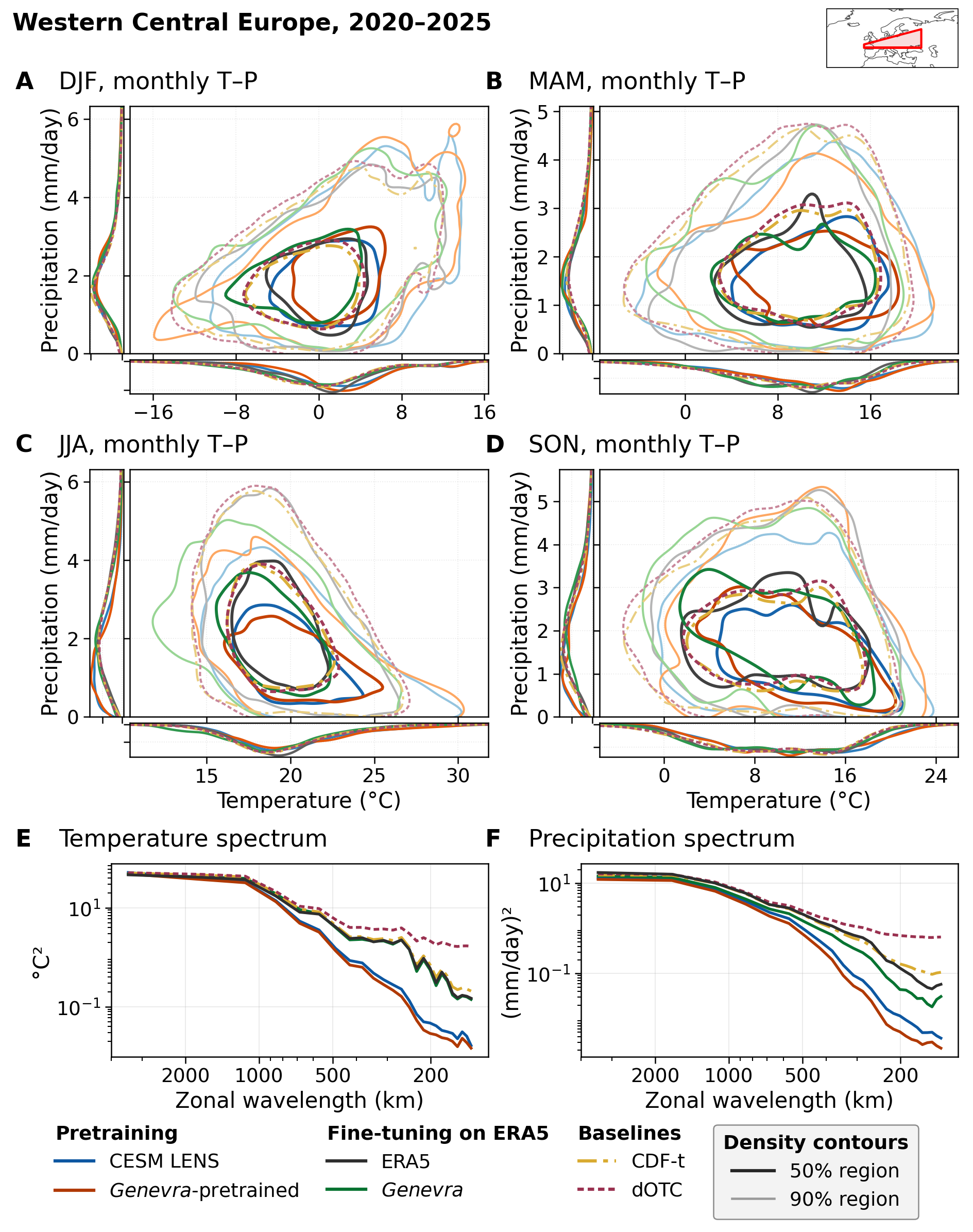}
    \caption{\textbf{As in fig.~\ref{fig:reg_caf}, for Western and Central Europe (WCE).}}
    \label{fig:reg_wce}
\end{figure}

\begin{figure}[H]
    \centering
    \includegraphics[width=1.0\linewidth]{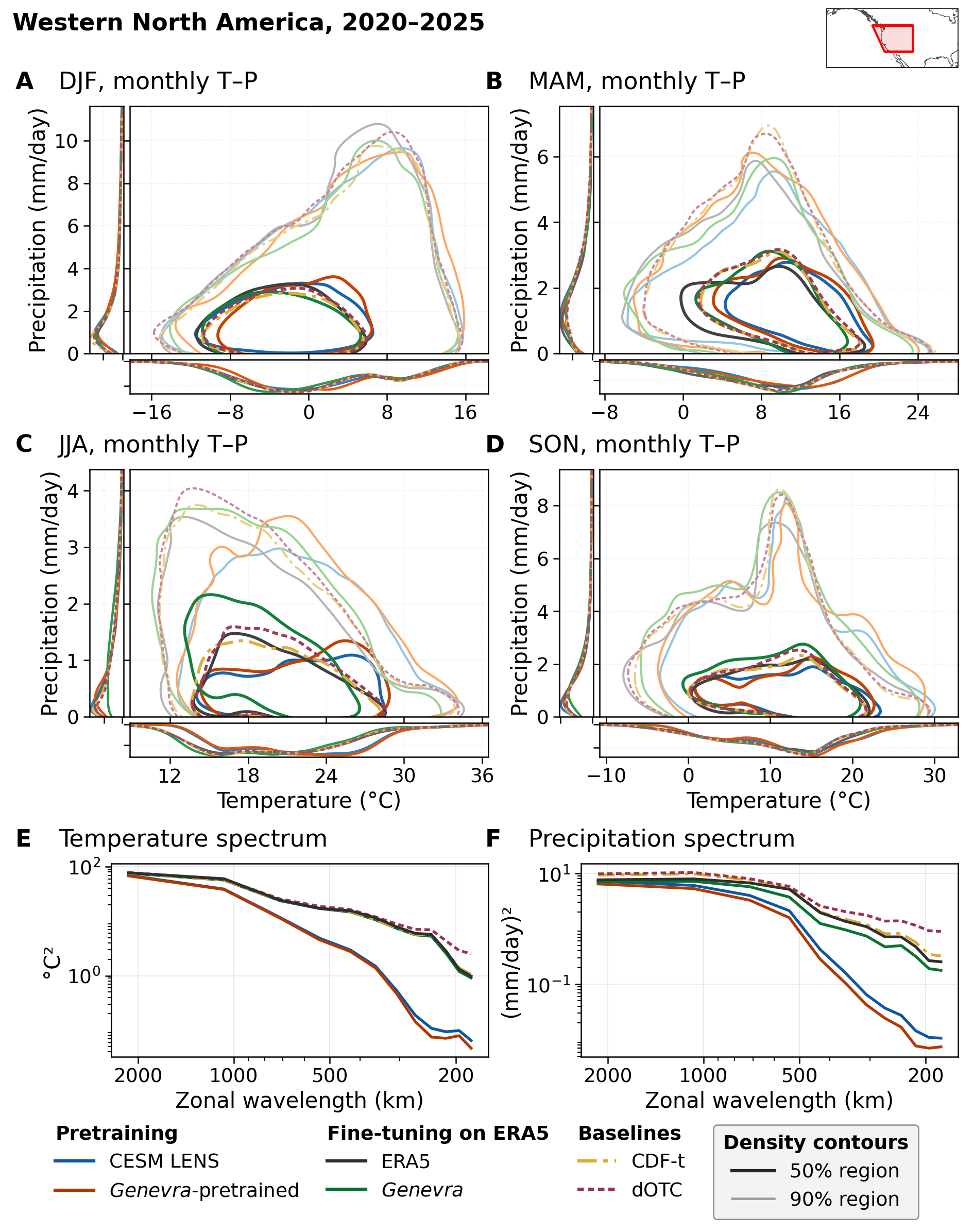}
    \caption{\textbf{As in fig.~\ref{fig:reg_caf}, for Western North America (WNA).}}
    \label{fig:reg_wna}
\end{figure}

Figure~7 of the main text shows regional zonal spectra and the joint temperature-precipitation distribution for winter. Both diagnostics vary little from one season to the next (table~\ref{tab:spectral_kl}), but markedly from one climate regime to another. We therefore extend them by region rather than by season, over nine IPCC AR6 reference regions \textbf{(62)} (figs.~\ref{fig:reg_caf} to~\ref{fig:reg_wna}). The regions span the regimes along which the residual distribution changes character: mid-latitude frontal (WCE, WNA, SSA), dry-summer subtropical (MED), monsoonal (SAS, WAF), deep tropical convection (CAF), hyper-arid (SAH) and polar (RAR).

\paragraph{Spectra.}
Temperature behaves the same way in every region (Fig.~7B and Supplementary Fig.~S8E). CESM2-LENS and \genevrapre lose spectral variance below roughly 1000\,km; fine-tuning and CDF-t bring the spectrum back onto ERA5, while dOTC overshoots at the smallest scales. Globally, \genevra reaches 92--97\% of the ERA5 spectral variance in the 220--790\,km band and 95--101\% in the 800--2{,}500\,km band, against 25--30\% and 72--80\% for CESM2-LENS, and the Kullback--Leibler divergence to the ERA5 spectrum drops by a factor of 10 to 50 depending on the season (table~\ref{tab:spectral_kl}).

Precipitation is where regions differ (Fig.~7C and Supplementary Fig.~S8F). \genevrapre sits below CESM2-LENS at small scales in every region but SSA, where the two coincide, so part of the small-scale variance is lost during pretraining. Fine-tuning recovers it fully only in SSA (95\% of the ERA5 variance below 500\,km), partly in RAR, WNA and WCE (58--72\%), and least in SAS, CAF, MED, SAH and WAF (45\% down to 27\%), where the spectrum of \genevra stays between those of CESM2-LENS and ERA5. Globally, \genevra retains 45--50\% of the ERA5 spectral variance below 790\,km, against 14--15\% before fine-tuning and 25--29\% for CESM2-LENS. CDF-t matches ERA5 at all scales globally (95--103\% in every band) and in most regions, except WAF and MED, where it lacks 20--40\% of the variance below 1000\,km, and the arid SAH, where it is too energetic. dOTC is over-energetic at small scales, with 2.4--3.1 times the ERA5 variance below 790\,km globally and up to an order of magnitude at the shortest wavelengths of SAH and WCE; its divergence to the ERA5 spectrum stays close to that of CESM2-LENS (25--47 against 40--53\,$\times10^{-3}$).

\paragraph{Joint distributions.}
At the level of the 50\% contours, the fine-tuned generator follows ERA5 in all regions (panels A to D). The correction is most visible where CESM2-LENS is displaced, such as in Western and Central Africa, where the parent ensemble and \genevrapre are too warm in every season. In the mid-latitude regions (WCE, WNA, SSA), all sources already overlap at this level. The differences lie in the 90\% contours, i.e.\ in the tails of the joint distribution: \genevrapre follows CESM2-LENS, \genevra and the univariate baseline move toward ERA5, and dOTC strongly overextends the precipitation range in MED, SAS, WAF, WCE and WNA.

\begin{table}[H]
\centering
\small
\caption{\textbf{Spectral divergence from ERA5 and energy conservation relative to the parent ensemble, by variable and season (2020-2025).} $D_{\mathrm{KL}}$ is the Kullback--Leibler divergence between the normalized ERA5 zonal spectrum and that of each source, computed over all wavenumbers; lower values indicate a closer spectral shape. $E_{\mathrm{pre}}/E_{\mathrm{CESM}}$ is the ratio of \genevrapre to CESM2-LENS spectral variance. Values vary little across seasons, which motivates the regional rather than seasonal extension.}
\label{tab:spectral_kl}
\renewcommand{\arraystretch}{1.25}
\setlength{\tabcolsep}{4pt}
\begin{tabular}{l l c c c c c c}
\toprule
& & \multicolumn{5}{c}{$D_{\mathrm{KL}}$ from ERA5 ($\times 10^{-3}$)} & \\
\cmidrule(lr){3-7}
\textbf{Variable} & \textbf{Season} & \begin{tabular}[b]{@{}c@{}}\textbf{CESM2-}\\\textbf{LENS}\end{tabular} & \begin{tabular}[b]{@{}c@{}}\textbf{\genevra-}\\\textbf{pretrained}\end{tabular} & \textbf{\genevra} & \textbf{CDF-t} & \textbf{dOTC} & $E_{\mathrm{pre}}/E_{\mathrm{CESM}}$ \\
\midrule
\multirow{5}{*}{\texttt{t2m}}
& Annual & 18.2 & 20.3 & 0.51 & 0.36 & 4.59 & 0.98 \\
& DJF & 15.8 & 16.9 & 1.67 & 0.96 & 5.35 & 0.98 \\
& MAM & 35.8 & 37.6 & 2.27 & 0.78 & 6.31 & 0.97 \\
& JJA & 25.2 & 28.4 & 0.50 & 0.73 & 3.96 & 0.99 \\
& SON & 28.0 & 31.7 & 1.47 & 0.46 & 4.05 & 0.99 \\
\midrule
\multirow{5}{*}{\texttt{pr}}
& Annual & 44.2 & 66.9 & 8.83 & 4.54 & 33.4 & 0.91 \\
& DJF & 39.5 & 60.5 & 11.2 & 5.78 & 39.5 & 0.89 \\
& MAM & 46.4 & 72.0 & 10.1 & 8.16 & 46.7 & 0.89 \\
& JJA & 49.4 & 72.7 & 9.15 & 4.21 & 25.1 & 0.92 \\
& SON & 52.8 & 78.8 & 11.5 & 8.57 & 34.7 & 0.92 \\
\bottomrule
\end{tabular}
\end{table}

\section{Transferring the inter-variable correlations}
\label{sec:supp-correlations}

We compare, at each grid cell and season, the Pearson correlation $\rho$ between monthly temperature and precipitation over 2020-2025. For each realization, both variables are first converted to anomalies with respect to their own calendar-month means over the period. $\rho$ is then computed over the 18 months of each season (3 calendar months $\times$ 6 years). For ensemble sources (CESM members, generated samples and bias-corrected members), $\rho$ is computed separately for each of the
first $N=3$ realizations and averaged in Fisher-$z$ space,
$\bar\rho = \tanh\big(\frac{1}{N}\sum_{i=1}^{N}\operatorname{artanh}\rho_i\big)$,
so that it reflects the coupling within a typical realization rather than in the ensemble mean. ERA5, a single realization, is used as is. Agreement between two sources is summarized by the pattern correlation $r$ of their correlation maps across grid cells (centred and weighted by $\cos\varphi$, over the cells valid in both maps) and by the $\cos\varphi$-weighted mean absolute difference $\overline{|\Delta\rho|}$.

\paragraph{Reference level.}
ERA5 is a demanding target for this diagnostic, because its own correlations are noisy and not stationary. Between 1980-2019 and 2020-2025, the ERA5 correlation map changes with $r = 0.68$--$0.72$ and $\overline{|\Delta\rho|} = 0.21$--$0.23$, against $r = 0.86$--$0.87$ and $\overline{|\Delta\rho|} = 0.13$ for CESM2-LENS members over the same two periods (fig.~\ref{fig:corrstability}). A method calibrated on 1980-2019 can therefore not be expected to match the 2020-2025 ERA5 map better than ERA5 matches itself across periods.

\begin{figure}[H]
    \centering
    \includegraphics[width=1.0\linewidth]{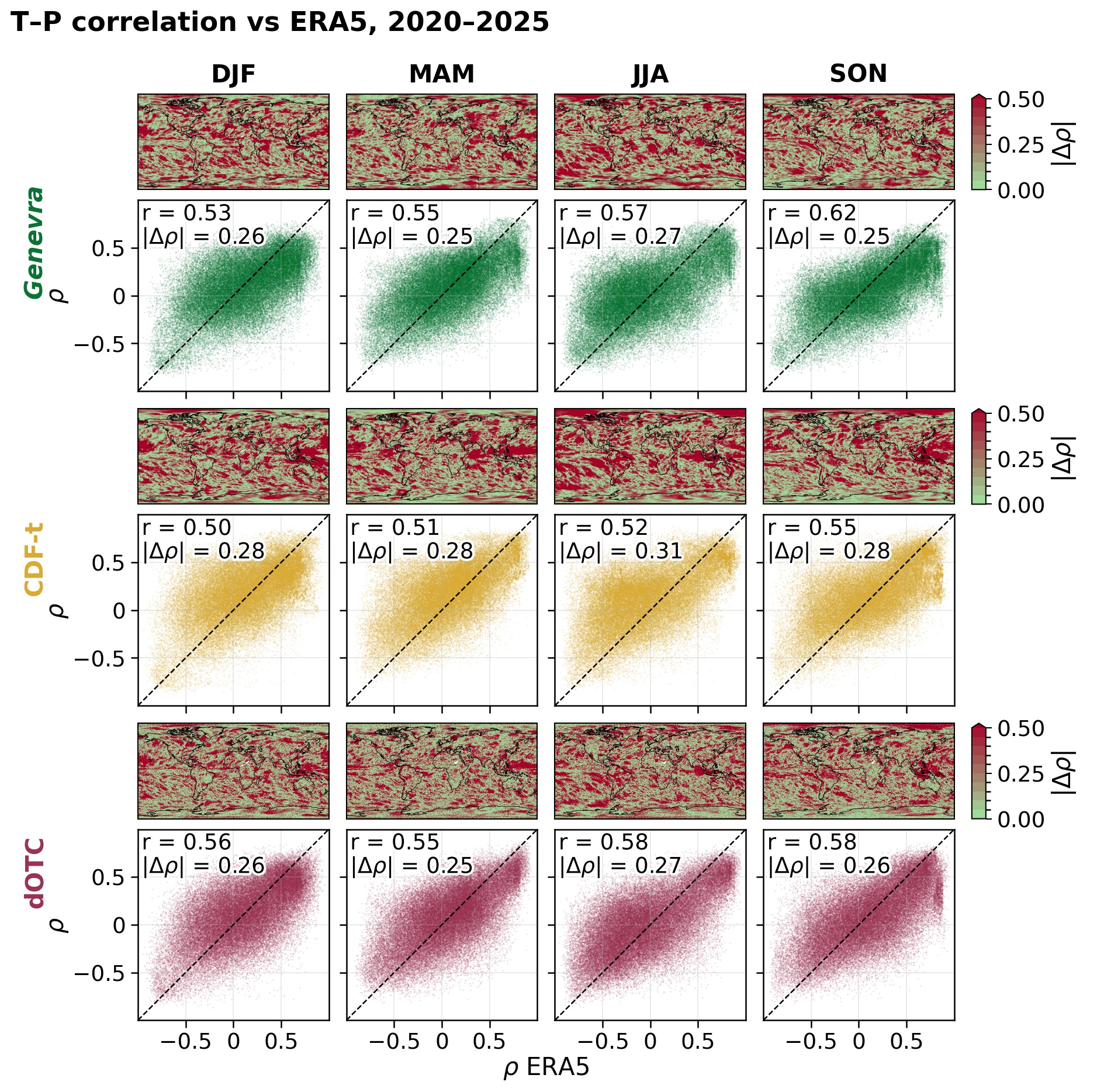}
    \caption{\textbf{Temperature-precipitation correlation against ERA5, 2020-2025.} Rows: \genevra, CDF-t and dOTC; columns: seasons. Maps show the absolute difference $|\Delta\rho|$ with the ERA5 correlation at each grid cell. Scatter plots show the correlation of each method against that of ERA5, one point per grid cell, with the one-to-one line; $r$ is the pattern correlation and $\overline{|\Delta\rho|}$ the mean absolute difference.}
    \label{fig:correra5}
\end{figure}

\begin{figure}[H]
    \centering
    \includegraphics[width=1.0\linewidth]{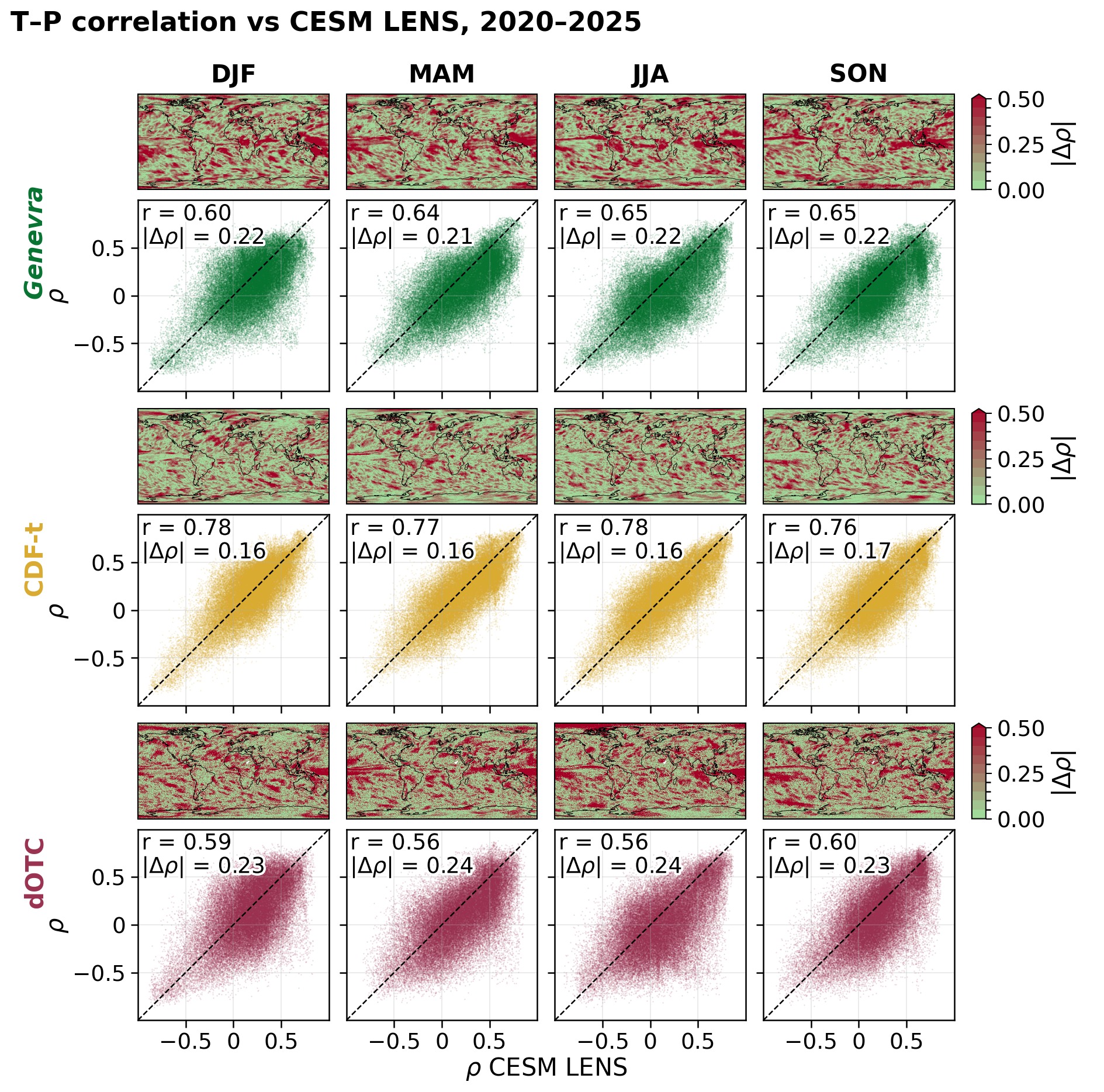}
    \caption{\textbf{Temperature--precipitation correlation against CESM2-LENS, 2020--2025.} As in fig.~\ref{fig:correra5}, with CESM2-LENS as reference. Univariate correction CDF-t stays close to the parent ensemble; \genevra and dOTC depart from it.}
    \label{fig:corrcesm}
\end{figure}

\begin{figure}[H]
    \centering
    \includegraphics[width=1.0\linewidth]{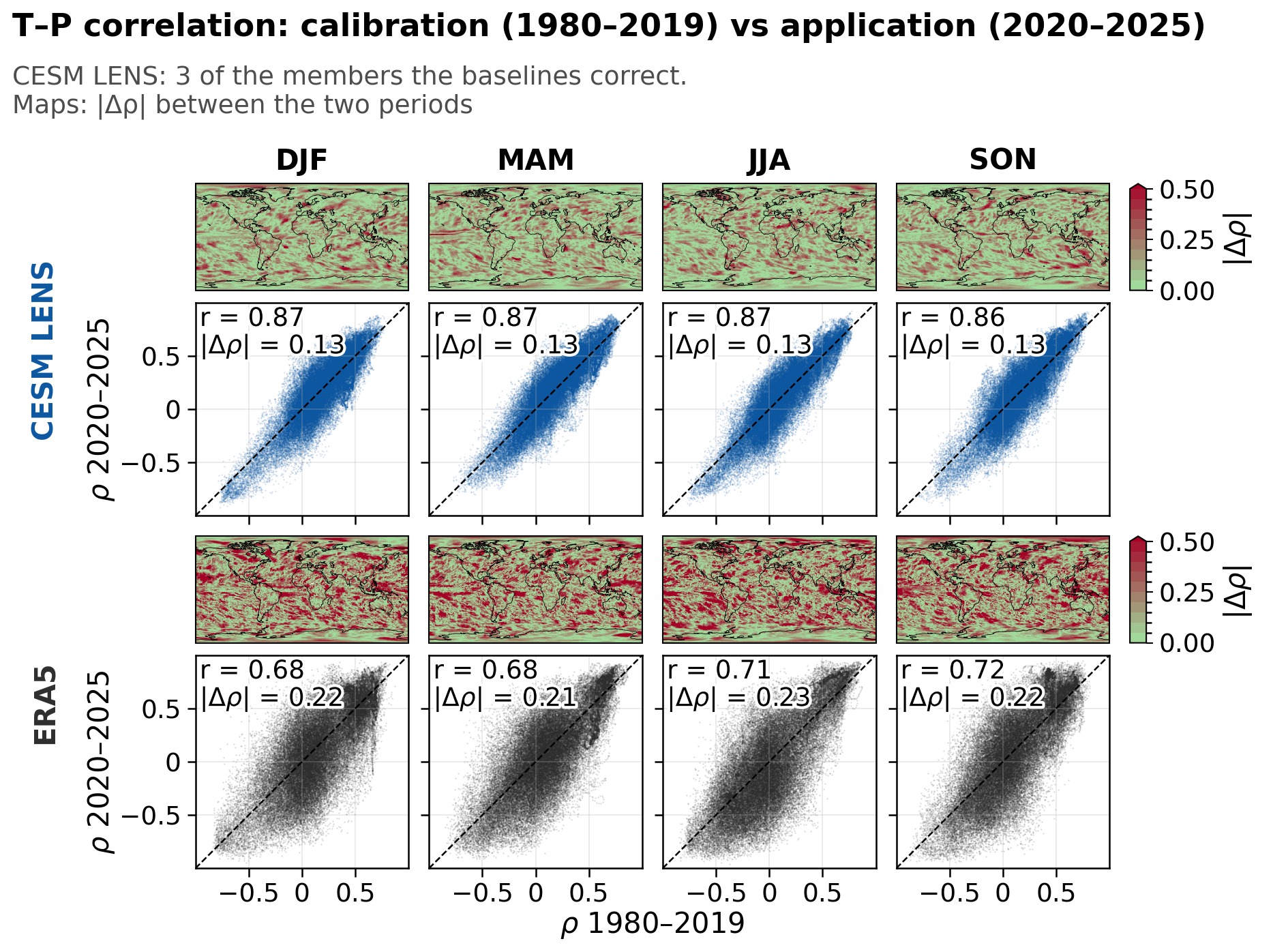}
    \caption{\textbf{Stability of the temperature-precipitation correlation between the calibration (1980--2019) and application (2020--2025) periods.} Top: three of the CESM2-LENS members corrected by the baselines; bottom: ERA5. Maps show $|\Delta\rho|$ between the two periods; scatter plots compare the 2020--2025 correlation with the 1980--2019 one, one point per grid cell. The ERA5 row sets the level of agreement attainable by any method calibrated on 1980--2019.}
    \label{fig:corrstability}
\end{figure}

\paragraph{Results.}
Against ERA5 (fig.~\ref{fig:correra5}), \genevra and dOTC come closest to this reference level ($r = 0.53$--$0.62$ and $0.55$--$0.58$, $\overline{|\Delta\rho|} = 0.25$--$0.27$ for both), ahead of CDF-t ($r = 0.49$--$0.55$, $\overline{|\Delta\rho|} = 0.28$--$0.31$). Against CESM2-LENS (fig.~\ref{fig:corrcesm}), the picture is reversed. CDF-t leaves the dependence structure of the parent ensemble almost unchanged ($r = 0.76$--$0.78$, $\overline{|\Delta\rho|} = 0.16$--$0.17$, close to the CESM2-LENS inter-period level of 0.13), as expected from univariate corrections. \genevra and dOTC both depart from it ($r = 0.56$--$0.65$, $\overline{|\Delta\rho|} = 0.21$--$0.24$).

Correcting the dependence therefore requires a method that acts on the joint distribution, either a multivariate correction such as dOTC or a generator trained on joint fields. \genevra moves away from the CESM2-LENS correlations by about as much as dOTC, but not all the way to ERA5. None of the fine-tuning loss terms targets the inter-variable dependence directly: the shift is a by-product of adapting the joint residual field. 

\section{Perfect-model experiment: long term and extreme-event evaluation}
\label{sec:supp-perfect-model}

Fine-tuning on ERA5 leaves three questions that ERA5 itself cannot answer, because it provides a single trajectory that ends at the present: whether \genevra still carries a forced response it can extrapolate, whether it preserves internal variability, and whether it preserves the upper tail. A perfect-model experiment answers them by replacing ERA5 with one member of a large ensemble, so that the target has both a future and a spread. In short, adaptation follows the target's forced response over the calibration period and returns to the CESM2-LENS trajectory afterwards (section~\ref{sec:supp-pm-trend}), and its tails are about as close to the target as those of statistical corrections (section~\ref{sec:supp-pm-tails}).

\subsection{Protocol}
\label{sec:supp-pm-protocol}

The experiment mirrors the ERA5 pipeline exactly and changes only the target. The generator is the same CESM2-LENS checkpoint, and the adaptation procedure, loss weights, low-rank adapters and optimizer settings are those of table~\ref{tab:supp_fm_config}. The Max Planck Institute Grand Ensemble with CMIP6 forcing \textbf{(22)} plays the role of the reanalysis: one realization is the target, and the 29 others form the evaluation ensemble (table~\ref{tab:supp_pm_protocol}). The target member is treated as observations: the forced-response model and the generator are fine-tuned on it alone, and no information from the other members enters the fine-tuning. Evaluation lies beyond the calibration period, so that it measures extrapolation rather than interpolation.

\begin{table}[H]
\centering
\small
\caption{\textbf{Protocol of the perfect-model experiment.} Training, validation and test windows are those used for ERA5, so the two experiments differ only in the target dataset.}
\label{tab:supp_pm_protocol}
\renewcommand{\arraystretch}{1.35}
\begin{tabular}{p{3.2cm} p{5.2cm} p{5.0cm}}
\toprule
\textbf{Stage} & \textbf{Data} & \textbf{Period} \\
\midrule
Pretraining & CESM2-LENS, 25 members, SSP3-7.0 & 1980-01 to 2060-01 \\
Fine-tuning target & MPI-GE \texttt{r22i1p1f1}; AOD from \texttt{r1i1p1f1} & Train 1980-01 to 2010-12; validation 2011-01 to 2019-12; test 2020-01 to 2040-01 \\
\bottomrule
\end{tabular}
\end{table}

\subsection{Forced response}
\label{sec:supp-pm-trend}

Over the training period, the fine-tuned MLP follows the forced response of the MPI target (main-text Fig.~5C-D). Beyond it, its trend progressively returns to that of CESM2-LENS, and a bias relative to the MPI ensemble builds up over time. Fine-tuning on a few decades thus shifts the forced response where data constrain it, but the future trajectory, and hence the climate sensitivity, remains that learned during pretraining. The internal variability is preserved: the standard deviation across \genevrampi samples is 1.04-1.11 times that across the 29 MPI members for temperature and 1.05-1.15 for precipitation (area-weighted median over the grid, by season, 2020-2038).

We keep this behaviour deliberately. Anchoring future projections on the pretrained model keeps them consistent with the dynamics of a physically based ensemble, rather than extrapolating a trend fitted on a short record. The alternative, fitting the forced response entirely on the target, would follow the target's physics but rest on a far less constrained trend estimate. For ERA5, this implies that projections beyond the calibration period carry the climate sensitivity of CESM2-LENS SSP3-7.0, which should be accounted for when interpreting future samples. In this framework, the perfect-model experiment is therefore used mainly to evaluate the reproduction of extremes, against a target whose distribution is known.

\subsection{Upper tail}
\label{sec:supp-pm-tails}

Tail preservation is the question ERA5 cannot answer: with a single trajectory, a block-maxima analysis yields one maximum per block and a poorly constrained reference GEV, so a compressed generated tail would be hard to detect. In the perfect-model setting the reference GEV is fitted to 29 members and is well constrained. The corresponding comparison with CDF-t and dOTC is reported in the main text (Fig.~8).

\section{Additional out-of-distribution extreme events}
\label{sec:supp-extremes-additional}

The main text presents the Pacific Northwest heat dome of June 2021 in detail. This section repeats the same analysis on all record-breaking events of the test period, to establish whether the result holds beyond a single case.

\subsection{Selection}
\label{sec:supp-event-selection}

Events were selected under four constraints that follow from the configuration of the emulator rather than from the prominence of the event:
\begin{itemize}
    \item the event falls within the held-out period 2020--2025;
    \item it has a monthly signature, since the emulator generates monthly fields and events confined to a few hours or days are not testable here;
    \item it is resolvable at $1^\circ$;
    \item the set spans hot, cold, wet and dry anomalies, both hemispheres and all seasons, so that the result does not rest on a single variable or regime.
\end{itemize}
Each candidate was then screened against the ERA5 1980--2019 archive (table~\ref{tab:event_screening}). An event is retained only if ERA5 exceeds its 1980--2019 range for that calendar month over at least one grid cell, hereafter a record cell.

\begin{table*}[!t]
\centering
\scriptsize
\caption{\textbf{Screening of candidate extreme events against the ERA5 1980-2019 archive.} For each candidate, the reference grid cell is the one at which the 2020--2025 monthly value most exceeds the historical envelope. \emph{Record cells}: grid cells at which the observed value falls outside the 1980--2019 range for that calendar month; \emph{previous bound}: historical extreme at the reference cell; \emph{exceedance}: margin by which the observed value passes it; $z$: standardized anomaly at that cell relative to the 1980--2019 mean and standard deviation of the same calendar month. \emph{Region}: IPCC AR6 region of section~\ref{sec:supp-joint-spectra} containing the event, when analysed there. Temperature in $^\circ$C, precipitation in mm\,day$^{-1}$. Events without record cells are not analysed further.}

\label{tab:event_screening}
\renewcommand{\arraystretch}{1.2}
\setlength{\tabcolsep}{4pt}
\begin{tabular}{@{} >{\raggedright\arraybackslash}p{3.3cm} c l c c c c c c @{}}
\toprule
\textbf{Event} & \textbf{Month} & \textbf{Location} &
\makecell{\textbf{Record}\\\textbf{cells}} &
\makecell{\textbf{ERA5}\\\textbf{value}} &
\makecell{\textbf{Previous}\\\textbf{bound}} &
\makecell{\textbf{Exceed-}\\\textbf{ance}} &
$\bm{z}$ & \textbf{Region} \\

\midrule
\multicolumn{9}{l}{\textit{Upper-tail temperature}} \\
\midrule
Siberian heat & 2020-06 & 71$^\circ$N, 145$^\circ$E & 169 & 15.65 & 13.42 & 2.23 & $+4.3$ & RAR \\
Pacific Northwest heat dome & 2021-06 & 52$^\circ$N, 116$^\circ$W & 44 & 10.68 & 9.76 & 0.92 & $+2.8$ & WNA \\
Western European heat & 2022-07 & 45$^\circ$N, 8$^\circ$E & 29 & 26.49 & 25.67 & 0.82 & $+2.7$ & WCE \\
East Antarctic plateau heat & 2022-03 & 77$^\circ$S, 118$^\circ$E & 160 & $-48.26$ & $-50.64$ & 2.39 & $+3.0$ & --- \\
South American winter heat & 2023-08 & 28$^\circ$S, 69$^\circ$W & 129 & $-3.16$ & $-5.90$ & 2.74 & +3.8 & --- \\
\midrule
\multicolumn{9}{l}{\textit{Lower-tail temperature}} \\
\midrule
Texas / southern Plains cold wave & 2021-02 & 34$^\circ$N, 99$^\circ$W & 71 & 2.00 & 3.67 & 1.67 & $-2.7$ & --- \\
\midrule
\multicolumn{9}{l}{\textit{Upper-tail precipitation}} \\
\midrule
Pakistan floods & 2022-08 & 29$^\circ$N, 67$^\circ$E & 28 & 14.40 & 4.10 & 10.29 & $+11.8$ & SAS \\
Bangladesh floods & 2024-08 & 23$^\circ$N, 92$^\circ$E & 10 & 23.42 & 16.02 & 7.40 & $+5.4$ & SAS \\
Eastern Arabian rain & 2024-04 & 26$^\circ$N, 55$^\circ$E & 34 & 5.00 & 0.67 & 4.33 & $+25.6$ & --- \\
Southern Brazil floods & 2024-05 & 30$^\circ$S, 50$^\circ$W & 19 & 12.06 & 7.57 & 4.49 & $+4.4$ & --- \\
\midrule
\multicolumn{9}{l}{\textit{Lower-tail precipitation}} \\
\midrule
Amazon drought & 2023-10 & 1$^\circ$S, 67$^\circ$W & 156 & 1.01 & 4.26 & 3.25 & $-4.3$ & --- \\
Horn of Africa drought & 2022-04 & 2$^\circ$S, 48$^\circ$E & 20 & 0.21 & 0.35 & 0.14 & $-1.2$ & --- \\
\bottomrule
\end{tabular}
\end{table*}

The retained events are documented in the literature (table~\ref{tab:event_screening}). Two deserve a note. The East Antarctic heat of March 2022 produced the largest positive temperature anomaly ever recorded, which a climate model failed to simulate because of biases in its large-scale circulation rather than sampling \textbf{(61)}: it is the sharpest test of whether a calibrated generator can populate a region the parent model leaves empty. The Pakistan floods of August 2022 are amongst the most extreme cases of the set ($z = +11.8$) and are defined at the monthly scale over a very large area, the regime the emulator represents.

\subsection{Results}
\label{sec:supp-events-results}

\begin{figure}[H]
    \centering
    \includegraphics[width=1.0\linewidth]{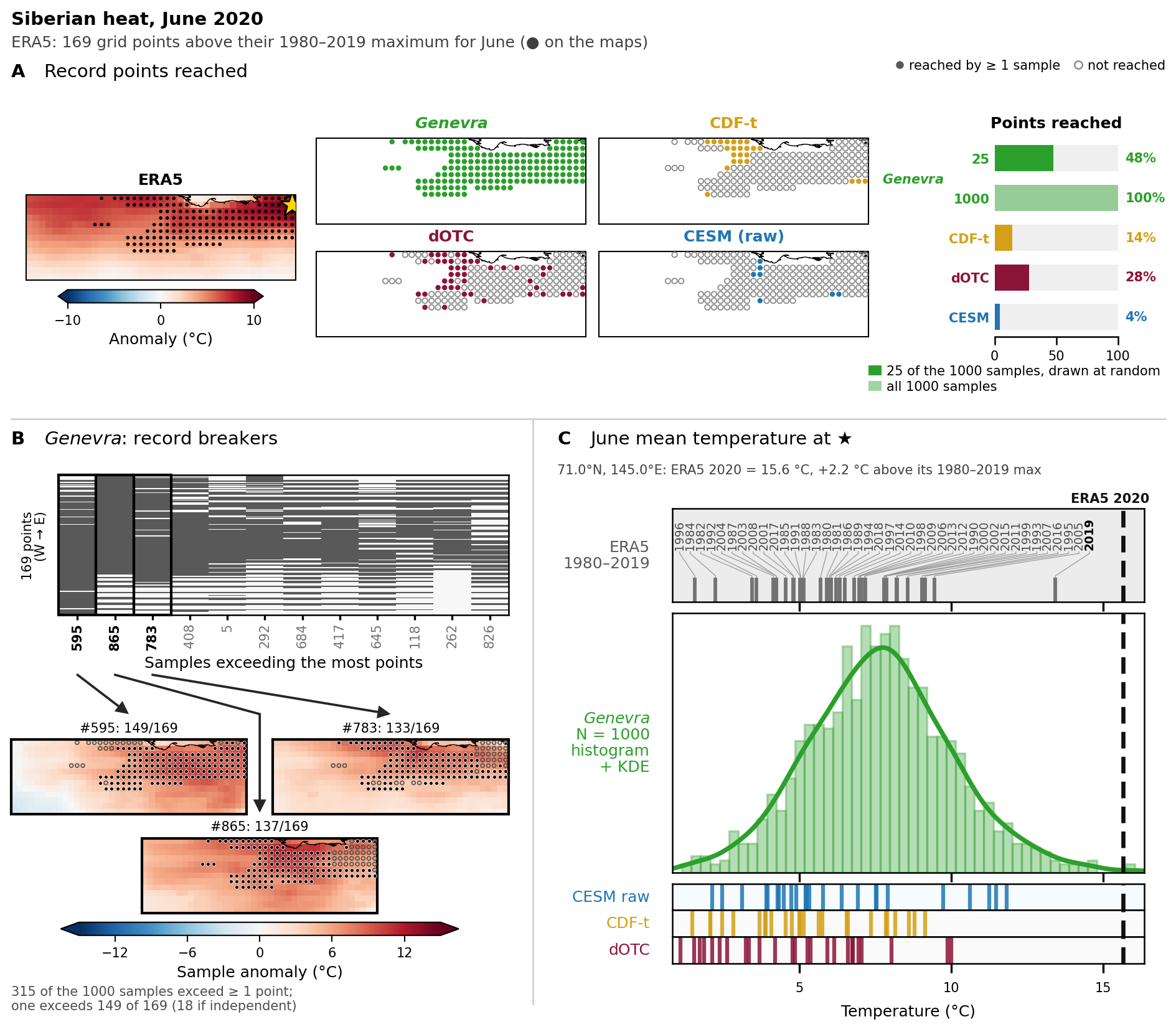}
    \caption{\textbf{Siberian heat, June 2020.} (\textbf{A}) Record cells in ERA5 (dots) and, for each method, the cells reached by at least one realization (filled) or not (open); bars give the share of record cells reached, for \genevra with all 1000 realizations and with a random draw of 25, and for 25 raw or corrected CESM2-LENS members. (\textbf{B}) Record cells (rows, west to east) exceeded by the generated realizations that exceed the most cells (columns), and the anomaly maps of the three leading realizations. (\textbf{C}) Distribution at the reference cell (star in A): ERA5 values of 1980--2019 (top), \genevra ($N = 1000$, histogram and kernel density estimate), and CESM2-LENS members, raw and corrected by CDF-t and dOTC ($N = 25$ each). The dashed line marks the observed value.}
    \label{fig:event_siberia}
\end{figure}

\begin{figure}[H]
    \centering
    \includegraphics[width=1.0\linewidth]{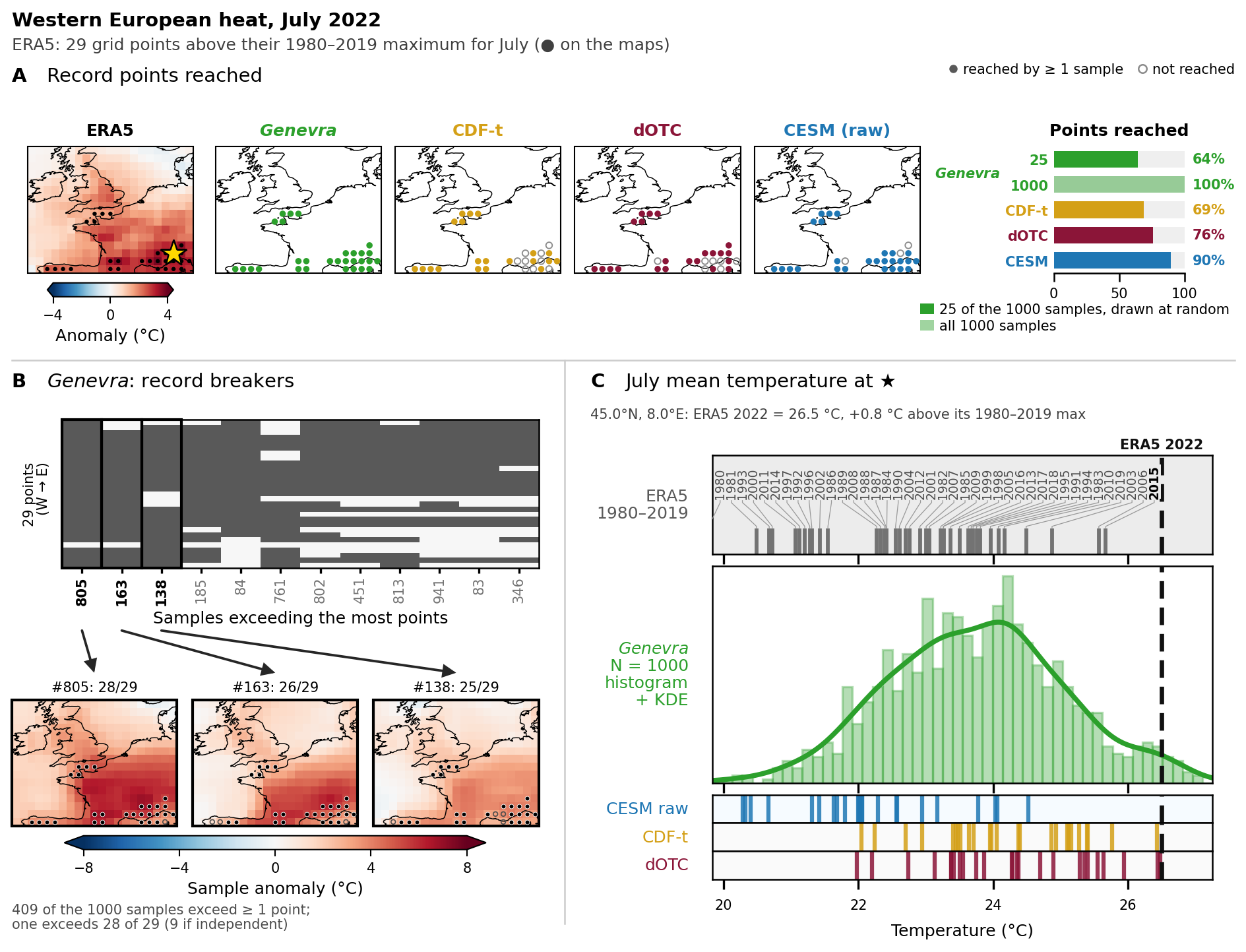}
    \caption{\textbf{As in fig.~\ref{fig:event_siberia}, for the Western European heat, July 2022.}}
    \label{fig:event_westerneurope}
\end{figure}

\begin{figure}[H]
    \centering
    \includegraphics[width=1.0\linewidth]{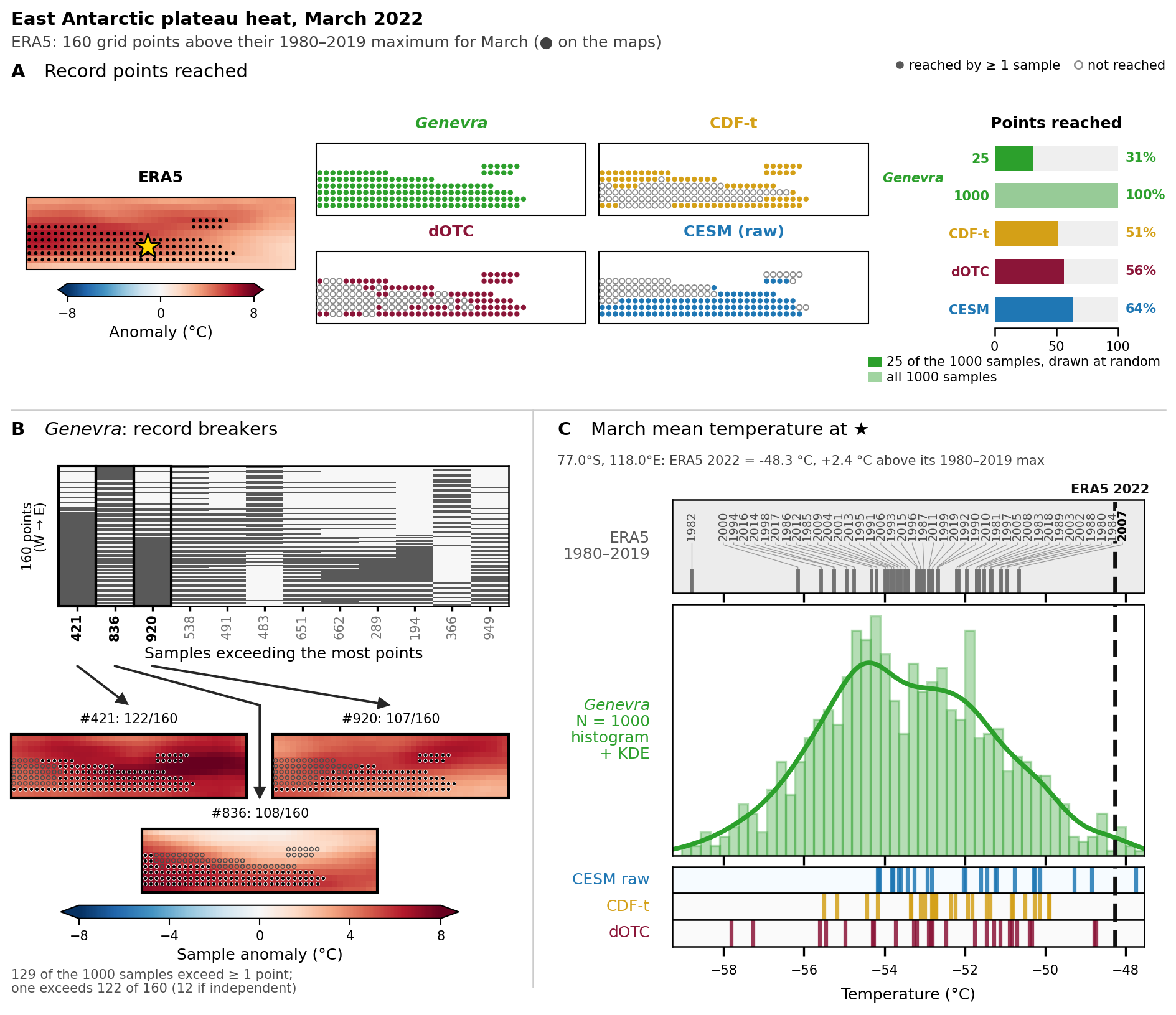}
    \caption{\textbf{As in fig.~\ref{fig:event_siberia}, for the East Antarctic plateau heat, March 2022.}}
    \label{fig:event_antarctica}
\end{figure}

\begin{figure}[H]
    \centering
    \includegraphics[width=1.0\linewidth]{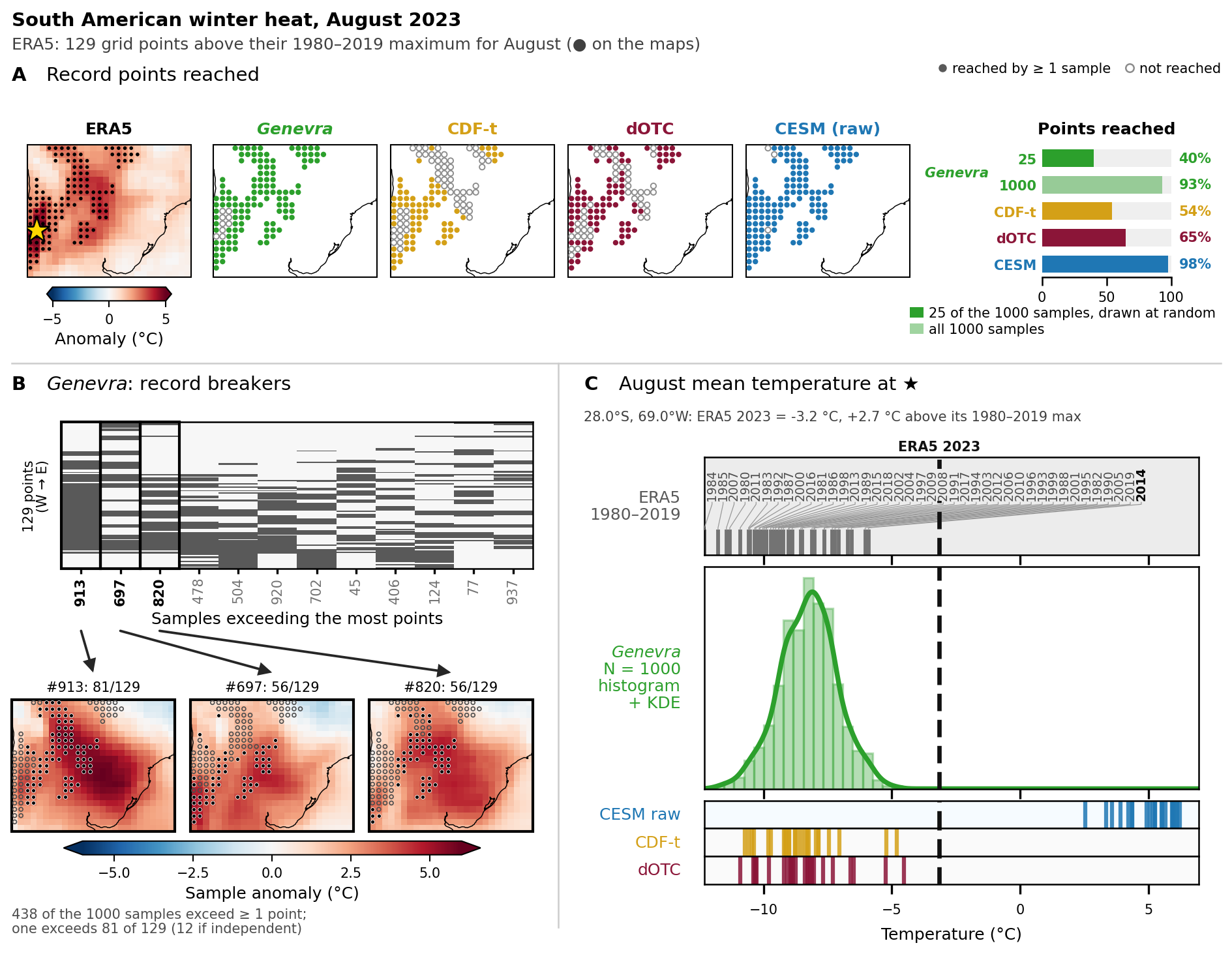}
    \caption{\textbf{As in fig.~\ref{fig:event_siberia}, for the South American winter heat, August 2023.}}
    \label{fig:event_southamerica}
\end{figure}

\begin{figure}[H]
    \centering
    \includegraphics[width=1.0\linewidth]{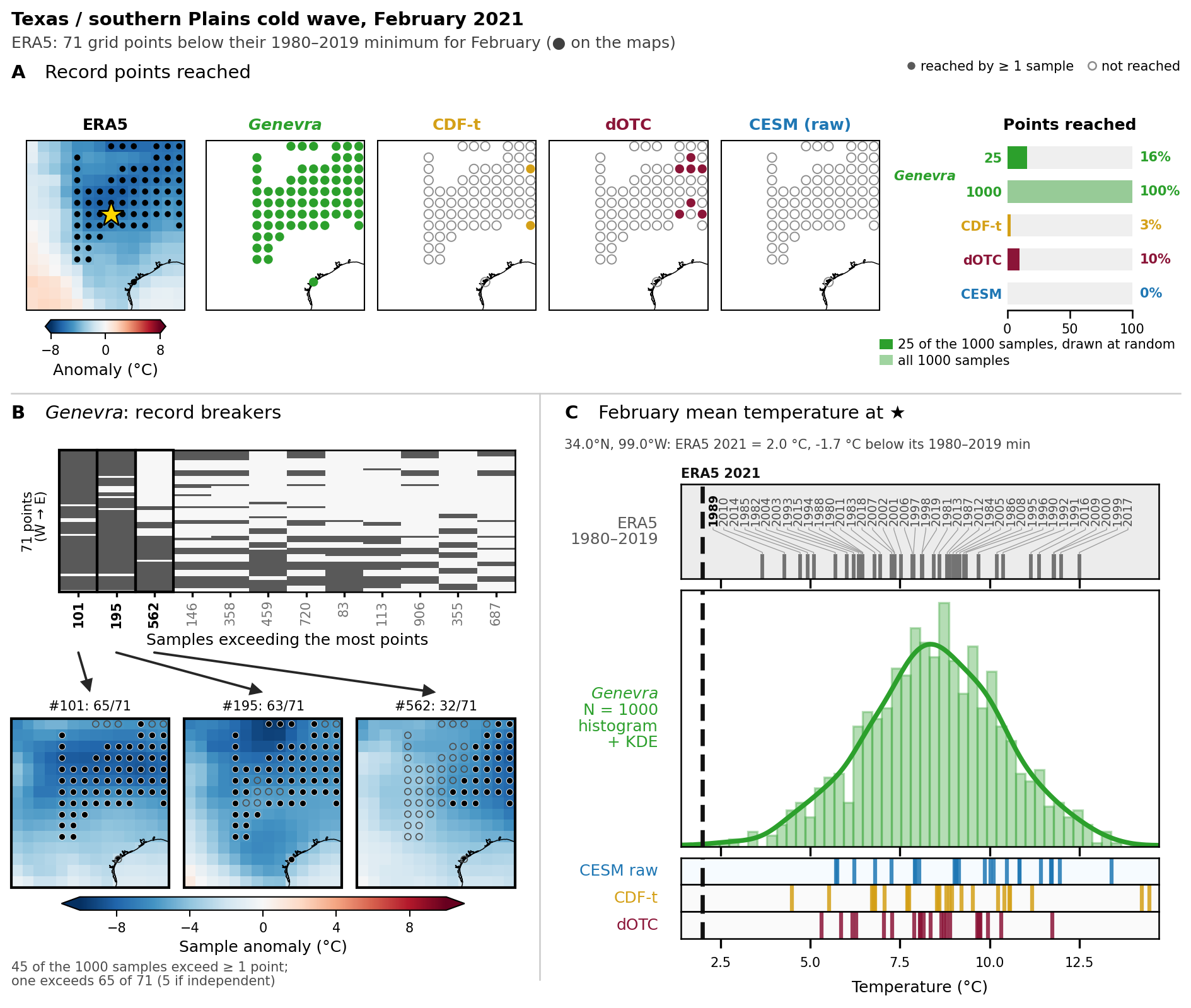}
    \caption{\textbf{As in fig.~\ref{fig:event_siberia}, for the Texas cold wave, February 2021.} Record cells are below their 1980--2019 minimum.}
    \label{fig:event_texas}
\end{figure}

\begin{figure}[H]
    \centering
    \includegraphics[width=1.0\linewidth]{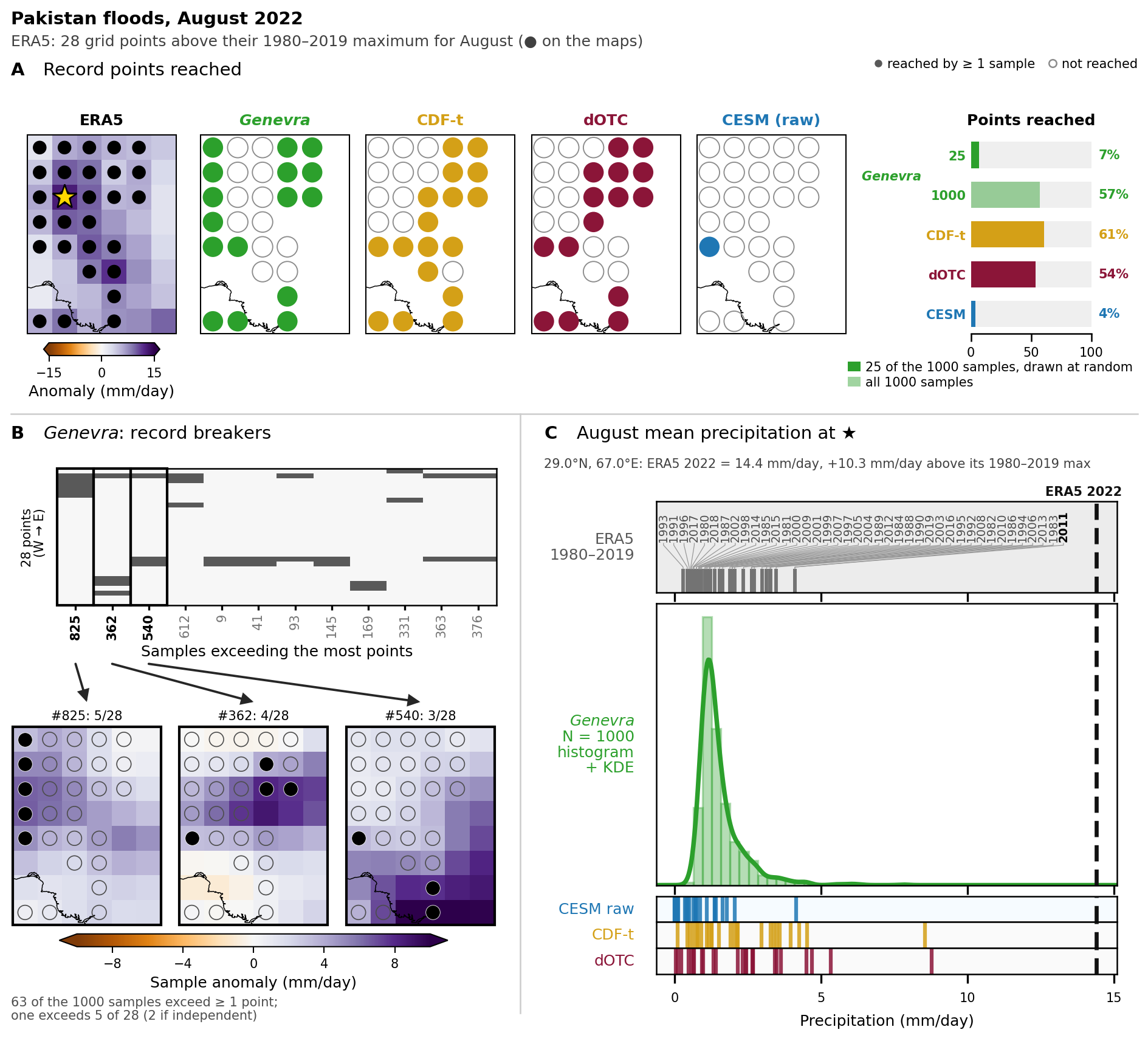}
    \caption{\textbf{As in fig.~\ref{fig:event_siberia}, for the Pakistan floods, August 2022.}}
    \label{fig:event_pakistan}
\end{figure}

\begin{figure}[H]
    \centering
    \includegraphics[width=1.0\linewidth]{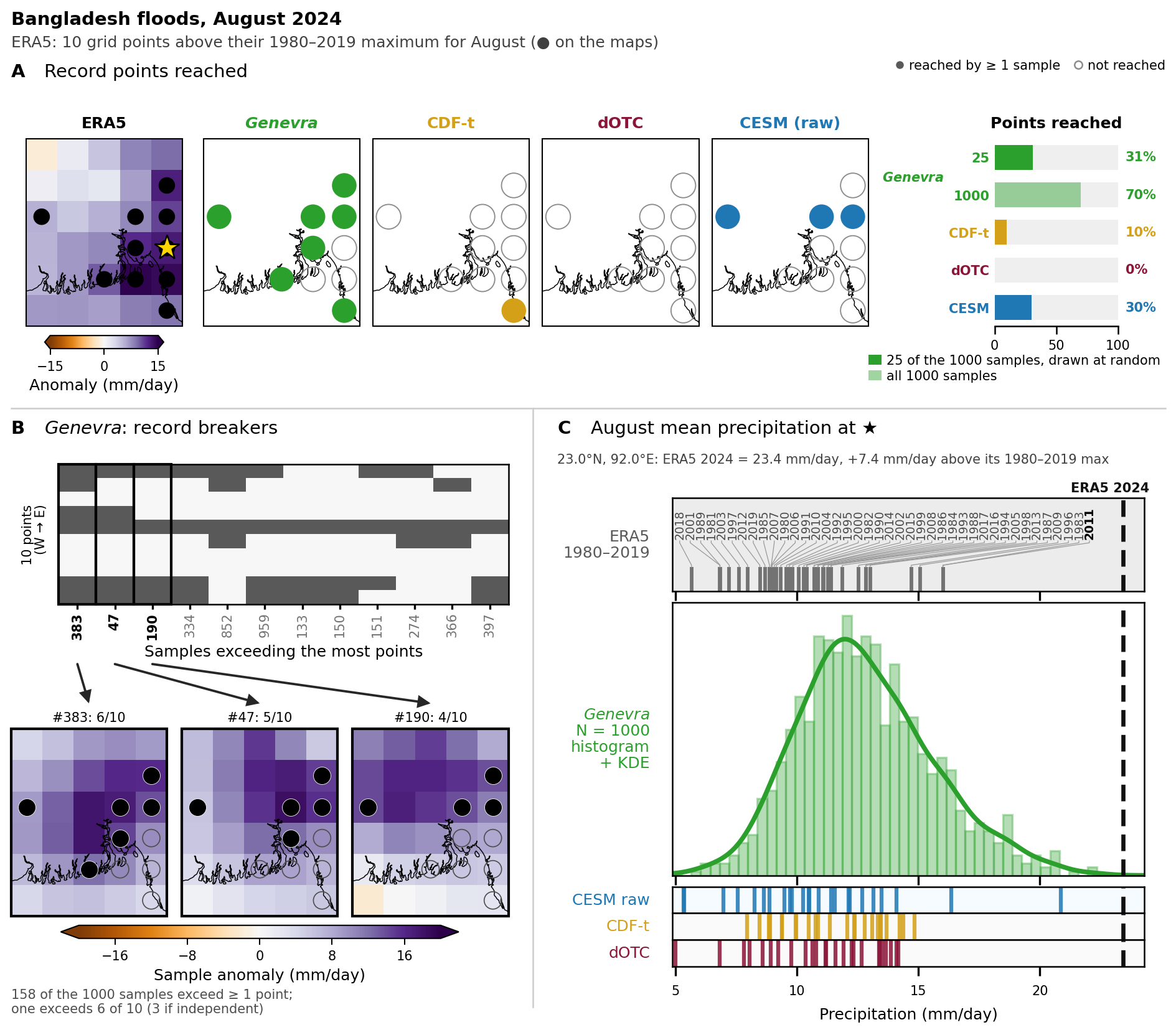}
    \caption{\textbf{As in fig.~\ref{fig:event_siberia}, for the Bangladesh floods, August 2024.}}
    \label{fig:event_bangladesh}
\end{figure}

\begin{figure}[H]
    \centering
    \includegraphics[width=1.0\linewidth]{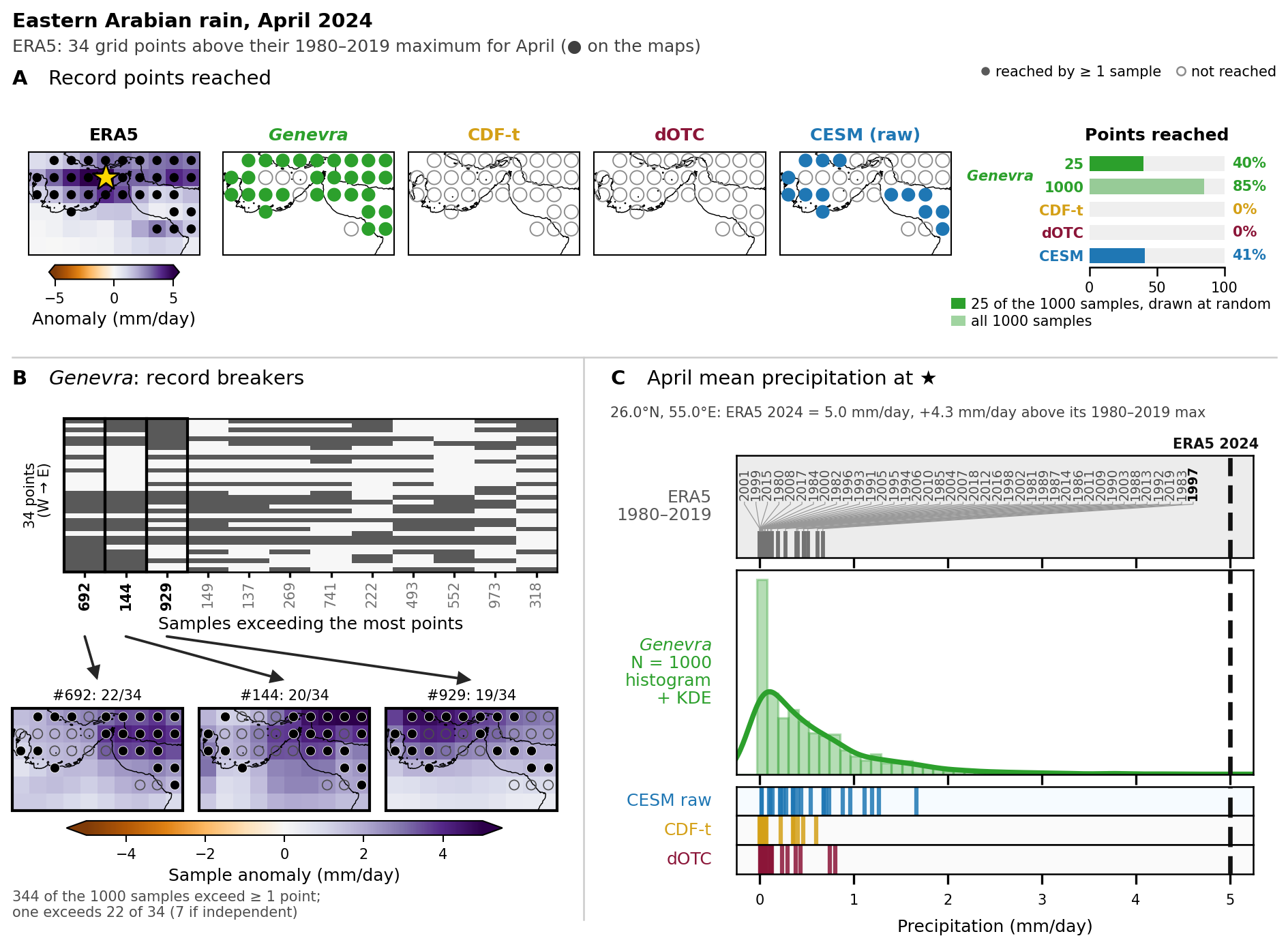}
    \caption{\textbf{As in fig.~\ref{fig:event_siberia}, for the eastern Arabian rain, April 2024.}}
    \label{fig:event_arabia}
\end{figure}

\begin{figure}[H]
    \centering
    \includegraphics[width=1.0\linewidth]{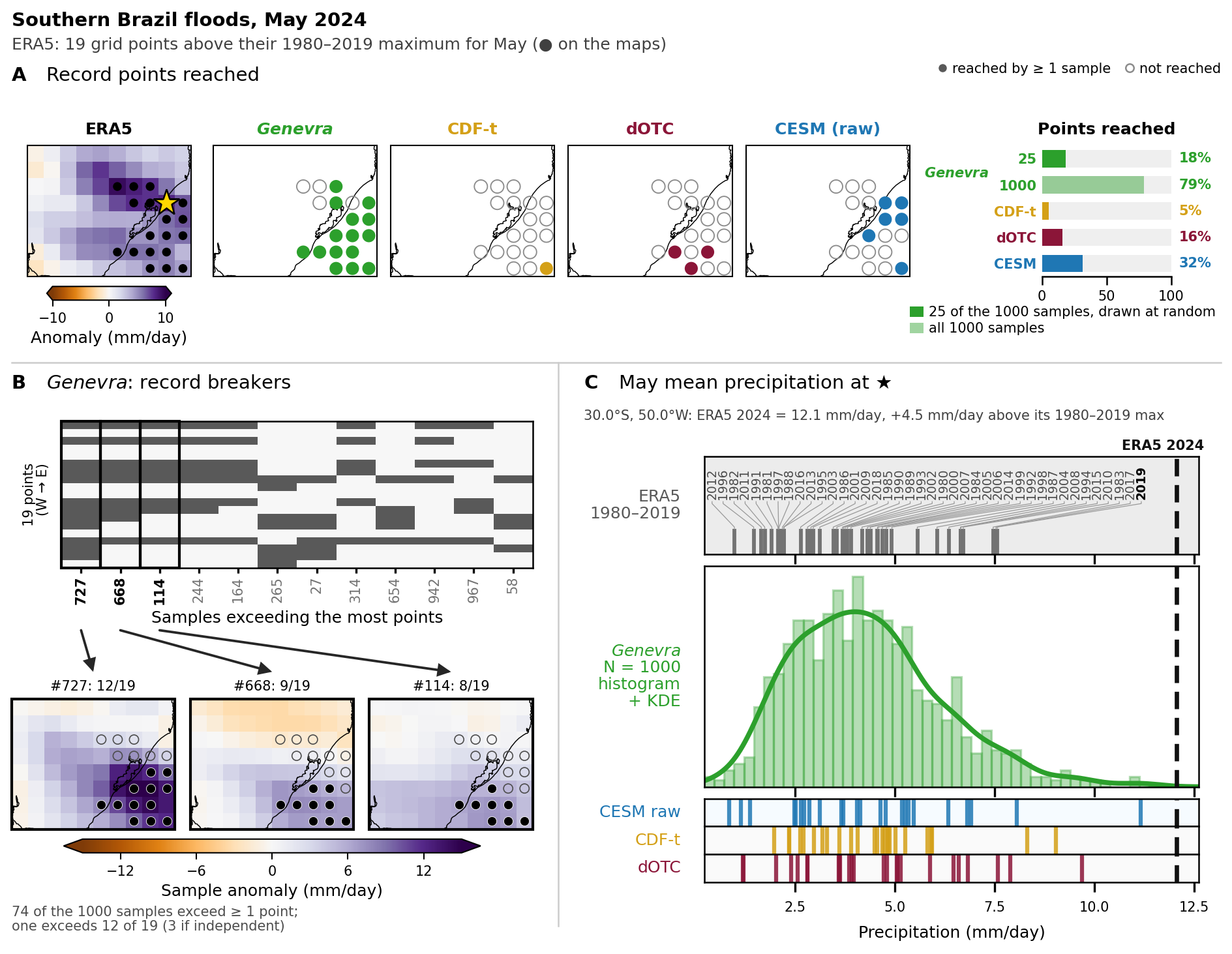}
    \caption{\textbf{As in fig.~\ref{fig:event_siberia}, for the southern Brazil floods, May 2024.}}
    \label{fig:event_brazil}
\end{figure}

\begin{figure}[H]
    \centering
    \includegraphics[width=1.0\linewidth]{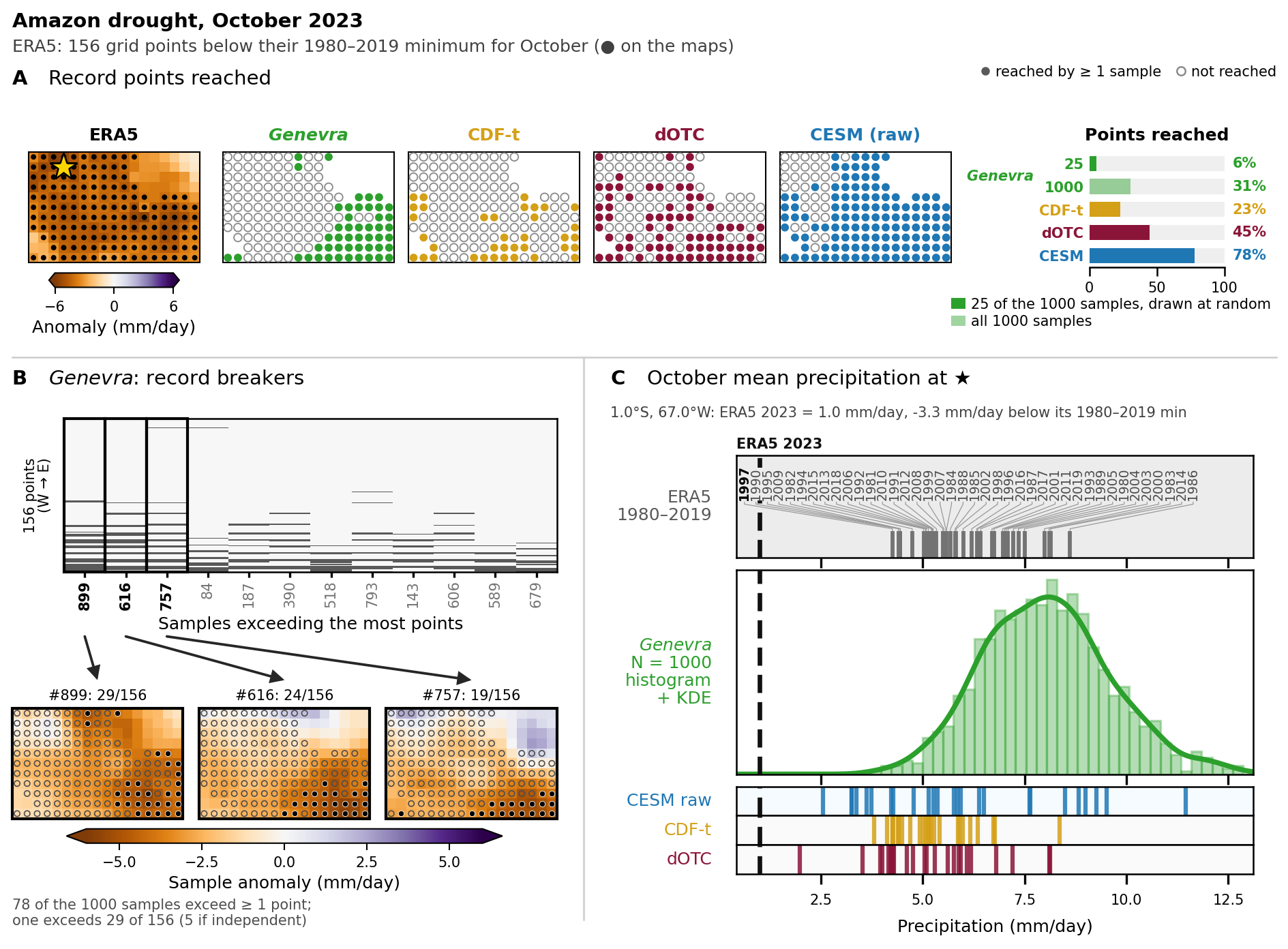}
    \caption{\textbf{As in fig.~\ref{fig:event_siberia}, for the Amazon drought, October 2023.} Record cells are below their 1980--2019 minimum.}
    \label{fig:event_amazon}
\end{figure}

\begin{figure}[H]
    \centering
    \includegraphics[width=1.0\linewidth]{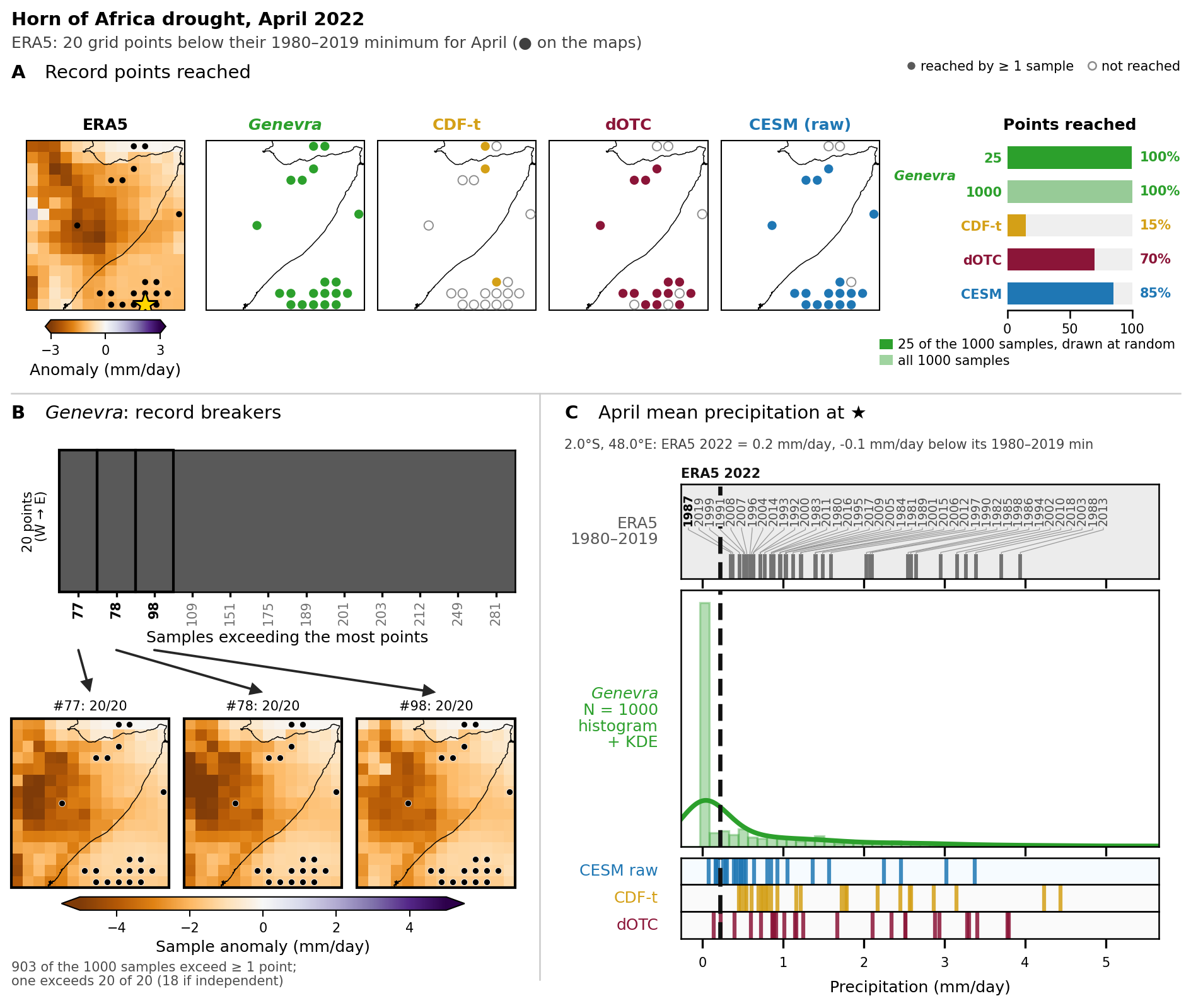}
    \caption{\textbf{As in fig.~\ref{fig:event_siberia}, for the Horn of Africa drought, April 2022.} Record cells are below their 1980--2019 minimum.}
    \label{fig:event_horn}
\end{figure}

Figures~\ref{fig:event_siberia} to~\ref{fig:event_horn} follow the layout of main-text Fig.~9, and table~\ref{tab:supp_event_results} summarizes them.
\begin{table*}[!t]
\centering
\scriptsize
\caption{\textbf{Record cells reached and spatial coherence of the record-breaking realizations.} \emph{Reached}: share of record cells exceeded by at least one realization, for \genevra (all 1000 realizations / a random draw of 25) and for the 25 CESM2-LENS members, raw or corrected (CDF-t, dOTC). \emph{Samples}: number of \genevra realizations exceeding at least one record cell. \emph{Footprint}: largest number of record cells exceeded by a single \genevra realization, with the 95th percentile under independence across cells in parentheses. \emph{Top 10}: share of all exceedances carried by the ten realizations with the most exceedances. \emph{Jaccard}: mean overlap between the exceedance sets of pairs of realizations. Values in parentheses are obtained by permuting exceedances independently across cells.}
\label{tab:supp_event_results}
\renewcommand{\arraystretch}{1.25}
\setlength{\tabcolsep}{3.5pt}
\begin{tabular}{l c c c c c c c c c c}
\toprule
& & & \multicolumn{4}{c}{\textbf{Record cells reached (\%)}} & \multicolumn{4}{c}{\textbf{Spatial coherence (\genevra)}} \\
\cmidrule(lr){4-7} \cmidrule(lr){8-11}
Event & Month & Cells & \begin{tabular}[b]{@{}c@{}}\genevra\\1000 / 25\end{tabular} & CDF-t & dOTC & \begin{tabular}[b]{@{}c@{}}CESM\\raw\end{tabular} & Samples & Footprint & \begin{tabular}[b]{@{}c@{}}Top 10\\(\%)\end{tabular} & Jaccard \\
\midrule
Siberian heat & 2020-06 & 169 & 100 / 48 & 14 & 28 & 4 & 315 & 149 (18) & 17 (2) & 0.18 (0.01) \\
Pacific Northwest heat & 2021-06 & 44 & 100 / 56 & 25 & 52 & 80 & 300 & 39 (9) & 15 (3) & 0.21 (0.02) \\
Western European heat & 2022-07 & 29 & 100 / 64 & 69 & 76 & 90 & 409 & 28 (9) & 9 (3) & 0.21 (0.03) \\
East Antarctic heat & 2022-03 & 160 & 100 / 31 & 51 & 56 & 64 & 129 & 122 (12) & 27 (3) & 0.19 (0.01) \\
\begin{tabular}[t]{@{}l@{}}South American\\winter heat\end{tabular} & 2023-08 & 129 & 93 / 40 & 54 & 65 & 98 & 438 & 81 (12) & 15 (3) & 0.11 (0.01) \\
Texas cold wave & 2021-02 & 71 & 100 / 16 & 3 & 10 & 0 & 45 & 65 (5) & 66 (6) & 0.29 (0.00) \\
Pakistan floods & 2022-08 & 28 & 57 / 7 & 61 & 54 & 4 & 63 & 5 (2) & 30 (15) & 0.05 (0.00) \\
Bangladesh floods & 2024-08 & 10 & 70 / 31 & 10 & 0 & 30 & 158 & 6 (3) & 16 (9) & 0.10 (0.01) \\
Eastern Arabian rain & 2024-04 & 34 & 85 / 40 & 0 & 0 & 41 & 344 & 22 (7) & 13 (4) & 0.12 (0.01) \\
Southern Brazil floods & 2024-05 & 19 & 79 / 18 & 5 & 16 & 32 & 74 & 12 (3) & 42 (12) & 0.16 (0.00) \\
Amazon drought & 2023-10 & 156 & 31 / 6 & 23 & 45 & 78 & 78 & 29 (5) & 37 (7) & 0.13 (0.00) \\
Horn of Africa drought & 2022-04 & 20 & 100 / 100 & 15 & 70 & 85 & 903 & 20 (18) & 2 (2) & 0.56 (0.34) \\
\bottomrule
\end{tabular}
\end{table*}

\paragraph{Reaching the record.}
With 1000 realizations, the generator reaches more record cells than both statistical corrections in ten of the twelve events, nine if the Horn of Africa drought is set aside (see below). The gap is largest where the parent ensemble lacks the event: Siberian heat, where raw CESM2-LENS reaches 4\% of the record cells and the corrections at most 28\%, and eastern Arabian rain, where none of the corrections reaches any. With 25 realizations, the generator falls behind the best correction in five of the twelve events, including Western European, East Antarctic and South American heat, the Pakistan floods and the Amazon drought, which confirms that its advantage comes from the ability to sample many realizations rather than from a better calibration. Raw CESM2-LENS reaches many record cells in Western Europe, East Antarctica and South America only because its distribution is shifted warm.

\paragraph{Spatial coherence.}
In every event except the Horn of Africa drought, single generated realizations exceed the record over many cells at once, two to thirteen times more than expected if exceedances were independent across cells. Record-breaking realizations therefore form regional anomalies rather than scattered local values.

\paragraph{Where the generator falls short.}
Four events are not reproduced. For the Pakistan floods, the observed value exceeds the previous record by more than 10\,mm\,day$^{-1}$, far beyond the generated tail, and the corrections reach more record cells than the generator, although none reaches the value at the reference cell. For the South American winter heat, the value at the reference cell lies beyond all 1000 realizations, although most record cells are reached elsewhere in the region. For the Amazon drought, the generator reaches fewer record cells than any correction. For the Horn of Africa drought, the result reflects a typical case of too many values clipped at zero: at these dry cells, a large fraction of the generated precipitation falls below zero before post-processing and is set to exactly zero (Materials and Methods), so the dry record is reached trivially rather than through a realistic drought pattern.

\subsection{Event figures}
\label{sec:supp-event-figures}

\end{document}